\documentclass[11pt,a4paper]{article}
\usepackage[margin=20mm,bottom=22mm,footskip=11mm]{geometry}
\usepackage[T1]{fontenc}
\usepackage[utf8]{inputenc}
\usepackage{lmodern}
\usepackage{amsmath,amsfonts}
\usepackage{graphicx}
\usepackage{microtype}
\usepackage{caption}
\usepackage[hidelinks]{hyperref}
\hypersetup{
  pdftitle={Morphogenesis as Attractor Dynamics in a Learned Cellular Medium},
  pdfauthor={Claus Metzner, Achim Schilling, Andreas Maier, Thomas Kinfe, Patrick Krauss}
}

\newcounter{suppvideo}
\title{\bfseries Morphogenesis as Attractor Dynamics\\in a Learned Cellular Medium}
\author{Claus Metzner\textsuperscript{1,*}, Achim Schilling\textsuperscript{2,3}, Andreas Maier\textsuperscript{1},\\
        Thomas Kinfe\textsuperscript{2} and Patrick Krauss\textsuperscript{1,2,3}}
\date{}

\begin{document}
\maketitle
\vspace{-2.5em}
\begin{center}
\small
\textsuperscript{1}Cognitive Computational Neuroscience Group, Pattern Recognition Lab,\\
Friedrich-Alexander-University Erlangen-Nürnberg (FAU), Germany\\[3pt]
\textsuperscript{2}Neuromodulation and Neuroprosthetics, University Hospital Mannheim,\\
University Heidelberg, Germany\\[3pt]
\textsuperscript{3}Neuroscience Lab, University Hospital Erlangen, Germany\\[7pt]
\textsuperscript{*}Correspondence: Claus Metzner, \href{mailto:claus.metzner@fau.de}{\nolinkurl{claus.metzner@fau.de}}
\end{center}

\begin{abstract}
\noindent Morphogenesis in biological systems involves the emergence of reproducible spatial structures from local cellular interactions without centralized control. Here, we investigate induced morphogenesis using a neural cellular automaton (NCA) in which intrinsically polarized cells with multidimensional internal states constitute a pre-existing, dynamically active tissue. A localized perturbation acts as a morphogenetic organizer, initiating the formation of a prescribed binary target pattern. Rather than explicitly designing developmental mechanisms, we train the system to generate and maintain the target morphology and subsequently investigate its emergent dynamics. The organizer induces an anisotropically propagating response extending far beyond the visibly differentiated region. Despite random initial conditions, cells acquire their phenotypic identities in a highly reproducible temporal order. The responsiveness of the tissue to the organizer depends critically on its internal dynamical state, resembling biological developmental competence. Numerical fixed-point and full-spectrum linear stability analyses reveal the coexistence of homogeneous and spatially organized, locally asymptotically stable fixed points. Phenotypic stabilization substantially precedes microscopic convergence, with individual microscopic differences being transiently amplified before eventually disappearing. In contrast to the trained medium, none of 16 independently initialized untrained networks reaches numerical stationarity under the tested conditions, suggesting that morphogenetic training fundamentally reorganizes the underlying dynamics. Exploration of the state space reveals additional stationary morphologies not prescribed during training. In the absence of an organizer, sufficiently strong initial fluctuations induce diverse spatial patterns, including persistent nonstationary structures. Under repeated external perturbations, the organized tissue can preserve its morphological identity despite continuous microscopic fluctuations and spontaneously repair temporary phenotypic damage. These findings demonstrate how optimization for a single target morphology gives rise to a cellular medium with rich emergent spatial, temporal, and dynamical organization. Neural cellular automata thus provide a framework for investigating morphogenesis, morphological diversity, and phenotypic homeostasis from the perspective of nonlinear dynamical systems.

\end{abstract}

\begin{quote}\small\noindent\textbf{Keywords:} neural cellular automata; morphogenesis; self-organization; attractor dynamics; cellular polarity; developmental competence; morphological homeostasis.
\end{quote}

\clearpage
\section{Introduction}

A fundamental principle of biological morphogenesis is the ability of a spatially restricted group of cells to influence the development of a pre-existing tissue. This phenomenon, known as embryonic induction, was demonstrated particularly impressively in the classical transplantation experiments of Spemann and Mangold \cite{spemann1924induktion}. By transplanting a small group of cells into an amphibian embryo, they induced the formation of a secondary embryonic axis. Remarkably, substantial parts of the newly formed structures originated not from the transplanted cells themselves, but from the surrounding host tissue. The transplanted cells thus acted as a morphogenetic organizer. This observation illustrates that the capacity to generate complex spatial structures resides not exclusively in the organizer, but also in the developmental competence of the responding tissue \cite{dawid2004organizing}.

An important mechanism underlying the spatial organization of biological tissues is intercellular communication through morphogens. These signaling molecules establish spatially and temporally varying concentration fields that influence cellular differentiation. The theoretical significance of such fields was recognized in the pioneering work of Turing on reaction--diffusion systems \cite{turing1952chemical} and in Wolpert's concept of positional information \cite{wolpert1969positional}. During embryonic development, several signaling systems, including Sonic Hedgehog (Shh), Wnt, bone morphogenetic proteins (BMPs), and fibroblast growth factors (FGFs), may act simultaneously. Cells integrate these signals through complex, nonlinear intracellular regulatory networks. Their responses depend not only on the signals received, but also on their current regulatory state and developmental history \cite{briscoe2015morphogen,dawid2004organizing}.

Under certain conditions, biological cells can sense not only the local concentration of a signaling molecule but also its spatial gradient. This capacity has been extensively studied in the context of chemotaxis, where spatially distributed receptors and intracellular signal-processing mechanisms allow cells to detect small concentration differences across their surfaces \cite{parent1999direction}. Another mechanism of local intercellular communication is provided by gap junctions, which enable the direct exchange of ions, metabolites, and small signaling molecules between neighboring cells \cite{laird2006connexins}.

A further characteristic of biological cells is their intrinsic polarity. In particular, cells in epithelial tissues possess spatially organized molecular structures that establish intracellular orientation axes. Through a process known as planar cell polarity (PCP), these orientations can become coordinated across a tissue through intercellular interactions \cite{goodrich2011principles}. An intrinsically polarized cell can therefore process spatially asymmetric signals relative to its own local reference frame, without requiring access to an explicit global coordinate system.

In addition to biochemical signaling, endogenous bioelectric fields contribute to biological morphogenesis. Spatial patterns of membrane potentials, generated by ion channels, pumps, and electrical coupling between cells, can influence cellular differentiation, tissue organization, and regenerative processes \cite{levin2014endogenous}. Of particular interest is the reciprocal relationship between the regulatory states of individual cells and the collective signaling fields generated by these cells. Such interactions establish feedback loops in which local cellular dynamics is both a cause and a consequence of tissue-level organization. Morphogenesis can thus be understood as a collective dynamical process rather than merely as the cellular interpretation of externally specified spatial signals.

Cellular automata provide a natural computational framework for investigating such distributed self-organization. Their collective behavior emerges from the repeated application of local interaction rules on a spatial lattice. When the internal states of the cells are continuous rather than discrete, these systems are closely related to coupled map lattices, which have been extensively studied in the theory of nonlinear spatiotemporal dynamics \cite{kaneko1992overview}. However, a fundamental difficulty in constructing morphogenetic cellular systems is the identification of local interaction rules that give rise to a desired macroscopic organization.

Machine learning offers an alternative to the explicit construction of such rules. Early approaches used evolutionary optimization of neural networks to generate local cellular rules capable of producing and replicating prescribed spatial patterns \cite{nichele2018caneat}. A particularly influential approach was introduced by Mordvintsev and colleagues \cite{mordvintsev2020growing}, who demonstrated that differentiable neural cellular automata (NCAs) can be trained by gradient-based optimization to grow, maintain, and regenerate complex target patterns. Subsequent work extended this framework to cellular systems with adjustable intrinsic orientations, allowing cells to process spatial information relative to their own reference frames \cite{randazzo2023steerable}.

The ability to optimize local interaction rules for a prescribed macroscopic morphology raises a fundamental question: What kind of collective dynamics emerges when the optimization procedure specifies only the desired phenotype, but not the mechanism by which it is generated and maintained? In particular, does such optimization merely produce a mechanism for pattern formation, or does it establish a more general dynamical organization of the cellular medium, including properties not explicitly prescribed during training?

In the present work, we address these questions by training an NCA to perform induced morphogenesis and subsequently reverse-engineering its learned collective dynamics. The cells of our model possess multidimensional continuous internal states, intrinsic orientation axes, local gradient-sensing capabilities, and nonlinear regulatory networks. A localized perturbation of a single cell acts as a morphogenetic organizer, initiating the self-organization of a pre-existing, dynamically active cellular medium. The spatial signaling fields are not externally prescribed but emerge from the collective dynamics of the cells themselves.

Rather than regarding the trained NCA merely as a computational mechanism for generating a target pattern, we investigate it as a high-dimensional nonlinear dynamical system. Our analysis addresses the spatial propagation of organizer-induced signals, the temporal order of cellular differentiation, the state dependence of developmental competence, and the microscopic attractor structure underlying the observable morphology. We furthermore explore alternative forms of spatial organization that emerge without explicit supervision, as well as the ability of the organized medium to maintain and restore its morphological identity under repeated external perturbations.

Our model is not intended to reproduce specific molecular or cellular mechanisms of biological development. In particular, the accessibility of all internal state components of neighboring cells represents a substantial idealization. Moreover, in the present implementation, cellular polarity is prescribed rather than generated through self-organization. Instead, our aim is to identify general dynamical principles of induced morphogenesis, morphological stability, and phenotypic homeostasis that may be largely independent of their specific biological implementation.

\section{Methods}

\subsection{Architecture of the Neural Cellular Automaton}

We consider a neural cellular automaton (NCA) consisting of a two-dimensional square lattice of $L \times L$ cells with $L=24$ and periodic boundary conditions. Each cell interacts exclusively with its four nearest neighbors, forming a von Neumann neighborhood. All cells are governed by the same local update rule, without any explicit dependence on their absolute position within the lattice. An overview of the cellular medium, local dynamics, and training setup is shown in Fig.~\ref{Fig_1}.

Each cell $i$ is characterized by a continuous $D$-dimensional internal state vector $\mathbf{h}_i(t) \in \mathbb{R}^D$, with $D=16$. In addition, each cell possesses an intrinsic orientation, represented by a two-dimensional unit vector
\begin{equation}
    \mathbf{n}_i =
    \begin{pmatrix}
        \cos\theta_i \\
        \sin\theta_i
    \end{pmatrix}.
\end{equation}
The orientation defines a local reference frame with respect to which spatial information from neighboring cells is interpreted. Throughout this study, cellular orientations are fixed in time. During training, they may exhibit static spatial disorder; subsequent dynamical analyses use spatially uniform orientations unless stated otherwise.

Time is discrete, and all cells update their internal states synchronously according to a shared deterministic update function $G$,
\begin{equation}
    \mathbf{h}_i(t+1) =
    G\left(
        \mathbf{h}_i(t),
        \{\mathbf{h}_j(t)\}_{j \in \mathcal{N}_i},
        \mathbf{n}_i
    \right),
\end{equation}
where $\mathcal{N}_i$ denotes the set of four nearest neighbors of cell $i$. All cells participate in the dynamics at all times, irrespective of their internal states.

The collective state of the cellular medium is thus described by the global state vector
\begin{equation}
    \mathbf{H}(t) =
    \left(
        \mathbf{h}_1(t), \ldots, \mathbf{h}_N(t)
    \right)
    \in \mathbb{R}^{ND},
\end{equation}
where $N=L^2=576$ is the total number of cells. For fixed cellular orientations, the system constitutes an autonomous discrete-time dynamical system with a 9216-dimensional state space.

From a dynamical systems perspective, this architecture can be regarded as a generalized coupled map lattice with high-dimensional local state variables. In contrast to conventional coupled map lattices, in which the local maps and their interactions are typically prescribed analytically, the local update function of the present system is parameterized by a neural network and determined through training. The resulting architecture provides a general framework for studying the emergence of collective spatiotemporal organization from learned local interactions.

\subsection{Local Dynamics and Phenotypic Readout}

The local update function $G$ consists of three successive processing stages: the extraction of local spatial information, the nonlinear processing of this information by a neural network, and the modification of the internal cellular state.

To characterize the local environment of a cell $i$, we denote the internal state vectors of its four nearest neighbors by $\mathbf{h}_E$, $\mathbf{h}_W$, $\mathbf{h}_N$, and $\mathbf{h}_S$, corresponding to the east, west, north, and south directions, respectively. From these states, we compute a discrete Laplacian-like term
\begin{equation}
    \mathbf{l}_i =
    \frac{1}{4}
    \left(
        \mathbf{h}_E + \mathbf{h}_W +
        \mathbf{h}_N + \mathbf{h}_S
    \right)
    - \mathbf{h}_i,
\end{equation}
as well as two discrete spatial gradients
\begin{align}
    \mathbf{g}_{x,i} &=
    \frac{1}{2}
    \left(\mathbf{h}_E - \mathbf{h}_W\right), \\
    \mathbf{g}_{y,i} &=
    \frac{1}{2}
    \left(\mathbf{h}_N - \mathbf{h}_S\right).
\end{align}
While the Laplacian-like term characterizes the deviation of the cellular state from its local neighborhood average, the gradient terms encode directional differences in the internal states of neighboring cells.

The spatial gradients are subsequently expressed relative to the intrinsic orientation of the cell, yielding gradient components parallel and perpendicular to its orientation vector,
\begin{align}
    \mathbf{g}_{\parallel,i} &=
    \cos\theta_i\,\mathbf{g}_{x,i}
    + \sin\theta_i\,\mathbf{g}_{y,i}, \\
    \mathbf{g}_{\perp,i} &=
    -\sin\theta_i\,\mathbf{g}_{x,i}
    + \cos\theta_i\,\mathbf{g}_{y,i}.
\end{align}
In this way, each cell perceives directional information about its local environment relative to its own intrinsic reference frame.

The internal state of the cell and the three spatial information terms are concatenated into a $4D$-dimensional perception vector
\begin{equation}
    \mathbf{q}_i =
    \begin{pmatrix}
        \mathbf{h}_i \\
        \mathbf{l}_i \\
        \mathbf{g}_{\parallel,i} \\
        \mathbf{g}_{\perp,i}
    \end{pmatrix}
    \in \mathbb{R}^{4D}.
\end{equation}
For $D=16$, this results in a 64-dimensional representation of the local cellular environment.

The perception vector is processed by a multilayer perceptron (MLP) with a single hidden layer consisting of 64 neurons with rectified linear activation functions (ReLU). The state-modification vector is computed as
\begin{equation}
    \Delta\mathbf{h}_i =
    \mathbf{W}_2\,
    \mathrm{ReLU}
    \left(
        \mathbf{W}_1\mathbf{q}_i + \mathbf{b}_1
    \right)
    + \mathbf{b}_2,
\end{equation}
where $\mathbf{W}_1 \in \mathbb{R}^{64 \times 64}$, $\mathbf{W}_2 \in \mathbb{R}^{16 \times 64}$, and the corresponding bias vectors constitute the trainable parameters of the effective local update function. These parameters are shared by all cells.

The internal cellular state is updated according to
\begin{equation}
    \mathbf{h}_i(t+1) =
    h_{\mathrm{max}}\,
    \tanh\left(
        \frac{
            \mathbf{h}_i(t)
            + \eta\,\Delta\mathbf{h}_i(t)
        }{
            h_{\mathrm{max}}
        }
    \right),
\end{equation}
where $\eta=0.2$ determines the scaling of the state-modification term and $h_{\mathrm{max}}=4$ sets the maximum absolute value of each state component. The hyperbolic tangent is applied element-wise, ensuring that the internal states remain bounded during the dynamics.

In addition to its internal state, each cell is assigned a binary observable state, which we refer to as its phenotypic state. This state is obtained by an affine projection of the internal state vector onto a scalar readout variable,
\begin{equation}
    s_i(t) =
    \mathbf{w}_{\mathrm{out}}^{\top}\mathbf{h}_i(t)
    + b_{\mathrm{out}},
\end{equation}
followed by a threshold operation,
\begin{equation}
    p_i(t) =
    \begin{cases}
        1, & s_i(t)>0, \\
        0, & s_i(t)\leq 0.
    \end{cases}
\end{equation}
The two phenotypic states are visualized as black ($p_i=1$) and white ($p_i=0$) cells, respectively. The readout weights $\mathbf{w}_{\mathrm{out}}$ and the bias $b_{\mathrm{out}}$ are shared by all cells and are optimized during training.

Importantly, the phenotypic state does not enter the local update function and therefore has no direct influence on the dynamics of the cellular medium. The observable morphology of the system is entirely determined by its underlying internal configuration. Consequently, distinct microscopic states may give rise to identical macroscopic morphologies, and the internal cellular dynamics may continue even when the observable morphology remains unchanged.

\subsection{Morphogenetic Objective and Training Procedure}

The neural cellular automaton was trained to develop and maintain a prescribed spatial morphology in response to a localized perturbation of an initially disordered cellular medium. As a target morphology, we chose the capital letter F, a geometrically asymmetric structure that allows us to distinguish different spatial orientations of the same morphology. The target consists of 20 black cells arranged within an $8 \times 8$ region of the lattice, while all remaining cells are required to adopt the white phenotypic state.

At the beginning of each training trajectory, the components of the internal state vectors of all cells are drawn independently from a Gaussian distribution with zero mean and standard deviation $\sigma_h=0.05$. A single cell $i_0$ is then selected uniformly at random from the entire lattice and its internal state is modified according to
\begin{equation}
    \mathbf{h}_{i_0}(0)
    \longrightarrow
    \mathbf{h}_{i_0}(0) + \mathbf{a},
\end{equation}
where the perturbation vector is given by
\begin{equation}
    a_k =
    \begin{cases}
        2, & k=1,\ldots,4, \\
        0, & k=5,\ldots,D.
    \end{cases}
\end{equation}
This localized perturbation acts as a morphogenetic organizer, specifying the position relative to which the target morphology is to develop. Apart from this initial perturbation, the organizer cell is dynamically indistinguishable from all other cells.

For each training trajectory, a global reference orientation $\phi$ is selected from the four possible orientations
\begin{equation}
    \phi \in
    \left\{
        0,\frac{\pi}{2},\pi,\frac{3\pi}{2}
    \right\}.
\end{equation}
The individual cellular orientations are initialized according to
\begin{equation}
    \theta_i =
    \left(\phi + \sigma_\theta z_i\right)
    \bmod 2\pi,
    \qquad
    z_i \sim \mathcal{N}(0,1),
\end{equation}
where the $z_i$ are statistically independent. The angular standard deviation $\sigma_\theta$ is randomly selected for each trajectory from $0^\circ$, $5^\circ$, and $10^\circ$, with probabilities of $0.25$, $0.5$, and $0.25$, respectively. The resulting cellular orientations remain fixed throughout the entire trajectory. This procedure was introduced to promote robustness with respect to local variations in cellular polarity.

The binary target pattern is obtained by rotating the reference F morphology through the angle $\phi$ and translating it to the position specified by the organizer cell. Both operations are performed consistently with the periodic boundary conditions of the lattice. Thus, the target morphology is determined by two independent aspects of the initial configuration: the position of the localized organizer and the reference orientation of the cellular medium. Neither the organizer position nor the target orientation is explicitly provided to the local update function.

During training, the continuous readout variable $s_i(t)$ is transformed into a differentiable phenotypic output by means of the logistic function,
\begin{equation}
    \hat{p}_i(t) =
    \frac{1}{1+\exp[-s_i(t)]}.
\end{equation}
The discrepancy between the resulting morphology and the prescribed binary target pattern $p_i^* \in \{0,1\}$ is quantified by a weighted binary cross-entropy loss,
\begin{equation}
    \mathcal{E}(t) =
    -\frac{1}{N}
    \sum_{i=1}^{N}
    \left[
        \lambda p_i^* \log \hat{p}_i(t)
        +
        (1-p_i^*)\log(1-\hat{p}_i(t))
    \right].
\end{equation}
The weighting factor $\lambda=4$ assigns a higher importance to incorrectly classified foreground cells, partially compensating for the imbalance between black and white cells in the target pattern.

To promote both the formation and the subsequent maintenance of the target morphology, the cellular dynamics is unfolded over $T=128$ synchronous update steps. The morphological loss is evaluated at two sets of observation times,
\begin{align}
    \mathcal{T}_{\mathrm{early}}
    &= \{32,36,40,44,48\}, \\
    \mathcal{T}_{\mathrm{late}}
    &= \{64,80,96,112,128\}.
\end{align}
The total loss assigned to an individual training trajectory is given by
\begin{equation}
    \mathcal{L} =
    \frac{1}{2|\mathcal{T}_{\mathrm{early}}|}
    \sum_{t \in \mathcal{T}_{\mathrm{early}}}
    \mathcal{E}(t)
    +
    \frac{1}{2|\mathcal{T}_{\mathrm{late}}|}
    \sum_{t \in \mathcal{T}_{\mathrm{late}}}
    \mathcal{E}(t).
\end{equation}
Both time windows contribute equally to the optimization objective.

The parameters of the local neural network and the phenotypic readout are jointly optimized using backpropagation through time (BPTT). Gradients are propagated through the entire sequence of 128 cellular update steps, without truncation. Optimization is performed using the Adam optimizer with a learning rate of $10^{-3}$ and a batch size of eight independently initialized cellular media. The four reference orientations are represented equally within each training batch. The global norm of the parameter gradients is clipped to a maximum value of one.

Two independent models were trained from randomly initialized network parameters, each for 4000 optimization steps. Model checkpoints were evaluated at intervals of 500 optimization steps using a separate validation set. The selection criterion required the reliable formation and continuous maintenance of the target morphology under spatially uniform cellular orientations, while additionally favoring robustness against angular disorder. The checkpoint selected for the subsequent dynamical investigations was obtained after 2500 optimization steps of the first independent training run.

Importantly, the optimization objective constrains only the observable morphology at the specified observation times. No particular developmental sequence, intracellular organization, spatial signaling mechanism, or microscopic attractor structure is explicitly prescribed. In particular, the maintenance of the target morphology is not enforced by requiring the underlying internal state vectors to become stationary.

Once training is completed, all network parameters are kept fixed. Unless otherwise specified, subsequent dynamical investigations are performed with spatially uniform cellular orientations, $\theta_i=0$. The trained cellular medium is thus studied as an autonomous nonlinear dynamical system whose collective properties emerge from its learned local interactions.

\subsection{State Comparisons and Developmental Measurements}
\label{sec:analysis_measurements}

All post-training experiments use the selected F model with unchanged weights and readout. We write $\mathcal{G}$ for the synchronous update of the entire tissue, to distinguish it from the local rule $G$. For two tissue states, microscopic distance is measured by the component root-mean-square (RMS) difference,
\begin{equation}
 d_{\mathrm{RMS}}(H,H')=\frac{\|H-H'\|_2}{\sqrt{ND}},
 \qquad \sqrt{ND}=96.
\end{equation}
We additionally use the maximum absolute component difference and the cellwise Euclidean difference $d_i=\|h_i-h_i'\|_2$. Phenotypic error is the Hamming distance between complete binary masks, including all 576 cells. Thus an exact F requires both the correct foreground and a white background. Microscopic identity and phenotypic identity are assessed separately throughout.

Organizer propagation was measured in 64 paired trajectories that share their Gaussian initial field; only one member receives the standard organizer pulse (Fig.~\ref{Fig_2}). Distances use periodic lattice geometry. Nearest-neighbor coupling restricts an influence initiated at the organizer to toroidal Manhattan distance at most $t$ after $t$ updates. Mature spatial organization is also compared directly between the verified white and F fixed points. No state-dependent spatial alignment is used for these comparisons.

Differentiation times were extracted from every binary sample through $t=128$ in 128 independent starts with uniform polarity and 64 with $10^\circ$ angular disorder (Fig.~\ref{Fig_3}). First activation is the earliest black sample. Persistent activation is the earliest sample after which the cell stays black through the observed endpoint. Pairwise ordering includes simultaneous activation rather than forcing a total ranking. For developmental competence, the same 64 unseeded backgrounds were stimulated at different ages $T$, and then observed for 1024 updates (Fig.~\ref{Fig_4}). Formation denotes at least one exact F mask within this interval. The paired response energy is $S(\tau)=\sum_i\|h_i^{\mathrm{pulse}}(\tau) -h_i^{\mathrm{control}}(\tau)\|_2^2$, where $\tau=0$ is immediately after intervention. Detailed spatial, temporal, and intervention protocols are given in the Supplementary Methods.

\subsection{Decoding Position from Cellular States}
\label{sec:position_decoding_methods}

To test whether single-cell states contain spatial information, we trained separate Ridge-regression and small multilayer-perceptron decoders to predict organizer-relative coordinates from a cell's 16 internal components (Supplementary Figures~\ref{Fig_S1}--\ref{Fig_S3}). The decoders receive no neighboring states, coordinates, or orientation as additional inputs. All observations of a given organism remain in the same training, validation, or test split. Feature standardization, hyperparameter selection, and early stopping use training or validation data only. We compare pooled-time, time-specific, and background-only probes with constant and shuffled-label controls. Prediction errors are summarized over held-out organisms, rather than treating cells as independent replicates. These probes are diagnostic readouts and do not alter the NCA; successful decoding alone does not demonstrate a causally used positional representation. Architectures and fitting details are provided in the Supplementary Methods.

\subsection{Fixed Points and Linear Stability}
\label{sec:fixed_point_methods}

Candidate fixed points were obtained from long autonomous trajectories and checked against the unchanged update by evaluating $\mathcal{G}(H^*)-H^*$. Root acceptance required component RMS at most $10^{-12}$ and maximum component at most $10^{-10}$. The homogeneous white state $W$ was additionally checked in the spatially uniform 16-dimensional subspace. The eight F candidates obtained from independent starts were compared in the same coordinates, without translation optimization. Their already sufficiently small residuals made further root refinement unnecessary.

Linear stability was assessed using the full update Jacobian $J=D\mathcal{G}(H^*)$, including the residual connection and all nonlinear derivatives, with orientations held fixed. The five local $16\times16$ derivative blocks per cell were assembled into a sparse $9216\times9216$ matrix. Jacobian actions were checked against automatic differentiation and central finite differences. At $W$, translation invariance permits an exact discrete Fourier decomposition into 576 $16\times16$ symbols. At the spatially organized F state, a complete dense eigenvalue calculation was checked against leading eigenpairs computed by Arnoldi iteration. Stability is assessed by the discrete-time criterion $\rho(J)=\max_j|\lambda_j|<1$; the slowest eigenmode's relaxation time is $-1/\log\rho(J)$, in updates. This is a finite-lattice numerical analysis, rather than a certified interval bound.

Nonlinear return tests perturbed each root along eight Gaussian directions and selected eigenmode directions, normalized to unit component RMS. Initial RMS amplitudes were $10^{-7}$, $10^{-5}$, and $10^{-3}$. The original autonomous dynamics was then compared with $\delta H(t)=J^t\delta H(0)$. A microscopic return required 32 consecutive states within RMS $10^{-10}$ and maximum-component $10^{-8}$ of the original root. A stationary candidate instead satisfies these bounds for its outgoing update difference $\mathcal{G}(H)-H$ over the final 32 states. The latter criterion alone does not establish local stability. Solver checks, perturbation construction, observation horizons, and precision controls are specified in the Supplementary Methods.

\subsection{Shared Development and Microscopic Individuality}
\label{sec:pca_methods}

Principal component analysis (PCA) in Fig.~\ref{Fig_5} uses eight complete tissue trajectories at 14 archived times. Each state is flattened into 9216 features in identical organizer-relative coordinates. A single PCA is fitted to all 112 organism--time samples after joint feature centering, without feature standardization. Every archived sample has equal weight; this weights recorded times equally rather than weighting by elapsed time. All trajectories are projected into this common basis.

To separate individual deviations from shared development, we define $\overline H(t)=K^{-1}\sum_kH_k(t)$ and $\delta H_k(t)=H_k(t)-\overline H(t)$, with $K=8$. A separate common PCA is fitted to the residual vectors. Individuality is also quantified without dimensional reduction by
\begin{equation}
 V(t)=\frac{1}{KND}\sum_{k=1}^K\|\delta H_k(t)\|_2^2.
\end{equation}
No Bessel correction or time-dependent amplitude normalization is applied. Residual PCA coordinates are deviations from a moving ensemble mean; they are not distances to a fixed point. Near rounding precision, dispersion is evaluated using reference-centered differences and checked by an independent pairwise-distance identity.

\subsection{Exploration of Alternative Morphologies}
\label{sec:morphology_search}

To explore states between the known roots, we initialized the full microscopic field at $H(\alpha)=(1-\alpha)W+\alpha F^*$ for 101 equally spaced $\alpha\in[0,1]$ and evolved it autonomously (Fig.~\ref{Fig_6}). This interpolates every state component, not the binary phenotype or a separately maintained organizer. Additional sampled transitions were refined by midpoint subdivision. Known-root return and numerical stationarity were evaluated separately.

Organizer-free exploration used random initial fields of several distributions and amplitudes, retaining the prescribed uniform polarity (Fig.~\ref{Fig_7}). A float32 screening campaign was followed by longer float64 replays of a deliberately selected subset. Binary morphologies were catalogued modulo toroidal translations; rotations and reflections remained distinct. Phenotype classes were kept separate from microscopic state comparisons. Initialization families, screening thresholds, and replay selection are detailed in the Supplementary Methods. The selected replays illustrate possible outcomes and are not an unbiased sample for estimating their frequencies.

\subsection{Repeated Perturbations and Recovery}
\label{sec:homeostasis_methods}

Homeostasis experiments start at the verified F fixed point (Fig.~\ref{Fig_8}). At each of 4096 driven updates, an independent Bernoulli event with probability $P$ determines whether one uniformly selected cell receives a 16-component Gaussian increment of component standard deviation $\sigma$, immediately before the autonomous update. No clipping is applied. Orientations and readout remain unchanged. The 42 parameter combinations each contain 16 replicates, with random schedules paired across conditions. All runs are then observed for 4096 unforced updates; only unresolved cases receive longer observation, reported separately.

We distinguish ordinary states $H(t)$, instantaneous perturbed states $H^+(t)$, and subsequent states $H(t+1)=\mathcal{G}(H^+(t))$. The driven microscopic summary is the per-run mean RMS distance from $F^*$ over ordinary states $H(1),\ldots,H(4096)$; condition maps show its median across replicates. Phenotypic retention is the fraction of these states with an exact F mask, averaged across replicates. Damage episodes are consecutive ordinary states with nonzero Hamming error. Microscopic return uses the 32-state criterion above and is distinct from shape recovery. Episodes and returns not completed within an observation window are treated as censored, not as evidence of irreversible escape.

\subsection{Statistical and Numerical Reporting}
\label{sec:statistics_methods}

Independent initial fields, or independent pulse schedules for fixed-root experiments, are the units of replication. Cells and time samples are not treated as independent experimental replicates. Figures identify whether variation is shown as sample SD, empirical quantiles, or a confidence interval. Binomial proportions use pointwise Wilson
95\% intervals. Bootstrap intervals resample complete organisms or
schedules, preserving the pairing across compared conditions.

Training, early developmental surveys, and organizer-free screening used float32; root verification, spectra, PCA trajectories, and the repeated-perturbation experiments used float64, with precision controls as detailed in the supplement. Stored initial values were promoted without redrawing them for paired precision comparisons. Display floors on logarithmic axes do not change the underlying measurements or event definitions. Conclusions about persistence, return, and nonreturn refer to the stated finite observation windows.

\subsection{AI-Assisted Research Workflow}
\label{sec:ai_workflow}

OpenAI ChatGPT and Codex assisted with the discussion of experimental and analysis protocols, implementation and debugging of simulation and analysis code, numerical verification scripts, and programmatic figure preparation under author direction. Numerical results were obtained by executing the specified cellular dynamics and analysis procedures on recorded model checkpoints and state archives; language-model responses were not treated as numerical observations. Verification included checkpoint and data hashes, fixed random seeds, comparisons with the original update rule, independently implemented numerical checks, and reconstruction of plotted quantities from archived arrays, as detailed above and in the Supplementary Methods. The tools also assisted with drafting and editing manuscript text. Tool identification and the available model-version information are disclosed in Section~\ref{sec:ai_use}.

\section{Results}

\subsection{Biological Process of Interest}

We aim to develop a highly simplified model of induced morphogenesis in a planar sheet of biological cells. Each cell is intrinsically polarized, establishing a local reference frame relative to which spatial gradients of chemical or electrical signals from neighboring cells can be sensed. For simplicity, we assume that all cells are initially polarized approximately along a common direction. This collective polarity breaks the rotational symmetry of the tissue and provides a global directional cue for morphogenesis.

Although all cells share the same genetic information, each cell possesses an individual, high-dimensional internal state reflecting its biochemical, regulatory, and epigenetic conditions. This state evolves according to a common set of genetically encoded rules. Importantly, through intercellular communication, the dynamics of each cell also depends on the internal states of its immediate neighbors, giving rise to the possibility of collective self-organization. The instantaneous internal state of each cell determines its observable phenotype.

Initially, the internal states of the cells are assumed to be randomly distributed and spatially uncorrelated. At a particular point in time, the internal state of a single, randomly selected cell is externally modified in a prescribed manner, turning this cell into a morphogenetic organizer. This localized intervention is intended to initiate a gradual reorganization of the surrounding tissue, ultimately giving rise to a prescribed, spatially structured pattern of cellular phenotypes. Once established, this morphology should persist autonomously and exhibit a certain degree of robustness against external perturbations.

The desired morphogenetic process should be largely independent of the position of the organizer and robust with respect to variations in the random initial conditions. Moreover, the orientation of the emerging morphology should be determined by the collective polarity of the tissue. Thus, both the position and the orientation of the target morphology can be controlled through two independent features of the initial tissue configuration: the location of the organizer and the prevailing direction of cellular polarization.

\subsection{Modeling Decisions}

We model the biological system described above using an NCA consisting of a regular square lattice of $24\times24$ cells with periodic boundary conditions in both spatial directions (Fig.~\ref{Fig_1}a). The square lattice introduces two preferred spatial axes, defined by its rows and columns, and thus reduces continuous rotational symmetry to a discrete fourfold symmetry. Accordingly, we restrict the global reference orientation of cellular polarization to the four cardinal directions $+x$, $-x$, $+y$, and $-y$, while allowing for small random deviations in the orientations of individual cells.

To enable individual cells to make use of this collective directional cue, the spatial gradients of neighboring cellular states are expressed in the local coordinate system of each cell, rather than in that of the lattice. Each cell thus perceives gradient components parallel and perpendicular to its own polarization vector. In this way, the same local update rule can give rise to differently oriented target patterns (Fig.~\ref{Fig_1}c), depending on the prevailing polarization of the tissue, without any cell having explicit knowledge of the global reference direction.

The internal state of each cell is represented by a 16-dimensional vector (Fig.~\ref{Fig_1}c). Such a relatively high dimensionality is not necessary for induced morphogenesis itself. Indeed, as demonstrated in Supplementary Figure~\ref{Fig_S24}, robust formation and maintenance of the target morphology can be achieved with only two internal state components per cell. However, the larger number of internal degrees of freedom provides a flexible framework for exploring additional cellular and collective capabilities in future studies.

For simplicity, we do not distinguish between internal cellular states and intercellular communication signals. Instead, we assume that the entire state vector of each cell is accessible to its immediate neighbors. The 16 state components can thus be regarded as 16 coupled morphogenetic fields extending across the tissue and evolving through local cellular interactions.

For each of these fields, a cell senses the longitudinal and transverse gradients relative to its intrinsic reference frame, as defined by its polarization vector. In addition, it computes a discrete Laplacian-like term measuring the difference between the average field value of its immediate neighbors and its own value. Together, these quantities characterize the local spatial environment of the cell (Fig.~\ref{Fig_1}b).

Each cell integrates this information with its own internal state by means of a small trainable neural network, which receives the resulting 64-dimensional perception vector and produces a 16-dimensional state-modification vector (Fig.~\ref{Fig_1}b). This vector, scaled by a constant update factor, is added to the current internal state. A smooth saturation function prevents the state components from growing without bound. All cells share the same neural network parameters and update their states synchronously. The collective dynamics of the tissue thus emerges entirely from repeated local interactions governed by a common set of trainable rules. The observable phenotype of each cell (black or white) is determined by a trainable affine projection of its internal state vector onto a scalar value, followed by a threshold operation at zero, and does not directly influence the cellular dynamics.

As a target morphology, we choose the capital letter F, whose geometric asymmetry allows us to distinguish between different spatial orientations (Fig.~\ref{Fig_1}c). At the beginning of each training trajectory, all internal state components are initialized with small random values. A randomly selected cell is then turned into a morphogenetic organizer by adding a constant value of 2 to the first four components of its state vector. The position of this seed cell and the prevailing polarization of the tissue determine the desired position and orientation of the target pattern. The training objective is defined exclusively at the phenotypic level: the tissue is required not only to develop the prescribed pattern within a given time window but also to maintain it during subsequent updates. No constraints are imposed on the underlying microscopic configuration or its temporal evolution. The parameters of the cellular update network and the phenotypic readout are jointly optimized by backpropagation through time (BPTT) over developmental trajectories of 128 updates.

\subsection{Induced and Spontaneous Morphogenesis}

After training, the NCA reliably performs the desired induced morphogenesis. In an independent test comprising 64 randomly initialized tissues with varying organizer positions and all four global polarization directions, the prescribed F morphology was formed within 48 updates and subsequently maintained without any phenotypic error until the end of the observation period at 256 updates. Remarkably, the same success rate was obtained in the presence of moderate angular disorder ($\sigma_\theta=5^\circ$). Even with substantially larger deviations from the global reference orientation ($\sigma_\theta=10^\circ$), all 64 tissues successfully developed the target morphology, and 59 maintained it throughout the entire subsequent observation period. Thus, the learned morphogenetic process is highly robust with respect to variations in the initial cellular states, the position of the organizer, and local deviations in cellular polarity.

Depending on its initial configuration, the same trained cellular medium can exhibit remarkably different developmental behaviors. In the absence of an organizer, weak initial fluctuations ($\sigma_h=0.05$) gradually decay, and the tissue relaxes toward a spatially homogeneous white state (Fig.~\ref{Fig_1}d). Introducing an organizer into an otherwise identically initialized tissue fundamentally changes its developmental trajectory, giving rise to the prescribed F morphology (Fig.~\ref{Fig_1}e). The paired developmental trajectories are shown in Supplementary Video~\ref{Video_1}. Interestingly, when the initial fluctuations are sufficiently strong ($\sigma_h=2$), the tissue can spontaneously develop alternative spatial patterns even in the absence of an organizer (Fig.~\ref{Fig_1}f). Thus, although the cellular medium has been trained exclusively to generate and maintain a particular target morphology, its learned local interaction rules support a considerably broader repertoire of collective self-organization. In the following, we investigate the dynamical mechanisms underlying these different developmental outcomes.

\subsection{Reorganization of the Cellular Medium}

How does the initial modification of a single cell bring about the coordinated differentiation of an entire group of cells? To address this question, we first investigate how the influence of the organizer spreads through the cellular medium. Since the internal dynamics of the tissue is not necessarily reflected in its visible phenotype, we compare the full internal states of two initially identical tissues, only one of which receives the organizer perturbation. For each cell, we measure the Euclidean distance between its two internal state vectors as a function of time. This allows us to visualize the spatial extent and magnitude of the organizer-induced reorganization independently of any visible cellular differentiation (Fig.~\ref{Fig_2}a).

Initially, the difference between the two tissues is confined to the organizer cell itself. After a single update, however, its four immediate neighbors already exhibit substantial changes in their internal states. Interestingly, the magnitude of these changes differs considerably between the four spatial directions (Fig.~\ref{Fig_2}b). Thus, even before the first cell visibly differentiates, the organizer induces an anisotropic response in the surrounding medium. This directional asymmetry emerges from the learned local interaction rules operating within the polarized tissue.

We next investigate how rapidly the influence of the organizer propagates to more distant cells. Since each cell interacts exclusively with its immediate neighbors, the perturbation can advance by at most one lattice step per update. Within this geometrically defined causal boundary, however, the magnitude of the response is determined by the learned cellular dynamics. As shown in Fig.~\ref{Fig_2}c, the initially localized perturbation rapidly develops into a spatially extended reorganization of the medium, reaching regions far beyond those that will eventually become visibly differentiated.

This observation raises the question of whether the surrounding tissue merely participates transiently in the formation of the F or whether its internal organization is permanently altered by the morphogenetic process. To investigate this, we compare the internal states of a fully developed F-bearing tissue with those of the relaxed, homogeneous tissue that develops in the absence of an organizer (Fig.~\ref{Fig_2}d). Although the visible F consists of only 20 black cells, substantial differences in internal states are also found in the surrounding white tissue. In fact, 375 of the 556 phenotypically white cells exhibit a state-vector difference of at least $10^{-3}$. Nevertheless, approximately 95.8\% of the total squared state difference is concentrated within the F and its immediate neighborhood.

The visible morphology thus represents only a small part of a much more extensive microscopic organization of the cellular medium. Even cells that do not visibly differentiate participate in this reorganization and retain an altered internal state after morphogenesis is complete. These findings motivate us to examine whether the emergence of the visible morphology itself follows a similarly organized temporal process.

\subsection{Developmental Sequence}

During training, the cellular medium is rewarded for producing and maintaining the correct target morphology, but no particular sequence of cellular differentiation is prescribed. This raises an interesting question: Does each tissue find its own developmental pathway toward the target morphology, or does the learned dynamics give rise to a characteristic developmental sequence that is largely independent of the random initial conditions?

To obtain a first impression of the variability of the developmental process, we compare the emerging morphologies of three independently initialized tissues at different points in time (Fig.~\ref{Fig_3}a). Despite their different microscopic initial configurations, the three tissues follow remarkably similar developmental pathways. Interestingly, the organizer itself remains phenotypically white, while the cell immediately above it is the first to turn black. From there, the middle horizontal bar of the F begins to develop, followed by the remaining parts of the letter. During this process, transient morphological structures can appear and subsequently disappear before the final target pattern is established.

To characterize this developmental sequence more systematically, we determine for each of the 20 target cells the time at which it first adopts the black phenotype. The spatial distribution of the median differentiation times across 128 independently initialized tissues reveals a characteristic temporal organization of morphogenesis (Fig.~\ref{Fig_3}b). Rather than progressing through a simple outward expansion of the differentiated region, the development proceeds in a spatially nontrivial manner, with different parts of the target morphology emerging at different times.

We next investigate how reproducible the differentiation times of individual cells are across different realizations and to what extent they are affected by local deviations in cellular polarity (Fig.~\ref{Fig_3}c). For uniformly polarized tissues, the variability in differentiation times is remarkably small. Even in the presence of substantial angular disorder ($\sigma_\theta=10^\circ$), the characteristic temporal organization of the developmental process is largely preserved, although some cells exhibit considerably greater variability in their differentiation times.

Finally, we examine whether this reproducibility extends to the relative temporal order in which different cells differentiate. For each of the 190 possible pairs of target cells, we determine how frequently one cell differentiates before, after, or simultaneously with the other (Fig.~\ref{Fig_3}d). In uniformly polarized tissues, 153 of these pairwise temporal relations remain identical across all realizations. Even with angular disorder, 131 invariant relations are found. Thus, although there is no unique, strictly sequential order of cellular differentiation, the learned dynamics establishes a highly reproducible partial temporal order.

Taken together, these observations demonstrate that training a cellular medium to generate a particular spatial organization can simultaneously give rise to a characteristic temporal organization of its developmental process. The tissue appears to have acquired an implicit developmental program, even though no such program was explicitly specified during training. This raises the further question of whether the ability to execute this program is a permanent property of the learned medium or depends on its current internal dynamical state.

\subsection{Developmental Competence}

In the experiments described so far, the organizer was introduced at the very beginning of the developmental process, when the internal cellular states were still close to their random initial values. However, as in biological tissues, the ability of the cellular medium to respond to an organizer may depend on its current developmental state. To investigate this possibility, we allow the tissue to evolve autonomously for a certain number of updates before introducing the organizer. Importantly, the tissue remains phenotypically white throughout this initial period, so that any changes in its responsiveness must originate from changes in its hidden internal organization.

Figure~\ref{Fig_4}a illustrates the striking difference between the responses of a freshly initialized tissue and a tissue that has already evolved for 16 updates. While the organizer readily induces the formation of the F in the former case, the same localized perturbation fails to initiate any visible morphogenesis in the latter. Thus, despite their identical appearance, the two tissues differ fundamentally in their capacity to respond to the organizer.

To determine how rapidly this developmental competence is lost, we systematically vary the time at which the organizer is introduced (Fig.~\ref{Fig_4}b). Surprisingly, the temporal window during which the tissue is responsive to the organizer is extremely narrow. All 64 independently initialized tissues successfully develop the target morphology when the organizer is introduced at $T=0$ or $T=1$. In contrast, none of the tissues develops the F at any of the tested tissue ages $T\geq4$, even when observed for 1024 subsequent updates.

What happens inside the tissue during this brief period that makes it unresponsive to the organizer? To obtain a first indication of the underlying processes, we examine the temporal evolution of the spatially averaged internal state vector in the absence of an organizer (Fig.~\ref{Fig_4}c). Although the tissue remains visibly unchanged, its internal state undergoes a substantial reorganization, gradually approaching a homogeneous stationary configuration. Interestingly, developmental competence is already lost at a very early stage of this relaxation process, long before the stationary state is reached.

To further elucidate the dynamical nature of developmental competence, we compare the propagation of the organizer-induced perturbation in a freshly initialized tissue and in a fully relaxed tissue. As before, we quantify the response by comparing the internal states of otherwise identical tissues with and without the organizer. Figure~\ref{Fig_4}d reveals two fundamentally different behaviors. In the freshly initialized tissue, the initially localized perturbation is strongly amplified, eventually giving rise to a persistent reorganization of the cellular medium. In the relaxed tissue, by contrast, the perturbation evokes only a transient response that gradually decays, leaving the original microscopic configuration essentially unchanged.

These findings suggest that developmental competence is not simply encoded in the learned cellular interaction rules but is an emergent property of the current dynamical state of the tissue. The same cellular medium, governed by exactly the same local rules, can either amplify an organizer signal into a persistent spatial organization or suppress it through relaxation. This observation motivates a closer investigation of the attractor structure underlying the different developmental outcomes of the learned cellular medium.

\subsection{Morphogenetic Attractors, Microscopic Individuality, and Stability}

The preceding observations suggest that the different developmental outcomes of the cellular medium may be understood in terms of its underlying attractor structure. We therefore investigate whether the homogeneous white tissue and the fully developed F morphology correspond to stationary configurations not only at the phenotypic but also at the microscopic level. To this end, we allow the cellular medium to evolve autonomously over extended periods of time, both with and without an initial organizer. In both cases, the internal dynamics gradually comes to rest, giving rise to two fundamentally different fixed points of the same dynamical system (Fig.~\ref{Fig_5}a). While all cells adopt the same internal state in the homogeneous white configuration $W$, the organized configuration $F^*$ exhibits a characteristic spatial distribution of internal cellular states.

Interestingly, the establishment of a stationary morphology and the convergence toward a microscopic fixed point occur on very different time scales. As illustrated in Fig.~\ref{Fig_5}b, the visible F morphology is already fully established after approximately 30 updates. Beneath this apparently stationary phenotype, however, the internal states of the cells continue to evolve over hundreds of additional updates. Thus, although training rewards the maintenance of a stationary phenotype, the learned dynamics goes considerably further by establishing a stationary microscopic organization.

This observation raises the question of whether independently initialized tissues merely converge to the same microscopic fixed point or whether they also follow similar trajectories through the high-dimensional state space. To visualize these trajectories, we perform a principal component analysis (PCA) of the complete tissue states recorded during eight independent realizations of induced morphogenesis (Fig.~\ref{Fig_5}c). Remarkably, the first two principal components account for 99.27\% of the total state variation. Within this low-dimensional projection, the eight trajectories are almost indistinguishable, suggesting that the collective dynamics is largely dominated by a common developmental process.

However, this dominant collective process may conceal interesting differences in the microscopic development of individual tissues. To reveal these differences, we subtract the instantaneous ensemble-average state from each individual tissue state and perform a separate PCA on the resulting residual vectors (Fig.~\ref{Fig_5}d). This representation reveals distinct individual trajectories that are barely discernible in the original projection. Although all tissues develop the same morphology, each realization thus possesses a certain degree of microscopic individuality during its development.

One might expect these individual differences to decrease continuously as the tissues approach their common attractor. Surprisingly, however, this is not what we observe. Quantifying microscopic individuality by the dispersion of the tissue states around their instantaneous ensemble average, we find that the differences between individual realizations are initially amplified rather than suppressed (Fig.~\ref{Fig_5}e). At $t=16$, the recorded dispersion exceeds its initial value by approximately 81\%. Only during the subsequent development does microscopic individuality gradually disappear, eventually reaching the level of numerical precision. The emergence of a reproducible morphology is therefore compatible with a transient increase in microscopic diversity.

Having identified two microscopic fixed points of the learned cellular medium, we next investigate their dynamical stability. For this purpose, we linearize the collective dynamics around each fixed point and compute the complete eigenvalue spectrum of the corresponding $9216\times9216$ Jacobian matrix (Fig.~\ref{Fig_5}f). In both cases, all eigenvalues lie strictly within the unit circle, indicating local asymptotic stability. Interestingly, the spatially organized fixed point exhibits substantially slower relaxation dynamics than the homogeneous fixed point, with characteristic relaxation times of approximately 92 and 22 updates, respectively, associated with their slowest eigenmodes.

To complement this linear stability analysis, we directly perturb the microscopic configurations of both fixed points and subsequently observe their autonomous relaxation (Fig.~\ref{Fig_5}g). In all tested cases, the cellular medium returns to its original microscopic fixed point, rather than merely recovering its original phenotype. These experiments confirm that both configurations are locally attracting states of the learned nonlinear dynamics.

Taken together, these findings demonstrate that training a cellular medium to generate and maintain a prescribed phenotype can give rise to a well-defined microscopic attractor structure, even though no such structure is explicitly imposed during training. Moreover, the resulting developmental dynamics combines a highly reproducible collective trajectory with transient microscopic individuality. Having established the coexistence of two stable fixed points, we are naturally led to ask whether these represent the only stationary forms of spatial organization supported by the learned cellular medium, or whether the training process has inadvertently created a much richer repertoire of morphogenetic attractors.

\subsection{Alternative Stationary Morphologies}

So far, we have identified two stable microscopic configurations of the learned cellular medium: the homogeneous white state $W$ and the spatially organized state $F^*$. However, there is no obvious reason why the learned dynamics should support only these two forms of organization. To explore the possibility of additional stationary morphologies, we systematically investigate the region of the high-dimensional state space connecting the two known fixed points.

Starting from the homogeneous white configuration, we gradually modify the internal states of all cells toward those of the fully developed F. More specifically, we construct a series of initial tissue configurations by linearly interpolating between the two microscopic fixed points, using an interpolation parameter $\alpha$ ranging from 0 to 1 (Fig.~\ref{Fig_6}a). Importantly, this interpolation is performed in the full 9216-dimensional state space rather than at the level of the visible morphology. Each of the 101 resulting initial configurations is then allowed to evolve autonomously under the unchanged cellular interaction rules.

If the cellular medium supported only the two previously identified attractors, one might expect a relatively simple outcome: initial configurations sufficiently close to the homogeneous state would relax toward $W$, whereas those sufficiently close to the organized state would converge toward $F^*$. Surprisingly, however, the transition between these two regimes is considerably more complex. As shown in Fig.~\ref{Fig_6}b, a broad intermediate range of initial configurations gives rise to neither of the two known fixed points. Instead, the tissue settles into alternative stationary configurations, with the number of differentiated cells increasing in discrete steps as the interpolation parameter is varied.

To obtain a more intuitive impression of these intermediate states, we visualize their final phenotypic configurations (Fig.~\ref{Fig_6}c). In addition to the two familiar morphologies, we identify nine distinct spatial patterns, containing between 7 and 19 black cells. Although these patterns share certain structural features with the original F morphology, they represent alternative forms of spatial organization that were never explicitly prescribed during training. Moreover, their internal states satisfy our numerical stationarity criterion after 10000 updates, indicating that these morphologies are associated with additional microscopic fixed-point candidates. Their local dynamical stability, however, has not been investigated systematically.

These findings reveal an unexpected property of the learned cellular medium. Training for a single target morphology does not merely establish an attractor corresponding to that particular spatial pattern. Rather, it gives rise to a much richer dynamical organization capable of supporting a variety of stationary morphologies. It is particularly remarkable that this diversity already becomes apparent when exploring only a single straight line through the high-dimensional state space.

Since the initial configurations in this experiment already contain microscopic features of the fully developed F, one might argue that the emergence of alternative morphologies still relies on some degree of pre-existing spatial organization. We are therefore naturally led to ask whether the same cellular medium can also generate structured morphologies spontaneously, starting from entirely random and spatially uncorrelated cellular states, without any organizer or prescribed spatial template.

\subsection{Spontaneous Morphologies From Random Initializations}

The preceding experiment demonstrates that the learned cellular medium supports a variety of stationary morphologies in addition to the target pattern. However, the initial configurations in that experiment already contained elements of the microscopic organization underlying the fully developed F. We now investigate whether the cellular medium is also capable of generating structured morphologies spontaneously, starting from entirely random and spatially uncorrelated internal states, without any organizer.

Figure~\ref{Fig_7}a illustrates three qualitatively different developmental outcomes of such randomly initialized tissues. While weak initial fluctuations decay and the tissue eventually reaches the homogeneous white state, larger fluctuations can give rise to spontaneous spatial organization. Interestingly, the resulting patterns do not necessarily become stationary. While some tissues settle into persistent spatial configurations, others exhibit ongoing morphological changes even after thousands of updates. Thus, the learned cellular medium supports not only spontaneous pattern formation but also persistent spatiotemporal dynamics.

To investigate how the developmental outcome depends on the initial degree of disorder, we systematically vary the amplitude of the Gaussian fluctuations in the initial cellular states (Fig.~\ref{Fig_7}b). While small fluctuations around the origin of the cellular state space almost invariably lead to the homogeneous white configuration, larger fluctuations predominantly give rise to alternative spatial organizations. Interestingly, when fluctuations of comparable magnitude are introduced around the homogeneous white fixed point rather than around the origin, the tissue reliably returns to the homogeneous configuration. Hence, the ability of the medium to spontaneously generate spatial patterns depends not only on the magnitude of the initial fluctuations but also on the region of state space in which these fluctuations occur.

Given the apparent diversity of these developmental outcomes, we next examine the repertoire of spontaneously emerging morphologies more systematically. Across 1120 randomly initialized tissues, we identify 109 distinct binary patterns after accounting for periodic spatial translations (Fig.~\ref{Fig_7}c). Interestingly, this repertoire is far from evenly populated. A particular striped morphology emerges in approximately 69\% of all realizations, whereas many other patterns occur only rarely. Despite the considerable morphological diversity, the isolated F morphology is never recovered exactly at the end of these organizer-free experiments. The organizer therefore appears to play an important role in directing the self-organizing dynamics toward the particular spatial configuration prescribed during training.

Finally, we investigate whether the spontaneously emerging morphologies are associated with stationary microscopic configurations or whether their internal dynamics remains active. To this end, we monitor the magnitude of the microscopic state changes between successive updates over extended periods of time (Fig.~\ref{Fig_7}d). While some configurations exhibit a gradual decay of microscopic activity toward numerical stationarity, others retain substantial activity and continue to change their visible morphology throughout the observation period of 10000 updates. These observations reveal that the dynamical repertoire of the learned medium extends beyond the formation of stationary patterns.

Taken together, these findings suggest that morphogenetic training establishes a cellular medium with an intrinsic tendency toward spatial self-organization, while the organizer directs this tendency toward a particular target morphology. The existence of numerous alternative developmental outcomes raises an important question concerning the robustness of the induced morphology: Once the F has been established, can the tissue maintain its morphological identity in a continually changing and potentially disruptive environment, or do external perturbations readily drive the system toward alternative forms of organization?

\subsection{Morphological Homeostasis}

Once a biological tissue has developed its characteristic morphology, it faces the additional challenge of maintaining this morphology despite internal fluctuations and external disturbances. Given the considerable repertoire of alternative dynamical states supported by our learned cellular medium, it is not obvious how robust the induced F morphology will be against such disturbances. Although we have already established the local stability of the underlying microscopic fixed point, we now investigate the ability of the tissue to maintain its morphological identity under repeated and potentially much stronger perturbations.

To this end, we initialize the tissue in the fully relaxed microscopic configuration $F^*$ and expose it to a continuous sequence of random localized perturbations (Fig.~\ref{Fig_8}a). At each update, with probability $P$, a randomly selected cell receives an additive perturbation of its internal state vector, with independently drawn Gaussian components of standard deviation $\sigma$. After 4096 updates, we discontinue these external perturbations and allow the tissue to evolve autonomously for another 4096 updates. This experimental protocol allows us to investigate both the ability of the tissue to maintain its morphology under continuously disturbing conditions and its ability to recover its original microscopic configuration once the disturbances cease.

Depending on the frequency and strength of the perturbations, we observe three qualitatively different types of behavior, illustrated by the examples in Fig.~\ref{Fig_8}b. In the first example, the tissue is exposed to a random perturbation at every single update ($P=1$, $\sigma=1$). Despite the resulting persistent fluctuations of its internal cellular states, the visible F morphology remains entirely intact. Once the perturbations cease, the internal states gradually relax toward their original microscopic configuration. Thus, a stationary morphology can be maintained even in a tissue whose internal dynamics is far from stationary.

In the second example, stronger but less frequent perturbations occasionally cause visible damage to the morphology. Interestingly, the tissue can spontaneously repair such damage within a few updates, even while the sequence of external perturbations continues. This behavior represents a form of regenerative homeostasis that emerges without explicit training for damage repair. In the third example, however, repeated strong perturbations lead to persistent morphological changes, and the tissue does not recover its original microscopic configuration within the subsequent observation period.

To characterize the robustness of the cellular medium more systematically, we vary both the probability and the amplitude of the perturbations and investigate 16 independent realizations for each parameter combination (Fig.~\ref{Fig_8}c). As expected, the average microscopic deviation from the original fixed point generally increases with both perturbation frequency and amplitude. However, the parameter region in which the tissue maintains its visible morphology extends well into the regime of substantial microscopic fluctuations. Moreover, for a broad range of perturbation conditions, the tissue eventually recovers its original microscopic configuration after the external disturbances are discontinued.

These observations suggest that the microscopic deviation from the original fixed point is not necessarily a good indicator of morphological integrity. To examine this relationship more directly, we compare the fraction of time during which the target morphology is perfectly maintained with the average microscopic deviation from $F^*$ across the different perturbation conditions (Fig.~\ref{Fig_8}d). The results reveal a considerable tolerance of the visible morphology toward deviations in its underlying microscopic organization. Phenotypic homeostasis therefore does not require microscopic stationarity but can instead be realized through continuously evolving internal cellular states.

Taken together, these findings demonstrate that the learned cellular medium possesses not only the ability to generate a prescribed morphology but also a remarkable capacity to preserve and restore its morphological identity under disturbing environmental conditions. From a dynamical systems perspective, this capacity involves two complementary properties: the tolerance of the phenotypic readout toward microscopic state variations and the tendency of the collective cellular dynamics to return toward an organized attractor. Neither an explicit mechanism of morphological error correction nor a specific microscopic attractor structure was prescribed during training. Both properties emerge from the optimization of local cellular interaction rules for the formation and maintenance of a single target morphology.

\section{Discussion}

\subsection{Vision}

Over the past several years, our research group has extensively investigated recurrent neural networks (RNNs) as a fascinating class of computational systems at the intersection of machine learning, theoretical neuroscience, dynamical systems theory, and information theory \cite{metzner2024quantifying,metzner2025nonlinear,metzner2025organizational}. Much of our interest stems from the inseparability of their computational capabilities and rich internal nonlinear dynamics. Beyond using RNNs to solve tasks, we seek to understand how computation emerges from the collective dynamics of interacting components.

Neural cellular automata naturally extend this research direction. Like RNNs, they are recurrent, trainable dynamical systems, but their explicit spatial organization, local interactions, and shared cellular update rules open a new perspective connecting dynamical systems theory, complexity science, and self-organization. Biological morphogenesis is a particularly promising field in this context. Michael Levin and colleagues have contributed stimulating conceptual and experimental work on developmental bioelectricity, collective cellular information processing, and anatomical homeostasis, offering new perspectives on how cell collectives establish and maintain large-scale spatial organization \cite{Levin2019,Levin2021,Levin2023}.

Our research on morphogenetic NCAs explores a complementary approach to the theoretical investigation of such phenomena. The central idea has two stages. First, we train a cellular system to acquire biologically inspired capabilities without prescribing their microscopic mechanisms. We then reverse-engineer the resulting system to uncover the principles underlying its collective behavior. Related approaches have proven fruitful in the analysis of recurrent neural networks, both in our own research \cite{Metzner2026Illuminating,Metzner2026CorticalMicrocircuits} and in the work of others \cite{SussilloBarak2013,maheswaranathan2019universality}.

A decisive advantage of simulated cellular systems is complete access to their microscopic organization and dynamics. Every state variable, interaction, and developmental trajectory can be recorded and analyzed. Crucially, these quantities can also be selectively manipulated, enabling causal investigations beyond purely observational analyses. An ultimate goal is a coherent mechanistic explanation comprehensible to humans: how initially unstructured cellular states generate spatial signaling fields, how individual cells interpret these fields, how their responses feed back into collective dynamics, and how this interplay establishes and stabilizes a particular morphology.

Beyond investigating how spatial structures form, simulated cellular media could serve as virtual experimental systems for idealized versions of classical developmental experiments. These might involve transplanting cells or entire tissue regions, selectively removing structures, modifying intercellular communication pathways, or introducing competing organizers. By systematically comparing responses across learned systems, we hope to identify principles of developmental competence, regeneration, and morphological homeostasis that transcend specific molecular implementations. Such computational experiments cannot replace biological experiments, but can suggest mechanistic hypotheses and new experimental directions.

In the longer term, an intriguing question is how far the functional repertoire of such artificial multicellular systems can extend beyond morphogenesis. Could a medium also propagate excitation signals, respond selectively to external stimuli, retain information about past events, or coordinate spatially distributed responses? Could distinct functional regions emerge within the same system and cooperate without compromising morphological integrity? Ultimately, these investigations may help bridge the conceptual gap between morphogenetic self-organization and information processing and adaptive behavior in multicellular systems \cite{Levin2023}.

Our broader vision is to use machine learning as a scientific tool for understanding the dynamical principles underlying these capabilities, rather than primarily to construct artificial organisms of increasing sophistication.

\subsection{Summary}

This study was motivated by the question of what collective dynamical organization emerges when a cellular medium learns a relatively simple morphogenetic task. We deliberately chose a simple spatial pattern to focus on the dynamical properties emerging during training rather than on target complexity. The main conceptual findings are summarized below.

\paragraph{Morphogenesis as a collective property of a cellular medium.}

The target morphology emerges through collective reorganization of a pre-existing, dynamically active medium, rather than successive divisions of a seed cell. Morphogenetic capability resides in the tissue as a whole; the organizer provides a localized initial perturbation that initiates and spatially directs development. The morphology's orientation likewise depends on a collective tissue property, its prevailing cellular polarity. Position and orientation can thus be controlled independently without explicitly supplying this information to individual cells.

\paragraph{Hidden spatial organization.}

Visible morphology captures only part of the spatial organization emerging during morphogenesis. The organizer's initially localized influence propagates anisotropically through the medium, changing cellular states far beyond the visibly differentiated region. Even after morphogenesis is complete, many phenotypically unchanged cells retain states distinct from homogeneous tissue. From this perspective, visible morphology is a particular projection of a much richer microscopic spatial organization.

\paragraph{Emergence of a developmental program.}

Although training specifies only the desired spatial pattern and its subsequent maintenance, the learned medium exhibits a highly reproducible differentiation sequence. Independent realizations follow remarkably similar developmental pathways, including the appearance and disappearance of transient morphological structures. Optimizing spatial organization thus also produces temporal organization of the underlying developmental process. In this functional sense, the medium acquires an implicit developmental program without explicit training on one.

\paragraph{Developmental competence as a dynamical property.}

The emergence of a limited window of developmental competence is particularly interesting from a biological perspective. Responsiveness to an organizer depends critically on the tissue's current microscopic state: despite identical phenotypes and local rules, tissues at different developmental stages respond differently to the same stimulus. Freshly initialized tissue amplifies the organizer-induced perturbation into persistent spatial organization, whereas sufficiently mature tissue suppresses it through relaxation. Competence is thus a collective dynamical property of the responding tissue rather than an intrinsic organizer property.

\paragraph{Emergence of microscopic attractors and transient individuality.}

A central finding is that optimization for phenotypic stability can produce microscopic attractors. Although no constraints were imposed on the internal states' temporal evolution, the learned dynamics supports two locally asymptotically stable fixed points, representing homogeneous and spatially organized tissue. Phenotypic stabilization occurs substantially earlier than microscopic convergence, revealing distinct time scales for these two processes.

Convergence to a common microscopic configuration does not entail a monotonic decline in individual differences. Small differences between independent initializations are transiently amplified before disappearing. Reproducible morphogenesis can therefore coexist with a temporary increase in microscopic individuality.

The emergence of microscopic stationarity is noteworthy in view of the untrained cellular media, none of which reached numerical stationarity under the tested conditions (Supplementary Figure~\ref{Fig_S23}). This comparison suggests that microscopic stationarity is associated with a substantial reorganization of collective dynamics through morphogenetic training, rather than being merely intrinsic to the cellular architecture.

\paragraph{Emergence of an untrained morphological repertoire.}

The learned medium supports a broader repertoire than its training target. Even a single straight line connecting the two known fixed points in the high-dimensional state space reveals alternative stationary morphologies. Strong random initial fluctuations can also induce organization without an organizer, yielding stationary configurations or persistent spatiotemporal dynamics. Training a specific morphogenetic capability may thus establish a more general potential for spatial self-organization, whose manifestations depend on the tissue's initial microscopic configuration.

\paragraph{Morphological homeostasis beyond microscopic stationarity.}

The learned medium can maintain morphological identity despite persistent disturbances of its microscopic organization. Its visible morphology may remain entirely unchanged under continual perturbations of internal cellular states. Moreover, suitable perturbation conditions allow the collective dynamics to spontaneously repair temporary morphological damage without explicit regeneration training.

Our findings point toward two complementary dynamical foundations of this homeostasis. First, many microscopic configurations realize the same phenotype, providing tolerance to internal state variation. Second, collective dynamics can reduce deviations from an organized attractor and thereby restore the original morphology. Homeostasis thus preserves a macroscopic identity through an underlying dynamical process, rather than simply preserving a particular microscopic configuration.

\paragraph{Beyond the training objective.}

A striking result is how much additional dynamical organization emerges while a cellular medium learns to form and maintain a seemingly simple morphology. Spatial signaling structures, reproducible developmental sequences, state-dependent competence, microscopic attractors, transient individuality, alternative morphologies, and regenerative behavior all emerge without being explicitly prescribed as part of the training objective.

Methodologically, these findings illustrate the value of training a complex dynamical system to acquire a particular capability and subsequently reverse-engineering the mechanisms and emergent properties of the resulting system. Some of its most interesting scientific properties may be precisely those never intended during its construction.

\subsection{Open Questions and Outlook}

This study represents a first step toward a more systematic investigation of learned morphogenetic systems. The rich dynamical organization emerging from a simple training objective raises questions about its underlying mechanisms, the generality of the observed phenomena, and possible extensions of the medium's functional capabilities.

\paragraph{Toward a mechanistic understanding of morphogenesis.}

Although we have characterized several collective properties, we remain far from a complete mechanistic account of morphogenesis. How do individual cellular state components contribute to the target morphology? Do they encode distinct aspects of spatial information, or is information distributed across the state vector? Do particular combinations act as effective morphogens? How do cells integrate the available spatial information to determine their phenotype, and how do their individual responses contribute to collective signaling fields?

Answering these questions requires a combination of observational and intervention-based analyses. For example, one could modify individual state components, suppress particular contributions to the local update, or temporarily interrupt communication between cell groups. The ultimate challenge is to turn numerical understanding of collective dynamics into an intuitive causal explanation of morphology generation.

\paragraph{Minimal requirements for morphogenesis.}

Reducing the complexity of the cellular system itself may provide a promising route toward mechanistic understanding. Our preliminary investigations suggest that two internal state components per cell already suffice for reliable induced morphogenesis. Reverse-engineering such minimal systems would be especially interesting because their cellular states and spatial distributions can be visualized more directly.

More generally, which architectural elements introduced in the present model are actually required for morphogenesis? How important are the different kinds of spatial information available to each cell, and could simpler intracellular networks achieve comparable results? Identifying minimal sets of sufficient cellular capabilities may expose mechanisms otherwise obscured by the complexity of high-dimensional systems.

\paragraph{Generality of the observed dynamical principles.}

Most detailed dynamical investigations presented here concern a single learned medium. An important next step is therefore to distinguish general morphogenetic properties from those specific to this particular realization. Independently trained systems may acquire the same morphogenetic capability through substantially different microscopic mechanisms.

It would be especially interesting to determine whether microscopic fixed points, reproducible developmental sequences, transient individuality, and alternative stationary morphologies are typical consequences of morphogenetic training. Do these properties persist across target morphologies, lattice sizes, architectures, and training procedures? Systematic comparisons across ensembles of learned media could reveal universal dynamical principles and alternative strategies for solving the same morphogenetic problem.

\paragraph{Self-organized cellular polarity.}

Cellular orientations are externally prescribed and remain fixed throughout the dynamics in this model. This provides a simple common directional reference but represents a substantial biological idealization. A natural extension would allow the orientations themselves to evolve through trainable local interaction rules.

Collective polarity and morphogenetic signaling fields could then mutually influence each other, adding another level of self-organization. Could an initially unpolarized tissue spontaneously establish coherent orientation? Could regions of the same tissue develop distinct local polarities, and could collective polarity recover after substantial external disturbances? Such investigations may illuminate the dynamical interplay of symmetry breaking, tissue polarization, and morphogenesis.

\paragraph{The organization of the morphogenetic state space.}

Our exploration of the high-dimensional state space reveals many stationary and persistently evolving configurations absent from the training objective. Its overall organization nevertheless remains largely unknown. How many attractors does the learned medium support, how are their basins organized, and what determines which morphologies are accessible from different initial conditions?

Of particular interest is whether appropriately designed local perturbations could induce controlled transitions between morphological states. Beyond initiating morphogenesis in initially disordered tissue, an organizer might redirect an already developed tissue toward another spatial configuration. Such a capability would connect morphogenetic attractor dynamics with experimental reprogramming of biological tissues.

\paragraph{Virtual experiments in developmental biology.}

Learned cellular media offer highly idealized settings in which to reproduce classical experiments from developmental biology. For example, one could transplant cells from fully developed tissue into an initially undifferentiated medium, exchange tissue regions between independently developed organisms, introduce multiple competing organizers, or selectively remove parts of an established morphology.

Such experiments could clarify how morphogenetic information resides in individual cells, particular cell groups, or collective tissue organization. They could also reveal how cells change their functional roles in new spatial or dynamical contexts. Comparing responses across learned cellular systems could distinguish spontaneously emerging principles of developmental plasticity from properties requiring additional training objectives.

\paragraph{From morphological homeostasis to functional homeostasis.}

Here, the developed tissue's identity is defined solely by its spatial pattern of binary cellular phenotypes. Biological organisms, however, must preserve functional capabilities as well as morphological structures. An important extension is to investigate whether cellular media can acquire and preserve specific dynamical functions despite microscopic variability and external disturbances.

For example, a tissue could be trained to propagate excitation signals along particular pathways, generate coordinated oscillations, or respond reproducibly to external stimuli. Particularly interesting would be systems that recover these functions after localized damage, even with a changed microscopic configuration. Homeostasis would then encompass the preservation of dynamical and computational functions as well as spatial patterns.

\paragraph{The integration of multiple cellular capabilities.}

Ultimately, we are interested in how far a single learned medium's repertoire can extend. Instead of training separate systems for morphogenesis, regeneration, signal propagation, information storage, and stimulus-dependent responses, we could attempt to integrate these capabilities within one artificial multicellular organism.

This raises fundamental questions about the compatibility of collective functions. Can new capabilities be acquired without disrupting those already established? Can tissue regions spontaneously specialize while remaining dynamically integrated into the organism as a whole? Must cellular state dimension increase with functional diversity, or can shared dynamical mechanisms support multiple functions?

One possible long-term prospect is the gradual construction of artificial multicellular systems increasingly resembling biological organisms. The resemblance need not lie in structural details, but could arise through the integration of morphological, dynamical, and information-processing capabilities.

From a scientific perspective, increasing complexity is not an end in itself. Ideally, each newly acquired capability should be followed by detailed reverse engineering to understand its mechanism and interactions with existing capabilities. Systematically constructing and analyzing increasingly versatile cellular media may thus provide a complementary route toward understanding the general principles underlying the organization of living systems.

\subsection{Relation to Other Work}

\paragraph{From growing cellular automata to morphogenetic media.}

Mordvintsev and colleagues showed that shared, trainable local rules can generate, maintain, and regenerate complex spatial structures \cite{mordvintsev2020growing}. Building on this approach, we shift attention from growth originating at a seed cell to induced morphogenesis in a pre-existing, dynamically active medium. This perspective is conceptually closer to classical experiments on embryonic induction, where an organizer initiates reorganization of surrounding host tissue. The host medium itself therefore becomes central to the investigation.

Every cell remains active regardless of phenotype, allowing us to examine apparently undifferentiated tissue's role in forming and maintaining morphology. The organizer is a transient modification of one cell's state, not a permanent signal source; the subsequent generation and interpretation of spatial signaling fields are accomplished entirely by collective dynamics. This makes the apparently undifferentiated surroundings an integral part of the morphogenetic system. Whereas previous work demonstrates what morphologies NCAs can generate, we focus on the dynamical organization enabling morphogenesis.

\paragraph{Cellular polarity and spatial symmetry.}

Randazzo and colleagues extended growing NCAs with steerable cellular automata, whose cells perceive their environment relative to individual orientation axes \cite{randazzo2023steerable}. This provides a natural way to incorporate intrinsic cellular polarity, an important biological property, into the local perception and interaction rules of cellular automata.

Here, polarity separates two aspects of spatial organization: the organizer determines location, while collective tissue polarity determines orientation. Shared local rules generate differently positioned and oriented morphologies without absolute coordinates. Unlike steerable NCAs with evolving orientations, our model prescribes polarity, separating morphogenesis from collective polarization. Ultimately, combining morphogenesis and collective polarization within a single dynamical framework would be an interesting extension toward more biologically realistic morphogenetic systems.

\paragraph{Pattern formation and positional information.}

Two central concepts in morphogenesis are Turing's spontaneous generation of spatial patterns through local interactions and Wolpert's interpretation of positional information \cite{turing1952chemical,wolpert1969positional}. They are closely connected here: cellular states both generate spatial signaling fields and determine responses to them. The production of spatial information and its interpretation by individual cells are thus parts of the same collective process. Positional information can emerge without an externally prescribed morphogen gradient.

Our findings also differ from classical Turing pattern formation. A Turing instability destabilizes a homogeneous equilibrium through small spatial perturbations, whereas our mature homogeneous state is locally asymptotically stable. The organized state is another stable fixed point of the same system. Induced morphogenesis can thus be understood through multistability and attractor accessibility from different initial conditions, rather than simply homogeneous-equilibrium destabilization.

This connects naturally to developmental competence: an organizer's effect depends on the responding tissue's dynamical state. The same localized stimulus may induce persistent organization at one stage and a rapidly decaying response at another. Its effect depends on both the signal's properties and the dynamical organization of its medium.

\paragraph{Reverse engineering learned dynamical systems.}

Our approach relates closely to studies of trained RNN dynamics. Fixed points and their local dynamics help explain how high-dimensional recurrent systems acquire computational capabilities \cite{SussilloBarak2013,maheswaranathan2019universality}. Successful acquisition of a computational capability is therefore the starting point for scientific analysis, rather than its endpoint: it creates a system whose internal organization can then be investigated.

We apply this perspective to a spatially extended recurrent system tasked with generating and maintaining morphology. Beyond identifying fixed points and their stability, we examine developmental trajectories, transient amplification of individual differences, and responses to interventions. NCAs' spatial organization supports complementary analyses in the whole system's abstract state space and through localized processes in the medium.

\paragraph{Morphological identity and microscopic attractors.}

Kvalsund and Stovold examined the distinction between visible morphological stability and underlying dynamical stability in gecko-generating NCAs \cite{kvalsund2026stability}. Their work shows that a persistent image can coexist with ongoing microscopic dynamics. Following sufficiently strong perturbations, the original visible morphology may recover while the system enters a different microscopic dynamical regime.

Our findings complement this observation: morphological-stability training can also produce genuine microscopic fixed points without an explicit stationarity objective. Repeated perturbations further show that the same medium can retain morphological identity amid persistent microscopic fluctuations. In some cases, morphology recovers without return to the original microscopic configuration within the observation period.

Morphological identity therefore need not imply a unique microscopic state or attractor type. A particular morphology may instead correspond to an entire region of microscopic state space, within which a variety of dynamical processes can sustain the same visible organization. Understanding how such regions of phenotypic equivalence relate to the system's attractor structure remains an interesting challenge for learned morphogenetic systems.

\paragraph{Morphological homeostasis and collective biological regulation.}

Michael Levin and colleagues' work on developmental bioelectricity highlights how cell collectives establish, maintain, and restore large-scale anatomy through distributed physiological regulation \cite{levin2014endogenous,Levin2021}. A stimulating idea is that morphological information may reside in collective physiological states and dynamics, rather than being explicitly specified in individual cells.

Our abstract framework allows related principles to be investigated. Local cellular interactions generate a morphology that can subsequently be maintained and, under suitable conditions, restored after perturbations. No cell has a complete representation of the target, and no explicit error-detection or repair mechanism is implemented. Morphological preservation emerges from learned collective dynamics.

The state components cannot yet be identified with membrane potentials, signaling-molecule concentrations, gene expression, or other biological quantities. The model also omits cell division, migration, and tissue mechanics. Its potential contribution lies at a different level of description. A fully accessible and experimentally manipulable cellular medium allows us to explore general dynamical principles through which local interactions produce morphogenesis, developmental competence, morphological diversity, and anatomical homeostasis.

\section{Additional Information}

\subsection{Author contributions}

CM conceived and supervised the study, and wrote the paper. AS discussed the results, acquired funding and wrote the paper. AM and TK discussed the results, provided resources and wrote the paper. PK conceived the study, discussed the results, acquired funding and wrote the paper.

\subsection{Funding}
This work was funded by the Deutsche Forschungsgemeinschaft (DFG, German Research Foundation): grants KR\,5148/3-1 (project number 510395418), KR\,5148/5-1 (project number 542747151), KR\,5148/10-1 (project number 563909707) and GRK\,2839 (project number 468527017) to PK, and grants SCHI\,1482/3-1 (project number 451810794) and SCHI\,1482/6-1 (project number 563909707) to AS.

For the publication fee we acknowledge financial support by Heidelberg University.

\subsection{Competing interests statement}
The authors declare no competing interests.

\subsection{Data availability statement}
The source code and reproduction instructions are publicly available at \url{https://github.com/krausspk/nca-morphogenesis}. The reproduction snapshot associated with this paper, including numerical data, model weights, and SHA-256 checksums, is available in the \href{https://github.com/krausspk/nca-morphogenesis/releases/tag/reproduction-20261214}{\texttt{reproduction-20261214} release}. The authors' software is released under the MIT License. The authors' research data, model weights, figures, manuscript, and supplementary material are licensed under \href{https://creativecommons.org/licenses/by/4.0/}{Creative Commons Attribution 4.0 International (CC BY 4.0)}.

\begin{samepage}
\subsection{Acknowledgments}
\label{sec:ai_use}

\paragraph{Use of generative artificial intelligence.}

OpenAI's ChatGPT (\url{https://chatgpt.com}) and Codex (\url{https://openai.com/codex/}) were used to assist with research-software development, analysis and verification scripts, figure preparation, and the drafting and revision of manuscript text. The model recorded for the Codex session at final manuscript review was GPT-6.1 Sol (15 December 2026); a complete model-version history of earlier ChatGPT and Codex sessions could not be reconstructed. AI-assisted numerical work was checked against the original model implementation and archived measurements, as described in Section~\ref{sec:ai_workflow}. The authors retain full responsibility for the methods, analyses, interpretation, factual accuracy, and final content of the manuscript.

\end{samepage}

\subsection{Copyright}
The authors retain copyright in their original contributions.

\clearpage
\pdfbookmark[1]{References}{bib}
\bibliographystyle{unsrt}
\bibliography{references}


\clearpage
\begin{figure}[p]
\pdfbookmark[1]{Figures}{mainfigures}
\pdfbookmark[2]{Figure 1. A learned cellular medium capable of induced and spontaneous morphogenesis}{fig1}
\centering
\includegraphics[width=\linewidth]{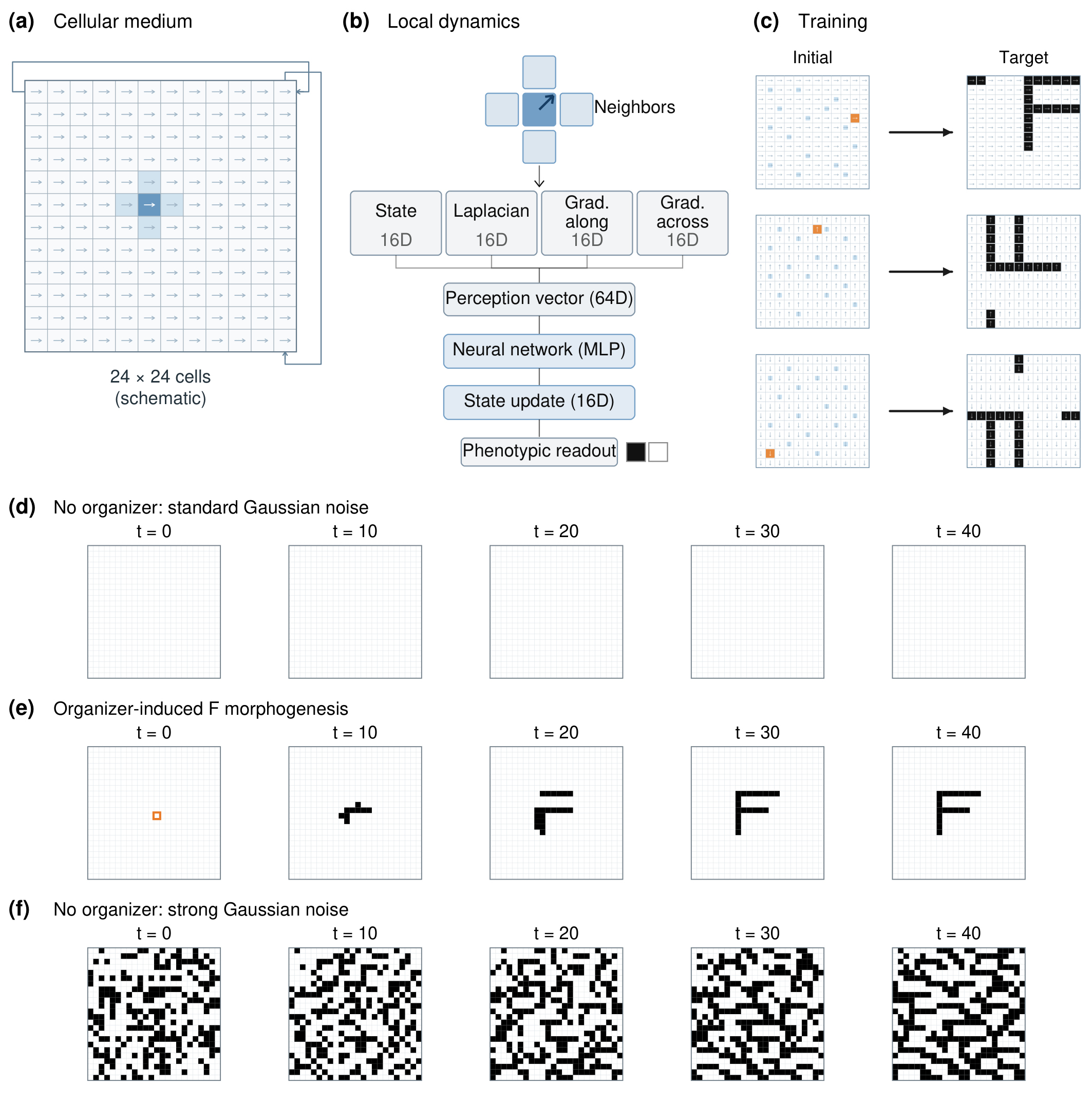}
\caption{ \textbf{A learned cellular medium capable of induced and spontaneous morphogenesis.} \textbf{(a)} A periodic tissue of intrinsically polarized cells interacting with their nearest neighbors. \textbf{(b)} Each cell integrates information about its own internal state and its local environment through a shared neural network. A separate readout determines the visible phenotype without directly influencing the cellular dynamics. \textbf{(c)} During training, the position of a localized organizer (orange) and the polarity of the tissue determine the position and orientation of the target morphology. \textbf{(d--f)} Three different developmental outcomes generated by the same trained cellular medium. \textbf{(d)} Without an organizer, weak initial fluctuations ($\sigma_h=0.05$) relax toward a homogeneous white state. \textbf{(e)} The organizer induces the formation of the prescribed F morphology from the same initial tissue. \textbf{(f)} Strong initial fluctuations ($\sigma_h=2$) give rise to an alternative spatial organization even in the absence of an organizer. }
\label{Fig_1}
\end{figure}

\clearpage
\begin{figure}[p]
\pdfbookmark[2]{Figure 2. The organizer induces a spatially extended and anisotropic reorganization of the cellular medium}{fig2}
\centering
\includegraphics[width=\linewidth]{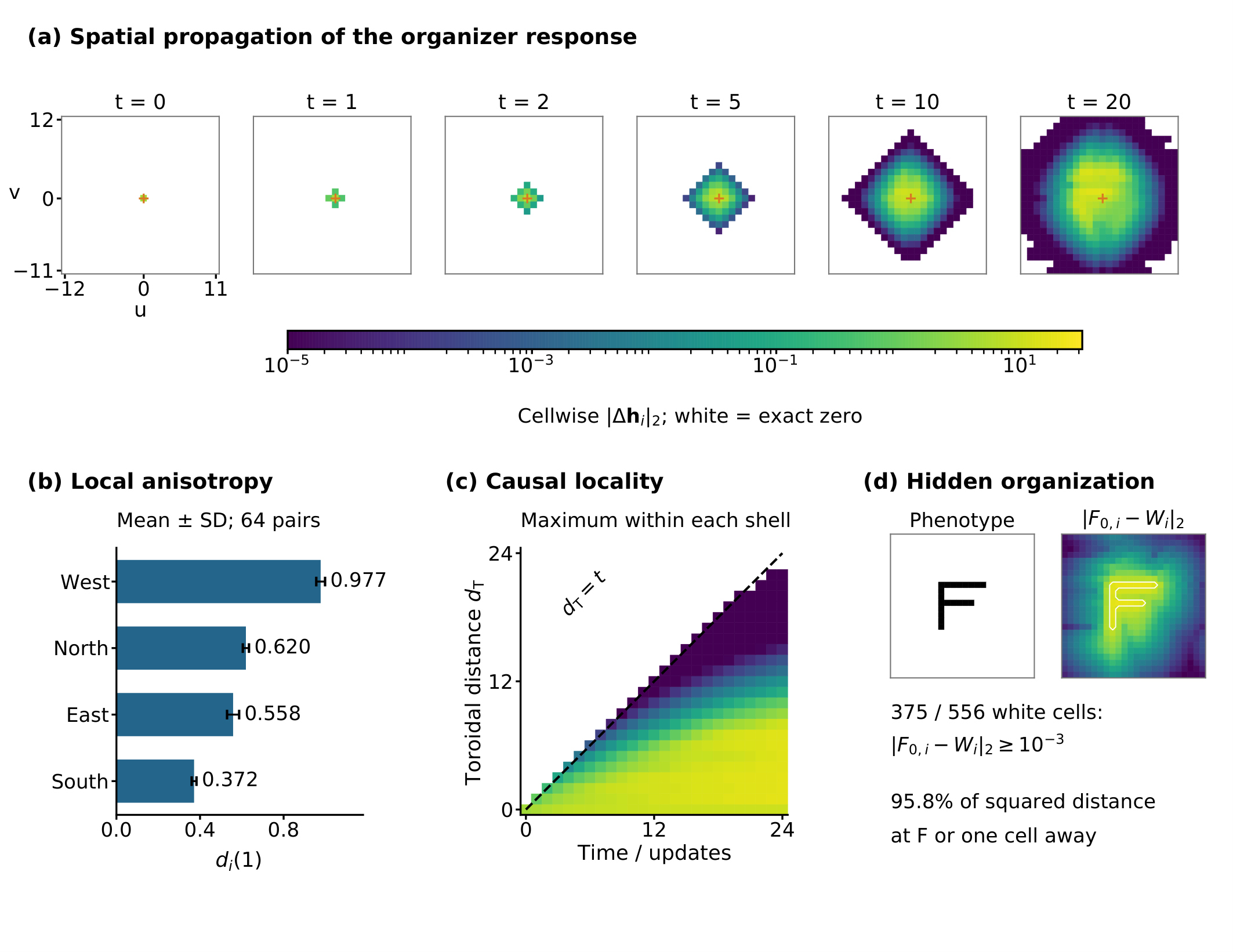}
\caption{ \textbf{The organizer induces a spatially extended and anisotropic reorganization of the cellular medium.} The local response $d_i(t)$ measures the Euclidean distance between the internal states of corresponding cells in otherwise identical tissues with and without an organizer. \textbf{(a)} The initially localized perturbation spreads through the tissue, extending far beyond the region of subsequent visible differentiation. \textbf{(b)} The response of the four neighboring cells is already strongly direction-dependent after a single update, before any visible differentiation occurs (mean and SD over 64 independent realizations). \textbf{(c)} Maximum response as a function of time and toroidal Manhattan distance from the organizer. The dashed line indicates the causal limit imposed by nearest-neighbor interactions. \textbf{(d)} Comparison of the mature F phenotype with its underlying microscopic organization, measured relative to the homogeneous white fixed point. Although 375 phenotypically white cells exhibit state
differences of at least $10^{-3}$, approximately 95.8\%
of the total squared difference is concentrated within the F and its immediate neighborhood. The visible morphology thus represents only part of the spatial organization of the medium. All colored norm maps use a common logarithmic scale. Additional spatial and across-realization analyses are provided in Supplementary Figures~\ref{Fig_S4}--\ref{Fig_S5}. }
\label{Fig_2}
\end{figure}

\clearpage
\begin{figure}[p]
\pdfbookmark[2]{Figure 3. Emergence of a reproducible developmental sequence}{fig3}
\centering
\includegraphics[width=\linewidth]{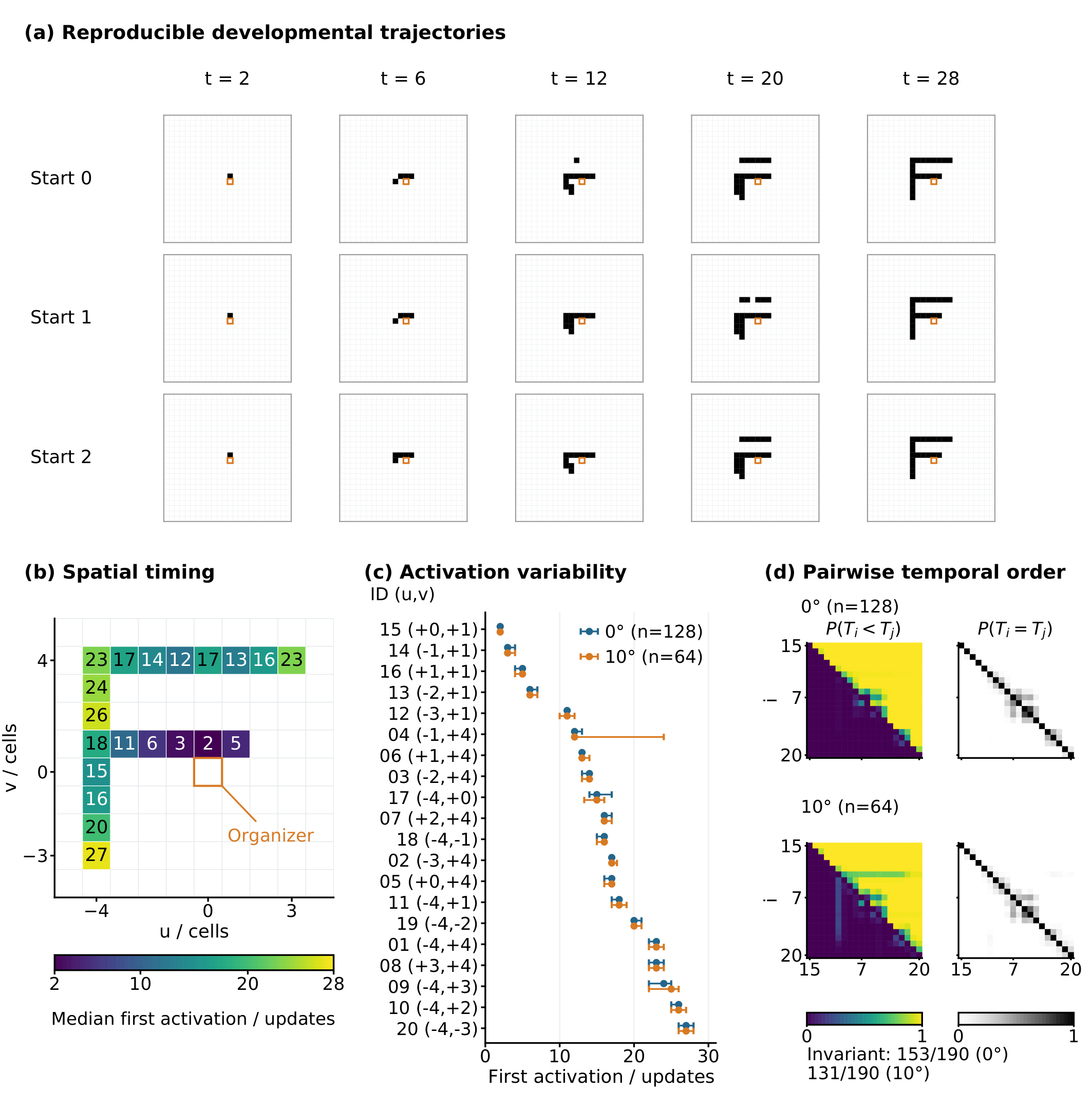}
\caption{ \textbf{Emergence of a reproducible developmental sequence.} \textbf{(a)} Three independently initialized tissues follow remarkably similar developmental trajectories, despite their random microscopic initial conditions. Transient structures arise and subsequently disappear during morphogenesis. \textbf{(b)} Spatial map of the median first activation times of the 20 target cells, revealing a characteristic sequence of cellular differentiation. The orange outline indicates the organizer. \textbf{(c)} The differentiation times vary only slightly between independent realizations, even in the presence of moderate disorder in cellular polarity
(medians and 10--90\% quantiles;
$0^\circ$, $n=128$; $10^\circ$, $n=64$). \textbf{(d)} Pairwise probabilities of earlier and simultaneous activation reveal a highly reproducible, though not strictly sequential, temporal organization. For uniform polarity, 153 of the 190 cell pairs exhibit an invariant temporal relation across all realizations. This number decreases to 131 under angular disorder. The developmental sequence emerges spontaneously from training on the target morphology and is not explicitly prescribed. Further readout, sustained-activation, and background-cell analyses are shown in Supplementary Figures~\ref{Fig_S6}--\ref{Fig_S8}. }
\label{Fig_3}
\end{figure}

\clearpage
\begin{figure}[p]
\pdfbookmark[2]{Figure 4. Developmental competence depends on the hidden dynamical state of the tissue}{fig4}
\centering
\includegraphics[width=\linewidth]{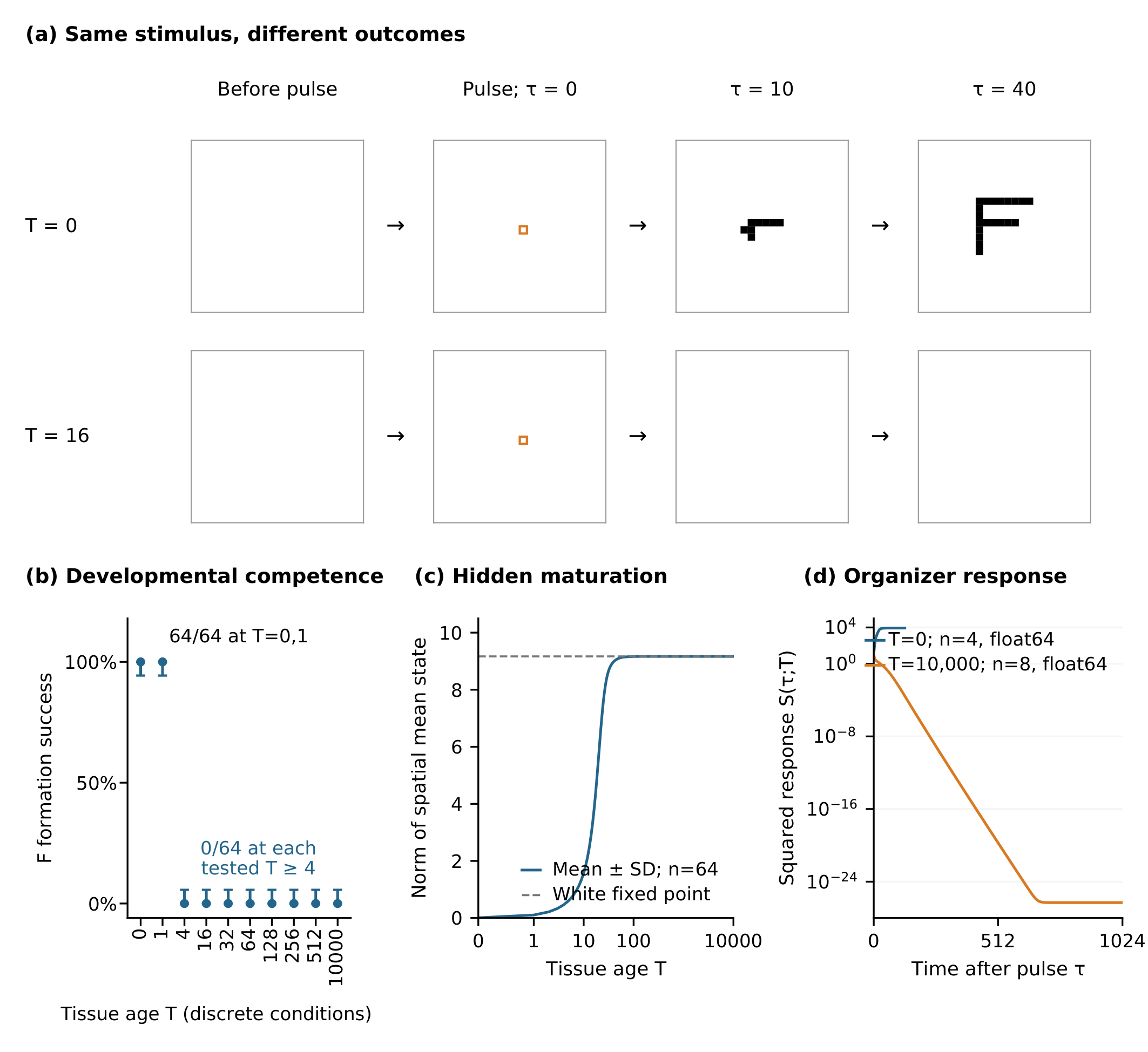}
\caption{ \textbf{Developmental competence depends on the hidden dynamical state of the tissue.} \textbf{(a)} Identical organizer perturbations applied to the same tissue at different stages of its internal development ($T=0$ and $T=16$) produce fundamentally different morphological outcomes, despite identical white phenotypes before the intervention. \textbf{(b)} The capacity to respond to the organizer is restricted to an early developmental window. All 64 tissues successfully form the F morphology when stimulated at $T=0$ or $T=1$, whereas none do so at any tested age $T\geq4$ within 1024 subsequent
updates (Wilson 95\% intervals).
Ages $T=2,3$ were not tested. \textbf{(c)} Beneath its unchanged white phenotype, the unseeded tissue undergoes a substantial internal reorganization toward the homogeneous fixed point. Developmental competence is lost long before this relaxation is complete. The norm of the spatially averaged cellular state is shown as mean and SD over 64 realizations. \textbf{(d)} The competent tissue amplifies the organizer-induced perturbation, whereas the more mature tissue exhibits only a transient response that subsequently decays. The total squared state difference relative to an
unperturbed control is shown as median and 10--90\%
quantiles (early intervention: $n=4$; late intervention: $n=8$). Developmental competence is thus a property of the tissue as a whole rather than of the organizer alone. Late-intervention and precision controls are reported in Supplementary Figures~\ref{Fig_S9}--\ref{Fig_S10}. }
\label{Fig_4}
\end{figure}

\clearpage
\begin{figure}[p]
\pdfbookmark[2]{Figure 5. Morphogenetic attractors, microscopic individuality, and stability}{fig5}
\centering
\includegraphics[width=\textwidth,height=.90\textheight,keepaspectratio]{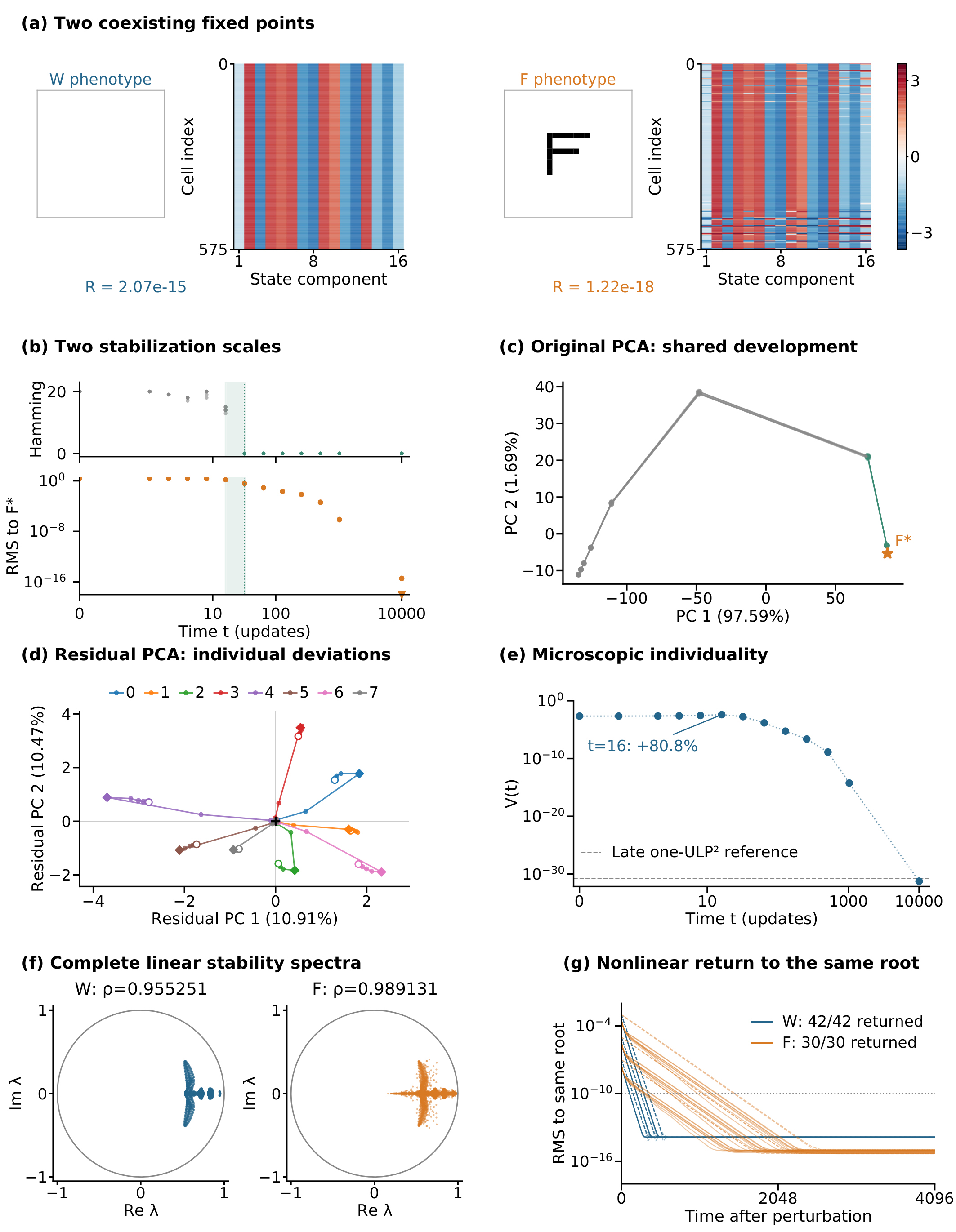}
\caption{\textbf{Morphogenetic attractors, microscopic individuality, and stability.}}
\label{Fig_5}
\end{figure}
\clearpage
\noindent\begin{minipage}{\textwidth}
\captionof*{figure}{\textbf{Figure~\ref*{Fig_5} (continued).} \textbf{Morphogenetic attractors, microscopic individuality, and stability.} \textbf{(a)} The same learned cellular medium supports two fundamentally different stationary states: a spatially homogeneous white state ($W$) and an organized state ($F^*$) giving rise to the target morphology. The heatmaps reveal the underlying microscopic organization, while the extremely small fixed-point residuals indicate numerical stationarity. \textbf{(b)} Morphological identity is established long before microscopic relaxation is complete. Although the visible F morphology remains unchanged, the internal states continue to evolve toward a common fixed point. \textbf{(c)} Principal component analysis of eight independent developmental trajectories reveals a remarkably reproducible collective dynamics. The first two principal components
capture 99.27\% of the total state variation.
Gray and green indicate states before and after phenotypic stabilization, respectively. \textbf{(d)} Removing the common developmental trajectory reveals the otherwise largely hidden microscopic individuality of the eight realizations. The residual state vectors $\delta H_k(t)=H_k(t)-\overline H(t)$ are projected onto their own first two principal components, capturing
21.38\% of the residual variance. Colors identify individual
realizations, and symbols mark different developmental stages. The origin represents the instantaneous ensemble mean. \textbf{(e)} Microscopic individuality, quantified by the ensemble dispersion $V(t)=\sum_k\|\delta H_k(t)\|_2^2/(8ND)$, is initially amplified rather than monotonically suppressed. The largest recorded dispersion occurs at $t=16$ and
exceeds its initial value by 80.8\%. Subsequently, the
individual differences gradually disappear, ultimately reaching the scale of numerical precision. \textbf{(f)} Complete eigenvalue spectra of the linearized dynamics around the two fixed points. All 9216 eigenvalues of each fixed point lie within the unit circle, supporting local asymptotic stability. The organized state exhibits substantially slower relaxation modes than the homogeneous state (91.5 versus 21.8 updates). \textbf{(g)} Direct perturbation experiments confirm the local stability of both states. Following small microscopic perturbations, all 42 trials for $W$ and all 30 trials for $F^*$ return to their original microscopic configurations, not merely to their original phenotypes. Taken together, these results reveal the emergence of stable microscopic attractors from training that constrains only the observable morphology. Additional spectral, fixed-point, perturbation, and long-term persistence checks are provided in Supplementary Figures~\ref{Fig_S11}--\ref{Fig_S14}.}
\end{minipage}

\clearpage
\begin{figure}[p]
\pdfbookmark[2]{Figure 6. Emergence of alternative stationary morphologies}{fig6}
\centering
\includegraphics[width=\linewidth,height=.82\textheight,keepaspectratio]{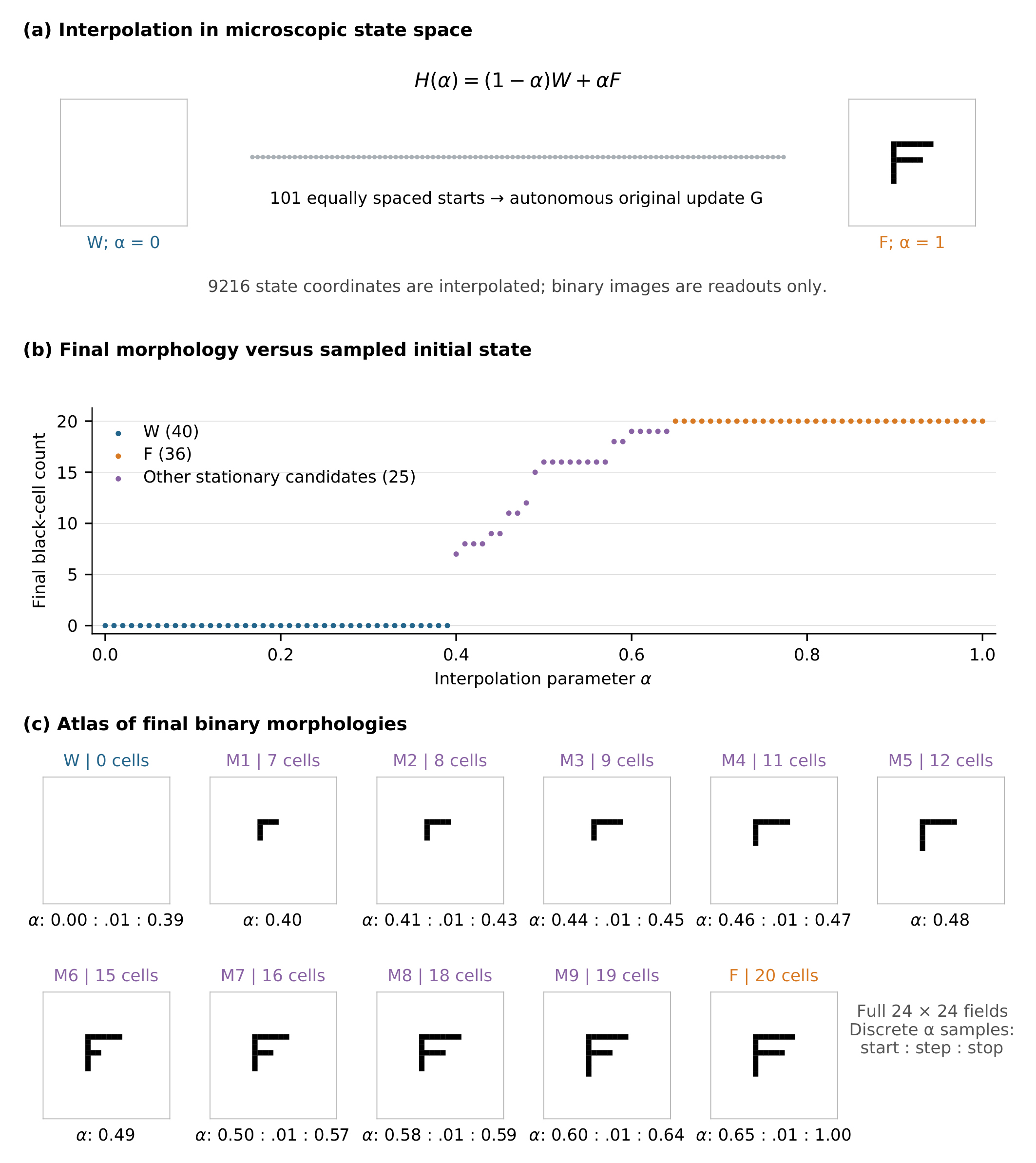}
\caption{ \textbf{Emergence of alternative stationary morphologies.} \textbf{(a)} To explore the state space between the homogeneous and organized fixed points, we construct 101 initial states by microscopic interpolation, $H(\alpha)=(1-\alpha)W+\alpha F$, with $\alpha$ ranging from 0 to 1 in steps of 0.01. Each state subsequently evolves according to the unchanged autonomous tissue dynamics. \textbf{(b)} Rather than a direct transition between the two known fixed points, we observe a sequence of intermediate stationary configurations. Of the 101 initial states, 40 converge to $W$, 36 to $F$, and 25 develop alternative morphologies. The number of differentiated cells increases in discrete steps as the initial state is continuously varied. \textbf{(c)} The nine distinct alternative morphologies, together with the homogeneous state and the original target morphology, illustrate the diversity of spatial organizations supported by the same cellular medium. The indicated values of $\alpha$ refer to sampled initial states rather than continuous intervals. Although all additional configurations are numerically stationary after 10000 updates, their local stability has not yet been established. Further microscopic characterization is provided in Supplementary Figures~\ref{Fig_S15}/\ref{Fig_S16}. These results reveal a repertoire of stationary morphologies far richer than that explicitly prescribed during training. }
\label{Fig_6}
\end{figure}

\clearpage
\begin{figure}[p]
\pdfbookmark[2]{Figure 7. Spontaneous spatial organization without an organizer}{fig7}
\centering
\includegraphics[width=\linewidth,height=.82\textheight,keepaspectratio]{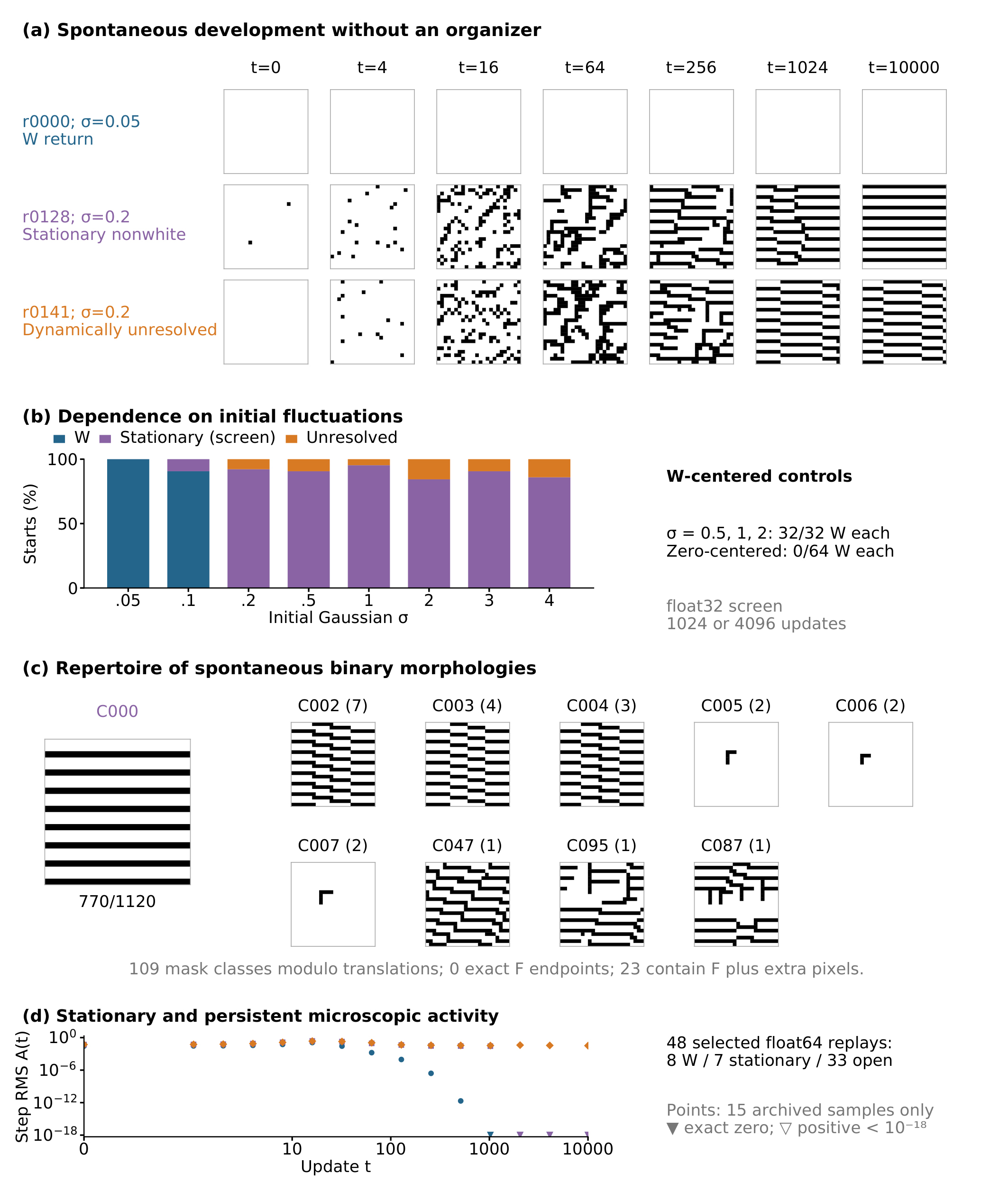}
\caption{\textbf{Spontaneous spatial organization without an organizer.} The learned medium organizes random initial fields into spatial patterns without a designated organizer. \textbf{(a)} Examples show three outcomes: return to white tissue, formation of a stationary pattern, and persistent dynamics. \textbf{(b)} The outcome depends on the starting state. Stronger fluctuations often generate patterns, whereas perturbations around mature white tissue return to white. \textbf{(c)} Horizontal stripes dominate the repertoire, accompanied by irregular arrangements and small localized structures. The target F does not reappear as an isolated, exact pattern. \textbf{(d)} Microscopic activity distinguishes settled patterns from ongoing dynamics. These selected examples illustrate possible behaviors rather than their relative frequencies. The trained rules thus support a broader repertoire of self-organization than the target prescribed during training, while the preferred orientation remains externally specified. Further examples and numerical details are provided in Supplementary Figures~\ref{Fig_S17}--\ref{Fig_S19}.}
\label{Fig_7}
\end{figure}

\clearpage
\begin{figure}[p]
\pdfbookmark[2]{Figure 8. Morphological homeostasis under repeated perturbations}{fig8}
\centering
\includegraphics[width=\linewidth,height=.82\textheight,keepaspectratio]{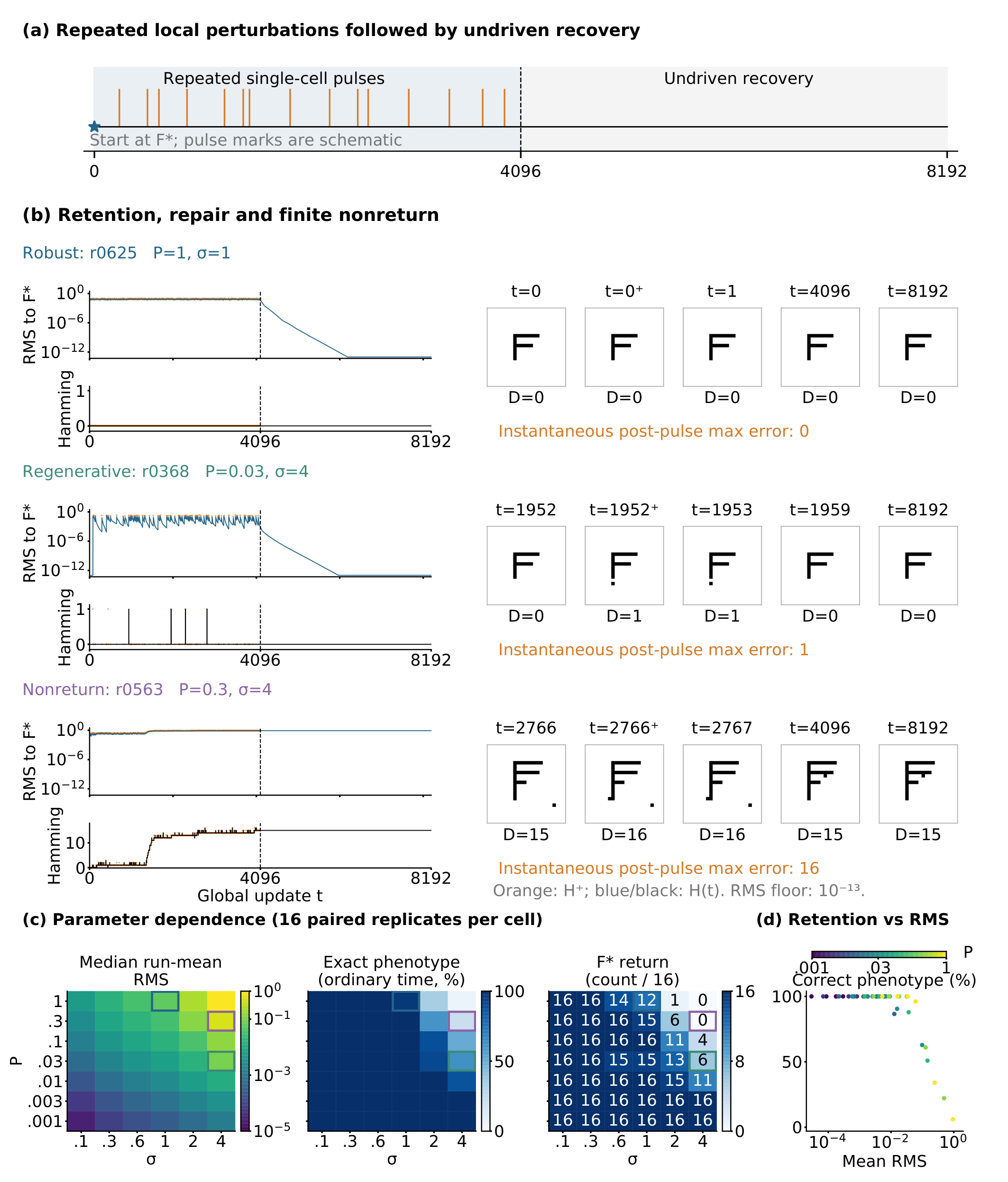}
\caption{\textbf{Morphological homeostasis under repeated perturbations.} The developed F can retain its shape despite continual internal disturbance. \textbf{(a)} Random pulses perturb individual cells before the tissue is allowed to recover without further forcing; $P$ controls pulse frequency and $\sigma$ their strength. \textbf{(b)} Examples show shape retention, repair of temporary damage, and failure to return within the common observation window. Orange points distinguish the immediate pulse effect from the subsequent tissue response. \textbf{(c)} Discrete parameter maps summarize microscopic deviation, phenotypic retention and return to the original F* state after the same recovery duration. Colored outlines identify the example conditions. \textbf{(d)} Each point summarizes a condition: a correct morphology can coexist with ongoing microscopic deviation. Shape preservation and return to the original internal state are therefore distinct properties. Examples are illustrative, and finite observations do not establish unlimited robustness. Detailed statistics and alternative outcomes are provided in Supplementary Figures~\ref{Fig_S20}--\ref{Fig_S22}.}
\label{Fig_8}
\end{figure}

\clearpage
\setcounter{section}{0}
\setcounter{equation}{0}
\setcounter{figure}{0}
\setcounter{table}{0}
\renewcommand{\thesection}{S\arabic{section}}
\renewcommand{\theequation}{S\arabic{equation}}
\renewcommand{\thefigure}{S\arabic{figure}}
\renewcommand{\thetable}{S\arabic{table}}
\renewcommand{\theHsection}{supp.\arabic{section}}
\renewcommand{\theHequation}{supp.\arabic{equation}}
\renewcommand{\theHfigure}{supp.\arabic{figure}}
\renewcommand{\theHtable}{supp.\arabic{table}}

\begin{center}
  \LARGE\bfseries Supplementary Material
\end{center}

\section{Supplementary Methods}
\label{sec:supplementary_methods}

\subsection{Coordinates, measurements, and paired organizer responses}

All analyses use the selected F checkpoint of the first training run,
at optimization step 2500. Network weights, readout parameters, and the
original update rule remain fixed. Unless angular disorder is explicitly
tested, every cell has $\theta_i=0$. Fields are stored as
$(\mathrm{row},\mathrm{column},\mathrm{channel})$ arrays and flattened
with the channel index changing fastest. Organizer-relative coordinates
are $u=\mathrm{column}$ to the right and
$v=-\mathrm{row}$ upwards, modulo 24; reference orientations are undone
when pooling rotated organisms. A common display translation by 12 rows
and columns centers the periodic cut. It does not align different
patterns by optimizing their appearance.

For global fields $H,H'$, component RMS is
$\|H-H'\|_2/96$, the infinity distance is the largest absolute
component difference, and cellwise distance is
$\|h_i-h_i'\|_2$. A cell is black exactly when its affine readout logit
is positive; equality is white. All exact-mask comparisons retain all
576 pixels. The target contains 20 black cells; the organizer position
itself is white. For fixed-point comparisons, F* denotes the reference
organized root, also denoted F0 in the numerical archives.

Main Figure~\ref{Fig_2} and Figure~\ref{Fig_S5} use 64 independent Gaussian fields with
component SD 0.05, copied into seeded and unseeded branches. Only the
seeded branch receives $+2$ in its first four organizer components.
Both branches use identical float32 CPU arithmetic and evolve through
10000 updates; full early fields are stored at every update through 128.
Four paired early trajectories were reconstructed in float64 from the
same stored initial values. Toroidal Manhattan distance sums the two
minimum-image coordinate distances; distance to the F is the minimum over
its 20 target cells. Euclidean distances likewise use minimum images.
The causal bound follows from the update stencil and is not a fitted
response-front speed. Main Figure~\ref{Fig_2}(c) uses the maximum cellwise response
in each organizer-distance shell. Its first-neighbor comparison uses all
64 independent pairs, whereas spatial snapshots use the prespecified
first pair.

Figure~\ref{Fig_S4} uses mature paired fields and eight matched float64
reconstructions, distinct from the refined roots used in main
Figure~\ref{Fig_2}(d). Shell medians, means, and cell quantiles are computed within
each organism before averaging over organisms. Squared-distance
localization is the fraction $\sum_{d_F(i)\leq r}d_i^2/\sum_i d_i^2$.
Descriptive spatial fits compare $A\exp(-d/\xi)$,
$A(1+d)^{-p}$, and $A\exp(-d/\xi)+c$, using equal-shell squared
residuals of the logarithm of shell amplitude. The first two fits use linear
regression of log amplitude against distance and $\log(1+d)$,
respectively; the offset model uses nonlinear least squares with
positive parameters. Primary fits use run-averaged shell medians at
positive F distance, retain only amplitudes above ten times the
precision-control floor, and require at least five distinct distances.
The floor is derived separately for each precision from the maximum
unseeded cellwise deviation from the empirical homogeneous state and
the late unseeded one-step residual; the float64 floor also includes a
machine-epsilon-scaled homogeneous-state norm. Mean-versus-median, distance metric,
minimum-distance, and floor-factor sensitivity checks are retained in the
analysis archive. These finite-range fits do not establish an asymptotic
decay law.

\subsection{Differentiation timing and developmental competence}

Main Figure~\ref{Fig_3} and Figures~\ref{Fig_S6}--\ref{Fig_S8} use independent cohorts of 128 organisms
with uniform polarity and 64 with Gaussian angular SD $10^\circ$, all
with reference orientation zero. Internal initialization and organizer
dose are as during training. Every binary sample from $t=0$ through 128
is retained. For cell $i$, first activation is
$\min\{t:p_i(t)=1\}$. Persistent activation is the first $t$ for
which every sample from $t$ through 128 is black. Missing events remain
missing; they are not assigned an endpoint time. Summaries are
conditional on observed events with missing counts retained. Pairwise
order probabilities compare first activation using earlier, equal, and
later categories, with denominators restricted to organisms in which
both events occurred. The aggregate uses the 190 unordered pairs of
distinct target cells. Background activity counts include all 556
nontarget cells. Counts of black cell--time samples describe discrete
observations, not continuous durations. Permanence always refers to the
observed window.

Main Figure~\ref{Fig_4} reuses the 64 paired backgrounds described above, matured
without an organizer to ages
$T=0,1,4,16,32,64,128,256,512,10000$. Each receives the standard pulse
and has a time-matched unpulsed control. The ordinary observation window
is 1024 updates after intervention. Ages 2 and 3, and ages 5--15, were
not tested. Figure~\ref{Fig_4}(a) retains the original first organism and compares
$T=0$ with $T=16$, the earliest tested age with white endpoints in all
64 cases. Formation frequency counts any exact F by the endpoint;
separate archived measures record the first completion of 16 consecutive
correct masks and whether correctness persists thereafter. Tissue
maturation is measured by the norm of each organism's spatially averaged
16-component state, then averaged across organisms.

The late-intervention controls in Figure~\ref{Fig_S9} compare standard addition
with replacement of all 16 organizer components by that organism's
original seeded initial vector, at $T=512$ and 10000. Both protocols use
64 backgrounds. At $T=10000$, additional first-four-component doses
$0.5,1,2,3,4$ and pre-pulse tissue noise with SD 0.01 or 0.05 use the
first eight backgrounds. Added tissue noise is identical in each
intervention--control pair; zero-noise and standard-dose references reuse
existing cohorts. Homogeneous-root controls comprise one deterministic
additive case and eight replacement vectors, which are not independent
tissue replicates. Figure~\ref{Fig_S10} compares the same four early backgrounds
through 128 updates and the same eight late backgrounds through 10000
updates in both precisions. Float64 reconstructions begin at the promoted
original initial values, not just at a promoted late endpoint. Other
float32 late cases end at 1024; no padded values enter long-time summaries.

\subsection{Position-decoding probes}

\begin{figure}[htbp]
\pdfbookmark[2]{Figure S1. Position decoding from single-cell states with pooled-time probes}{figS1}
\centering
\includegraphics[width=\linewidth,height=.51\textheight,keepaspectratio]{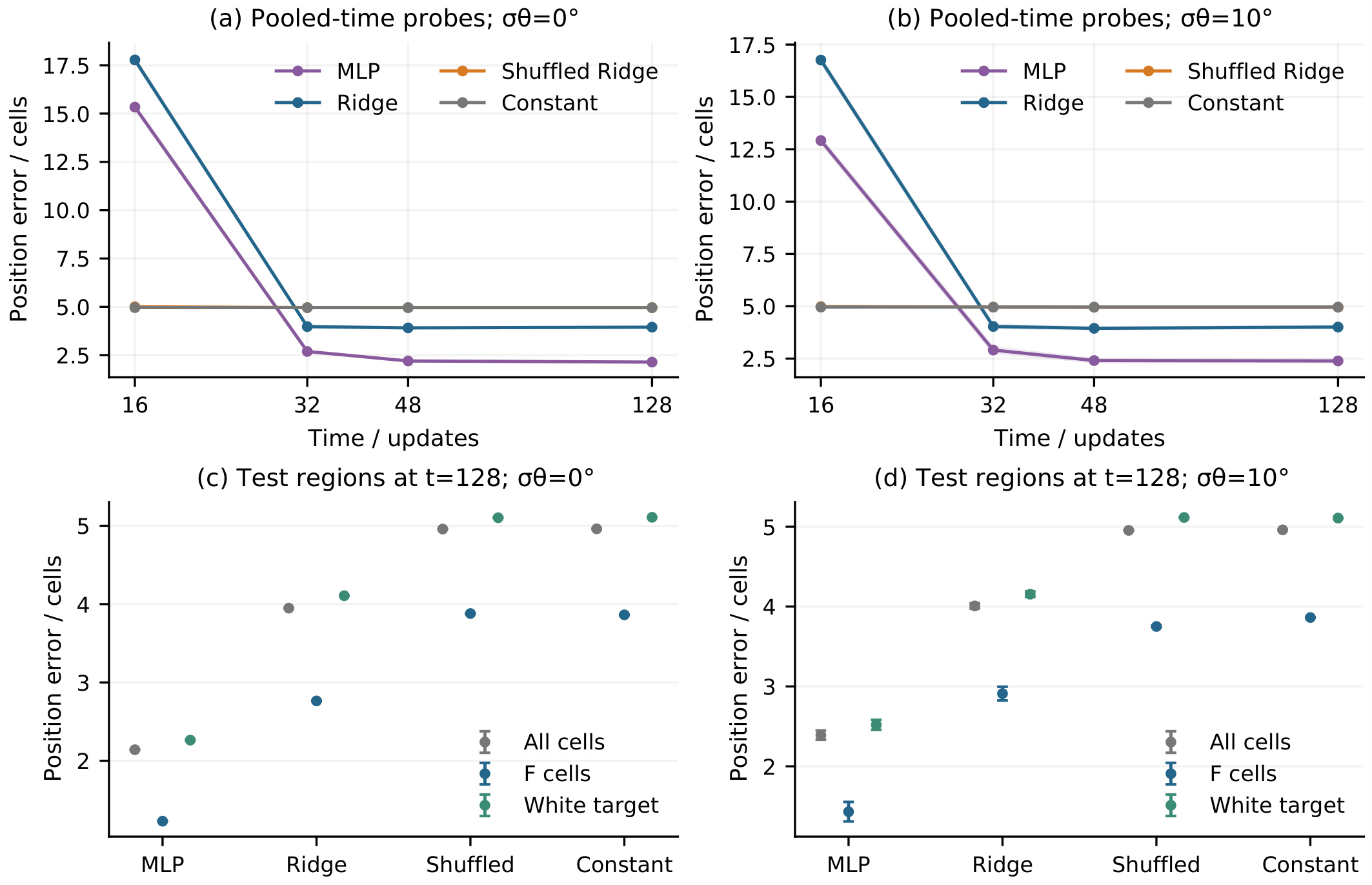}
\caption{\textbf{Position decoding from single-cell states with pooled-time probes.}
Each probe receives only the 16 internal components of one cell and predicts its
organizer-relative coordinates $(u,v)$ in the $13\times13$ window $[-6,6]^2$.
Separate cohorts have angular standard deviations $\sigma_\theta=0^\circ$ and
$10^\circ$. There are 24 training, 8 validation and 16 held-out test organisms
per cohort; four global orientations are balanced, with four test organisms each.
The displayed error is first averaged over cells within an organism and then
across the 16 organisms. Bands and error bars show sample SD across organisms.
\textbf{(a,b)} Ridge and MLP probes trained jointly on $t=32,48,128$, with a
shuffled-training-label Ridge control and constant $(0,0)$ baseline.
Evaluation at $t=16$ is backward temporal generalization, outside the training
times. \textbf{(c,d)} Error at $t=128$ on all 169 cells, the 20 prescribed F cells,
and the 149 white-target cells, using the same trained probes and unchanged
constant baseline. Hyperparameters and early stopping used validation data only.
All times and regions of an organism remain in the same split. Statistical
decodability alone does not establish a causally used positional map.}
\label{Fig_S1}
\end{figure}

\begin{figure}[p]
\pdfbookmark[2]{Figure S2. Temporal specificity and background-cell decoding}{figS2}
\centering
\includegraphics[width=\linewidth,height=.69\textheight,keepaspectratio]{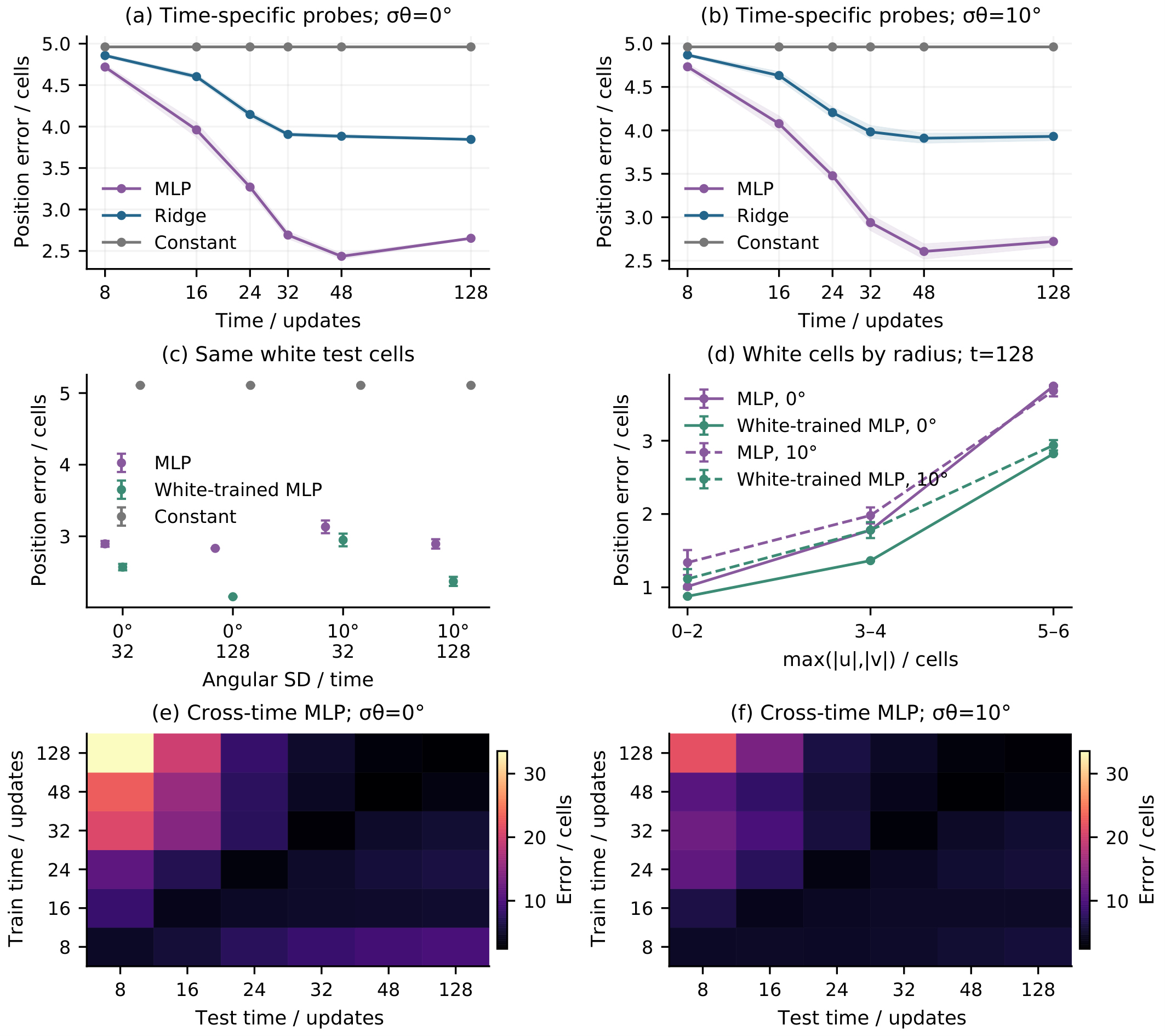}
\caption{\textbf{Temporal specificity and background-cell decoding.}
The cohorts, single-cell inputs, coordinate window and organism-level error
definition are as in Figure~\ref{Fig_S1}. Shading and error bars are sample SD
over 16 test organisms, not over independent cells or times.
\textbf{(a,b)} Separately trained Ridge and MLP probes at each indicated time,
compared with the constant baseline. \textbf{(c)} All-cell-trained and
white-target-cell-trained MLPs evaluated on exactly the same 149 white-target
test cells. \textbf{(d)} Their errors at $t=128$ grouped by
$\max(|u|,|v|)$; the three rings contain 21, 40 and 88 white-target cells per
organism. Solid and dashed lines denote $0^\circ$ and $10^\circ$ angular SD.
\textbf{(e,f)} Cross-time generalization of the finished time-specific MLPs:
row denotes training time and column testing time. Both matrices share one
linear color scale. Test-time states are never used to refit a probe.
The four global orientations are pooled. No additional probe training or
cellular-automaton simulation was performed for these figures.}
\label{Fig_S2}
\end{figure}

\begin{figure}[p]
\pdfbookmark[2]{Figure S3. Spatial structure of position-decoding errors}{figS3}
\centering
\includegraphics[width=\linewidth,height=.69\textheight,keepaspectratio]{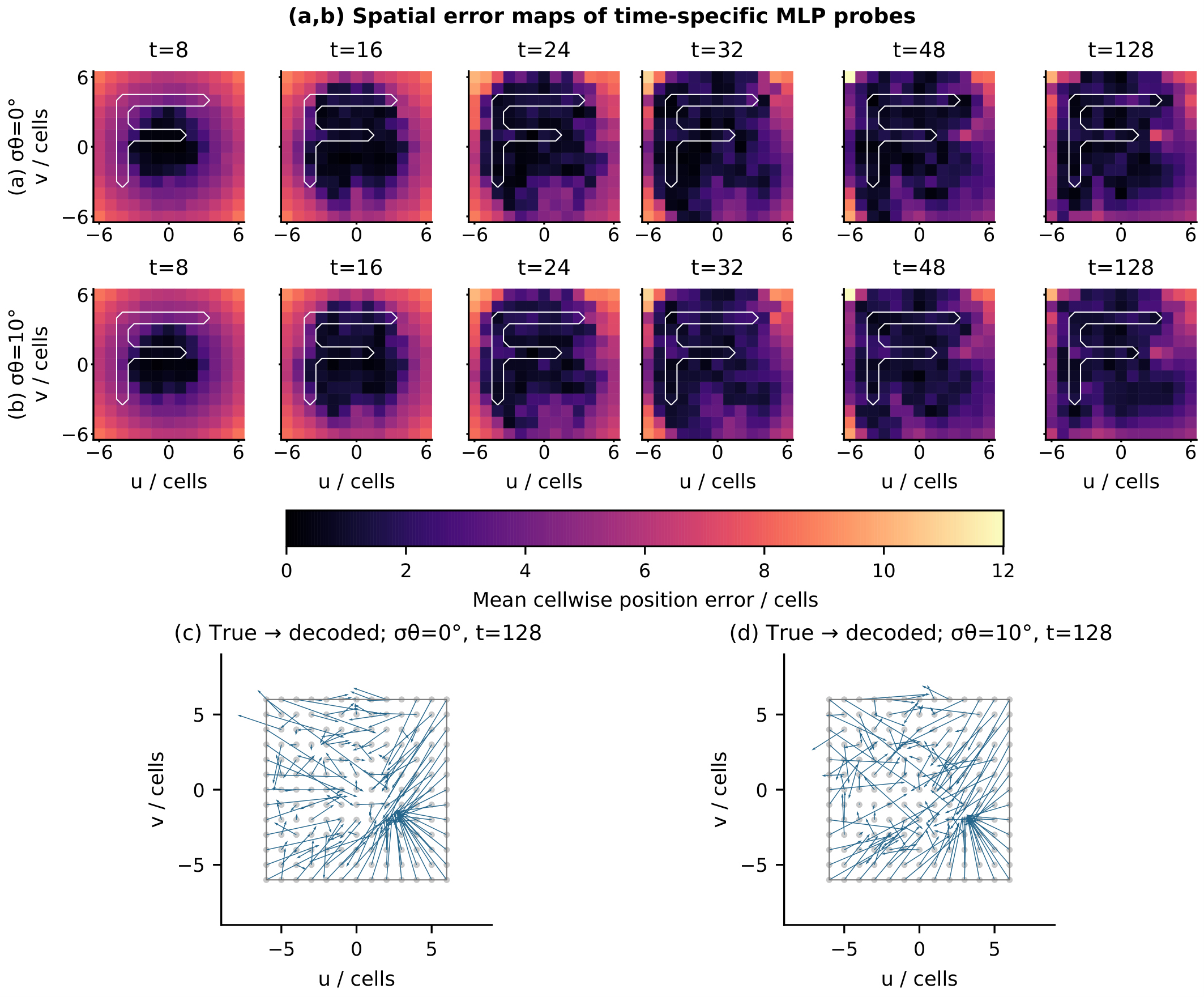}
\caption{\textbf{Spatial structure of position-decoding errors.}
\textbf{(a,b)} Mean Euclidean decoding error at each cell of the $13\times13$
organizer-relative window, averaged over the 16 test organisms, for the
time-specific MLPs at all six archived times. The upper and lower rows show
$0^\circ$ and $10^\circ$ angular SD and share a linear color scale. White
contours indicate the prescribed F target, not the visible phenotype at early
times. \textbf{(c,d)} Arrows from true to decoded coordinates for the first
prespecified test organism in each cohort at $t=128$. The square indicates the
true coordinate window; complete predicted endpoints are retained, including
predictions outside that window. Arrows are decoding errors, not temporal
trajectories or measured cellular motion. Coordinates are aligned to the
organizer and global reference orientation as in the original probe analysis.}
\label{Fig_S3}
\end{figure}

\begin{figure}[p]
\pdfbookmark[2]{Figure S4. Detailed spatial decay and localization of mature organizer responses}{figS4}
\centering
\includegraphics[width=\linewidth,height=.69\textheight,keepaspectratio]{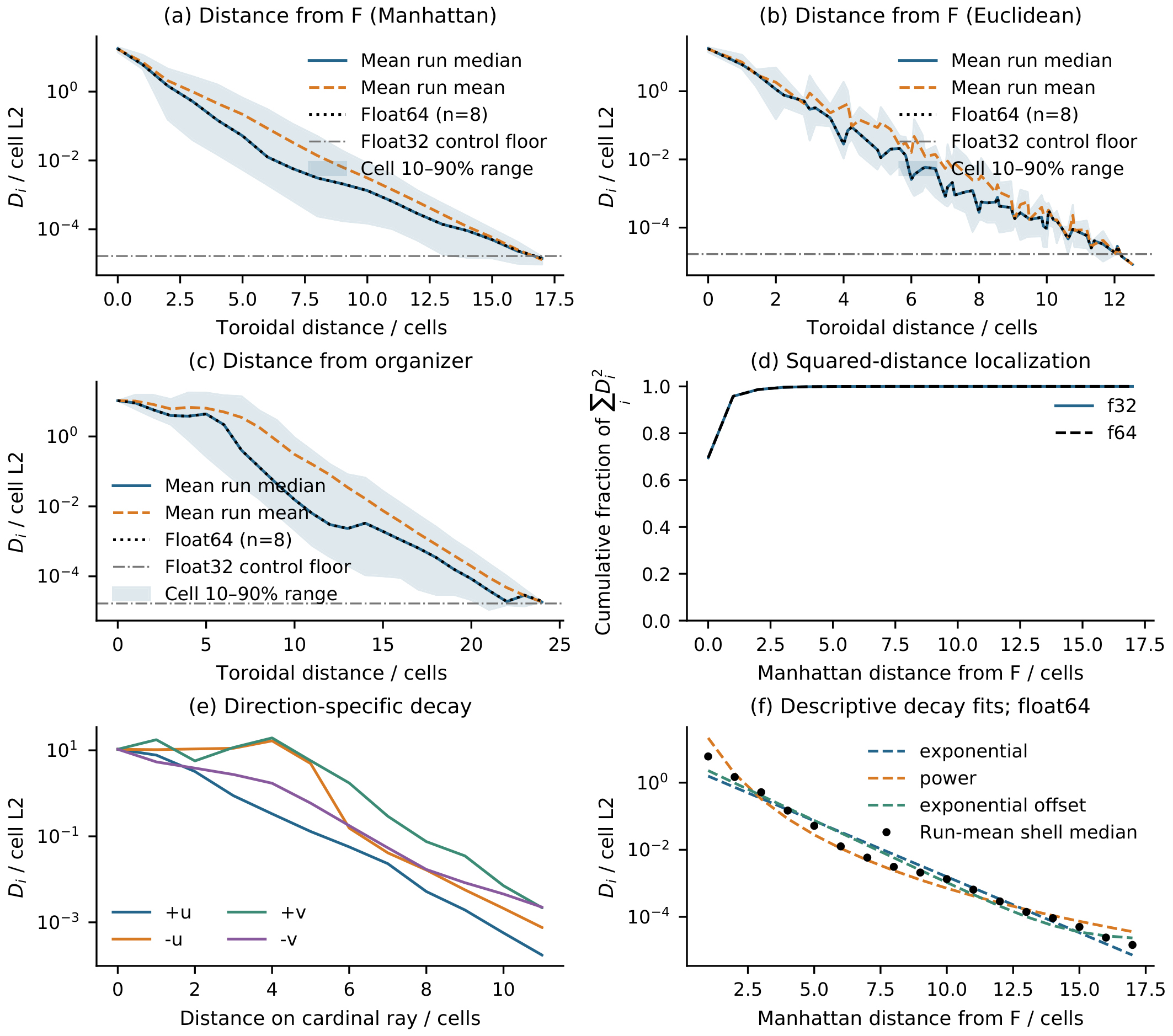}
\caption{\textbf{Detailed spatial decay and localization of mature organizer responses.}
$D_i$ is the cellwise 16D distance between paired seeded and unseeded fields
at $t=10{,}000$: 64 float32 pairs and matched float64 reconstructions for eight
pairs, distinct from the refined roots in main Figure~\ref{Fig_2}(d).
\textbf{(a--c)} Minimal toroidal distances to the F or organizer. Blue and
orange: run-mean shell medians and means. Shading: run-averaged within-shell
10--90\% cell range, not a confidence interval. Dotted black: float64 shell
medians. Gray: empirical float32 precision-control floor, not a universal
error bound. \textbf{(d)} Cumulative fraction of squared distance within each
Manhattan radius of the F. \textbf{(e)} Mean profiles along the four cardinal
rays, excluding the antipodal distance 12. \textbf{(f)} Previously fitted
exponential, power-law and exponential-with-offset descriptions of the same
float64 profile above the control floor. These descriptive fits do not
establish a universal decay law.}
\label{Fig_S4}
\end{figure}

\begin{figure}[p]
\pdfbookmark[2]{Figure S5. Variability of propagation across independent initial fields}{figS5}
\centering
\includegraphics[width=\linewidth,height=.69\textheight,keepaspectratio]{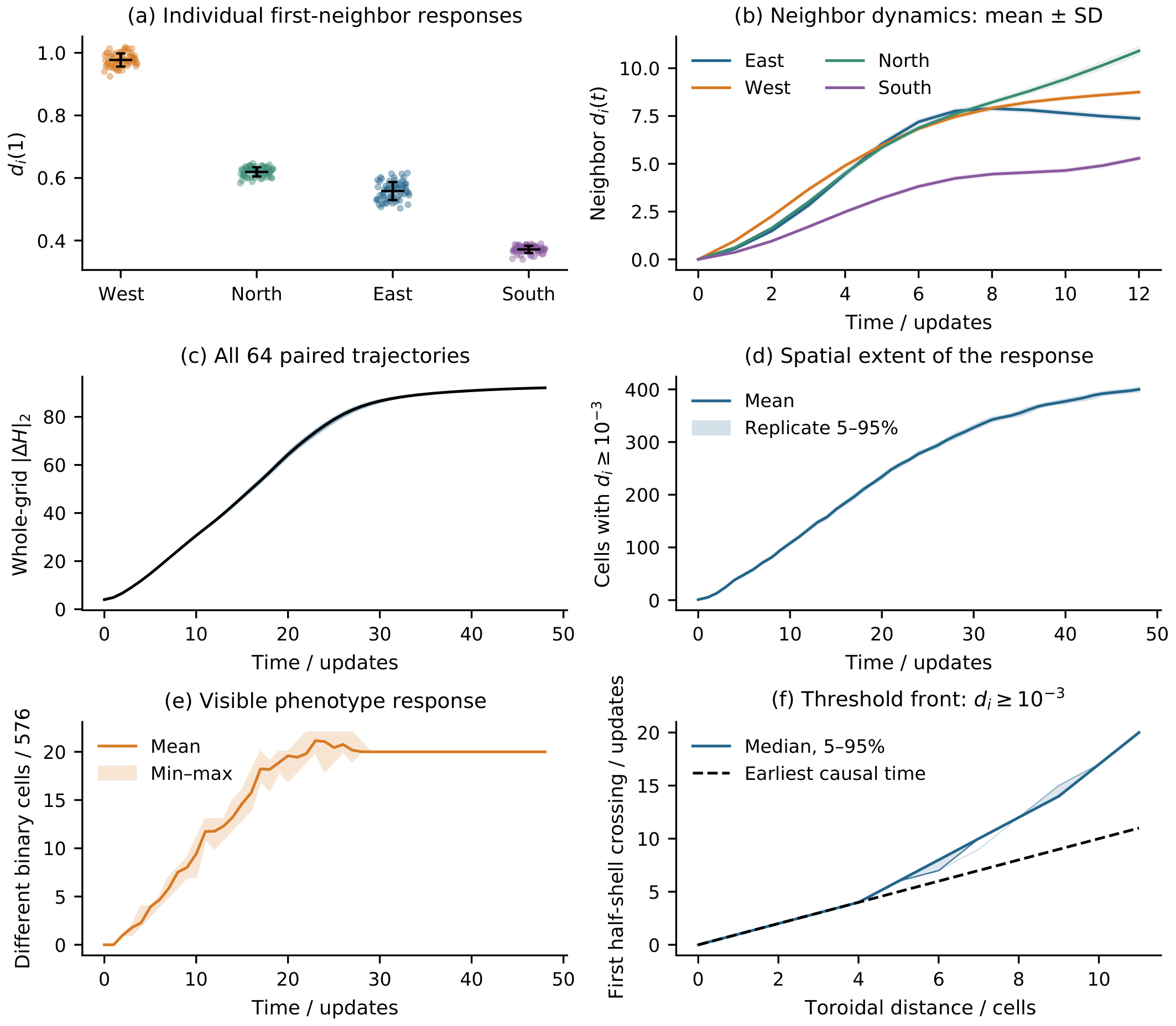}
\caption{\textbf{Variability of propagation across independent initial fields.}
All panels use the same 64 independent paired Gaussian initializations
($\sigma_h=0.05$), with identical initial fields within each seeded/unseeded
pair and fixed $\theta_i=0$. \textbf{(a)} Individual first-neighbor norms
$d_i(1)$; black marks show mean $\pm$ sample SD. \textbf{(b)} Neighbor norms
over time, mean $\pm$ sample SD. \textbf{(c)} All paired whole-grid Euclidean
norm histories, with their mean in black; overlapping curves remain plotted.
\textbf{(d)} Number of cells exceeding $d_i=10^{-3}$: mean and 5--95\%
quantiles across runs. \textbf{(e)} Number of mismatching binary cells in the
two branches: mean and full range. The unseeded masks remain entirely white;
all seeded masks first match the complete F target at $t=26$--29.
\textbf{(f)} First time at which at least half the cells in a distance shell
have individually crossed the threshold at least once. Thin lines are runs;
the heavy line and band are median and 5--95\% run quantiles. All shown
shells are reached in all 64 runs. The dashed line is the earliest causal
time, not an estimated propagation speed. Only distances through 11 are
shown; crossings after $t=12$ may already involve periodic wraparound.
Variability across runs is not a confidence interval for a universal front.}
\label{Fig_S5}
\end{figure}

\begin{figure}[p]
\pdfbookmark[2]{Figure S6. Local readout dynamics around the organizer}{figS6}
\centering
\includegraphics[width=\linewidth,height=.66\textheight,keepaspectratio]{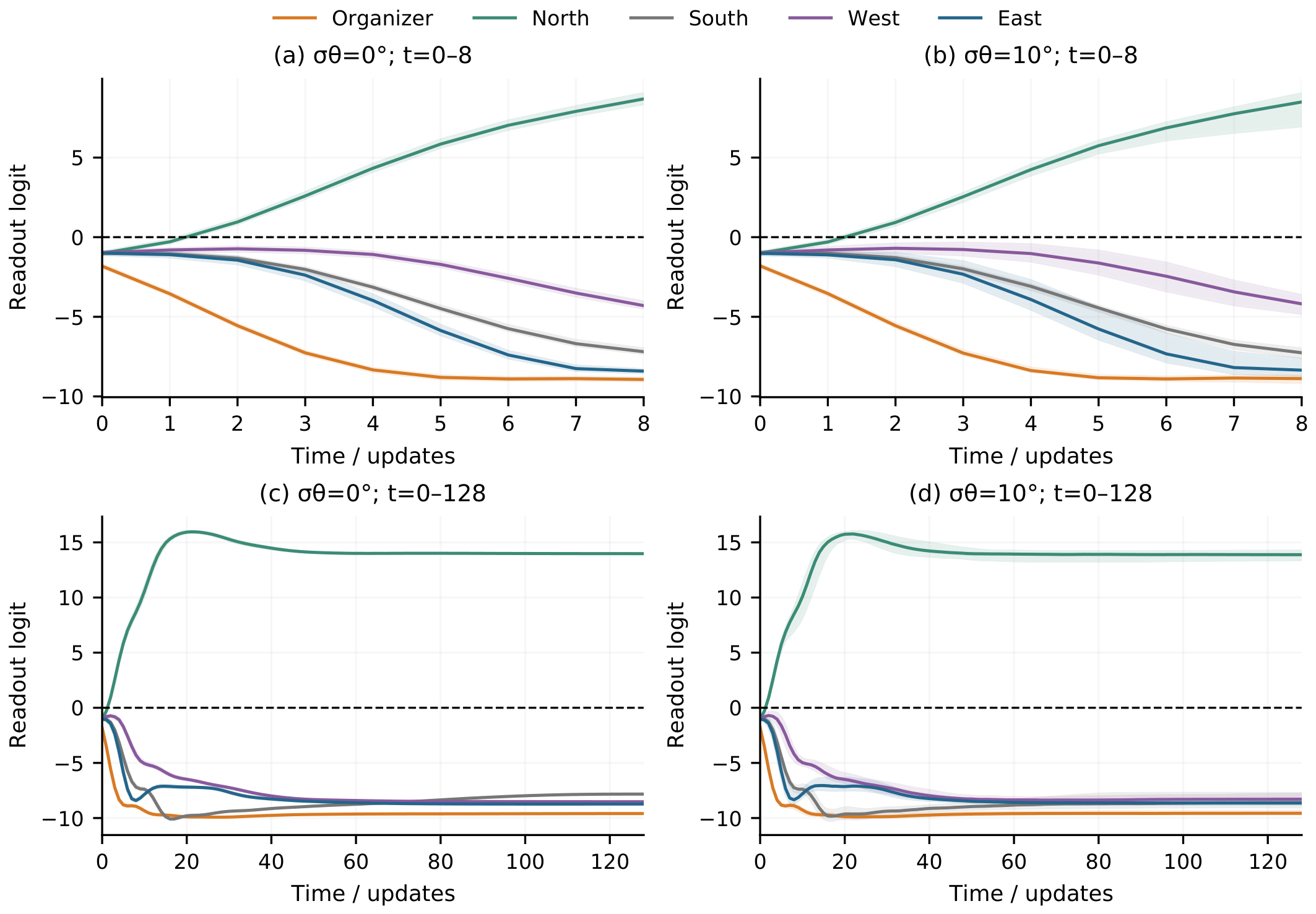}
\caption{\textbf{Local readout dynamics around the organizer.}
The two independent cohorts have $n=128$ ($0^\circ$ angular SD) and $n=64$
($10^\circ$); initial state SD is $0.05$. Curves and bands are median and
10--90\% organism quantiles of the linear readout logit, not probabilities or
confidence intervals. Black phenotype requires logit $>0$ (dashed zero line).
The organizer is $(u,v)=(0,0)$; north, south, west and east are $(0,1)$,
$(0,-1)$, $(-1,0)$ and $(1,0)$. \textbf{(a,b)} Early samples through $t=8$.
\textbf{(c,d)} All samples through $t=128$, with matched vertical limits within
each row. The north cell is the unique first black cell in every organism:
$t=2$ in all 128 starts at $0^\circ$, and in 63 of 64 at $10^\circ$ (one at
$t=1$). The 10--90\% bands need not reveal this single early event. The
organizer remains white throughout all stored trajectories.}
\label{Fig_S6}
\end{figure}

\begin{figure}[p]
\pdfbookmark[2]{Figure S7. First activation versus activation sustained through the observation window}{figS7}
\centering
\includegraphics[width=\linewidth,height=.66\textheight,keepaspectratio]{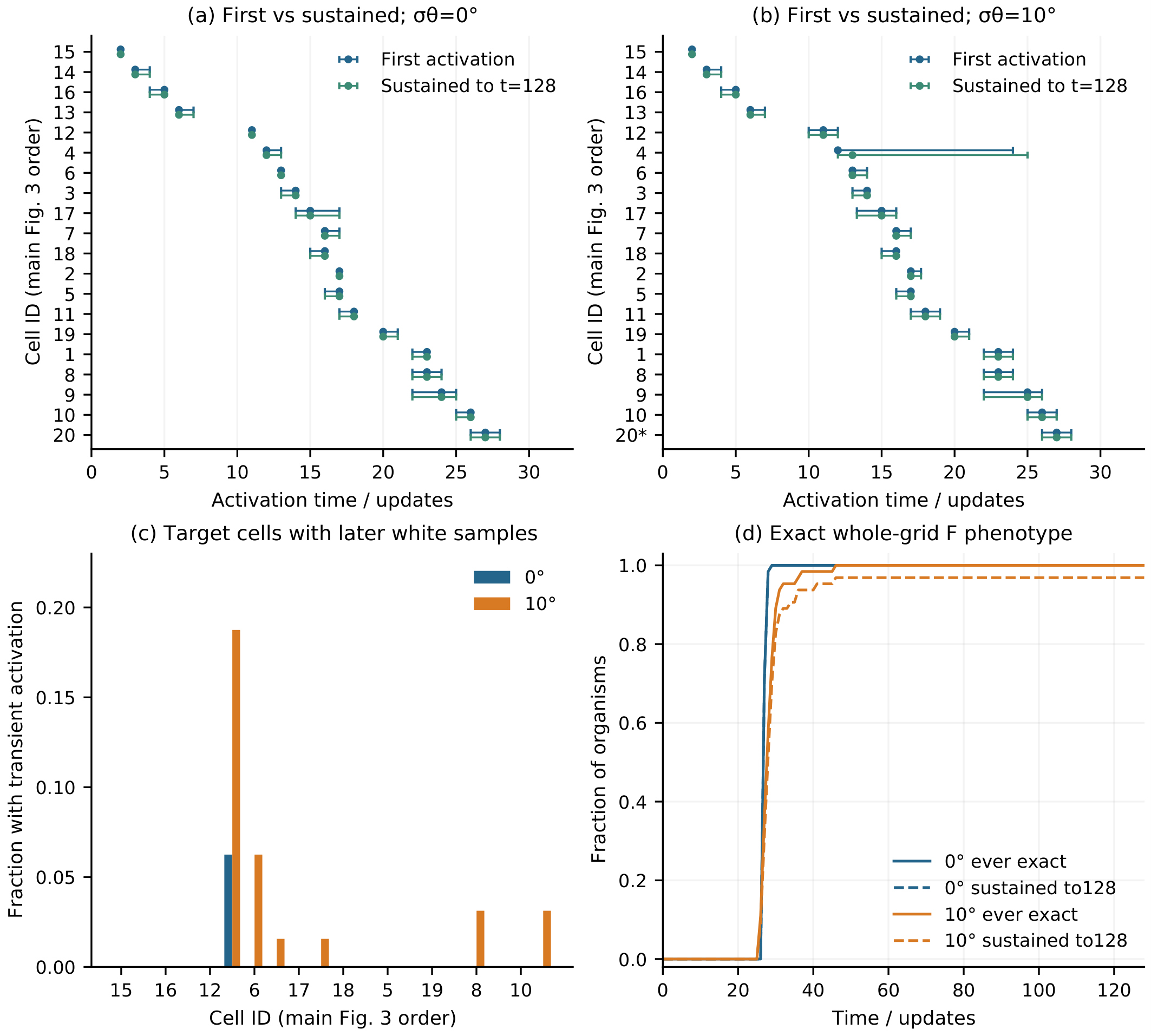}
\caption{\textbf{First activation versus activation sustained through the observation window.}
Cohorts and original cell IDs are as in main Figure~\ref{Fig_3}. \textbf{(a,b)} Median
and 10--90\% organism quantiles for the 20 F-target cells in the same common
order as main Figure~\ref{Fig_3}. First activation is the earliest black sample;
sustained activation is the earliest sample from which every subsequent sample
through $t=128$ is black. Quantiles are conditional on the event being observed.
The star marks cell 20 at $10^\circ$: sustained activation is absent in two
of 64 starts, which are excluded from its sustained-time quantiles, never
assigned $t=128$. All first activations are observed.
\textbf{(c)} Fraction of organisms in which a target cell becomes black and
later has a white sample. \textbf{(d)} Cumulative fractions first attaining the
exact whole-grid F (solid) or attaining it continuously through $t=128$
(dashed). Exactness includes all 556 prescribed white background cells.
Sustained behavior refers only to this finite observation window.}
\label{Fig_S7}
\end{figure}

\begin{figure}[p]
\pdfbookmark[2]{Figure S8. Transient black readouts outside the prescribed F target}{figS8}
\centering
\includegraphics[width=\linewidth,height=.66\textheight,keepaspectratio]{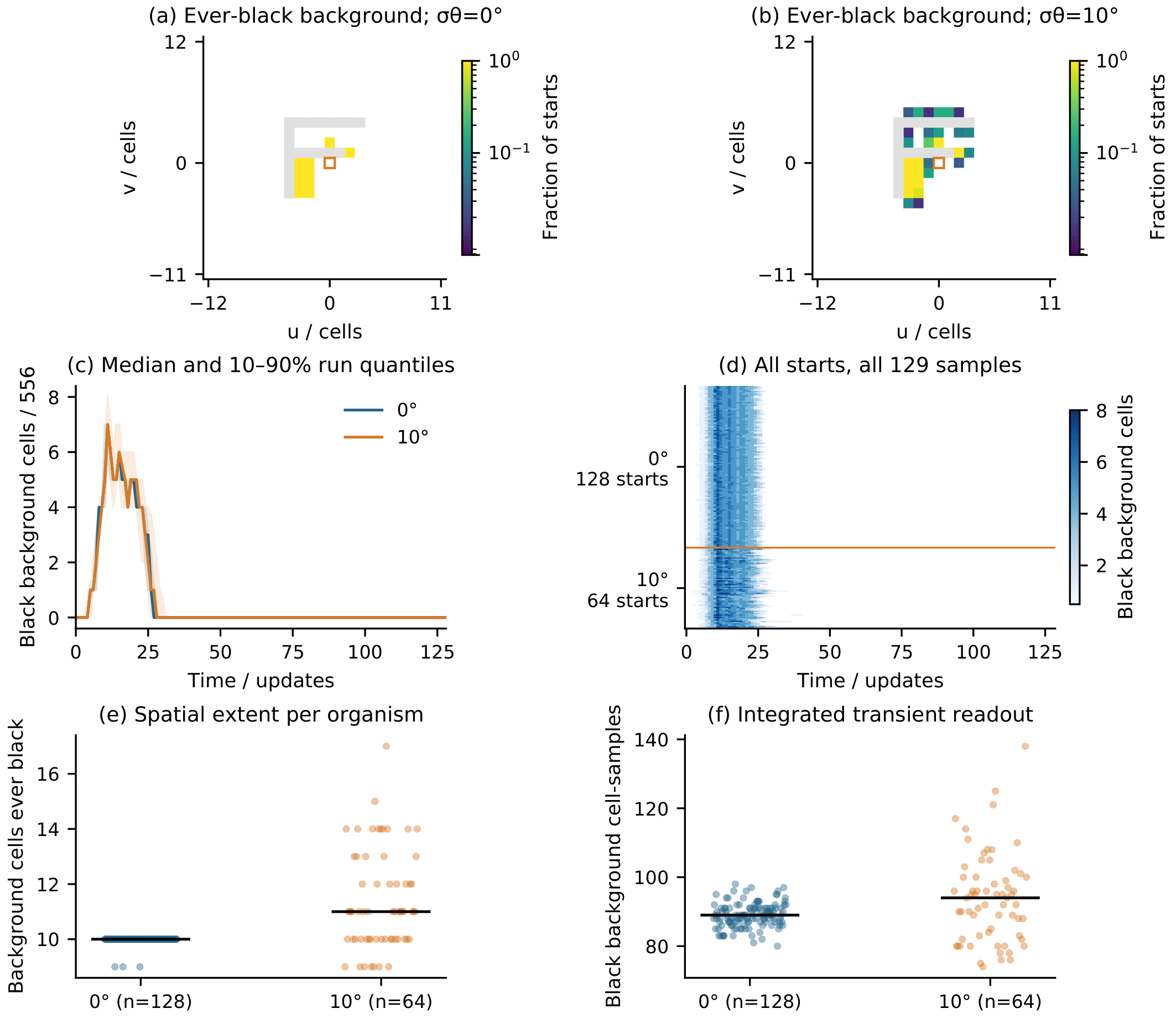}
\caption{\textbf{Transient black readouts outside the prescribed F target.}
The 556 background cells include the organizer. Cohorts are independent,
with $n=128$ at $0^\circ$ and $n=64$ at $10^\circ$ angular SD.
\textbf{(a,b)} Per-cell fraction of starts with at least one black sample
between $t=0$ and 128, on a common logarithmic scale. Never-black cells are
white; the 20 excluded F-target cells are gray. Orange outlines mark the
organizer. Both maps retain the entire $24\times24$ field in the same periodic
cut as main Figure~\ref{Fig_3}(a). \textbf{(c)} Median and 10--90\% organism quantiles
of the number of black background cells at each time.
\textbf{(d)} The same count for all 192 organisms and all 129 samples;
the orange line separates cohorts. \textbf{(e)} Distinct background cells ever
black per organism (ranges 9--10 and 9--17).
\textbf{(f)} Black background cell-samples summed over all cells and sampled
times, rather than physical duration. Points in (e,f) are individual organisms;
black bars are medians. All background cells are white at $t=128$.}
\label{Fig_S8}
\end{figure}

\begin{figure}[p]
\pdfbookmark[2]{Figure S9. Tested late interventions do not restore F-forming competence}{figS9}
\centering
\includegraphics[width=\linewidth,height=.66\textheight,keepaspectratio]{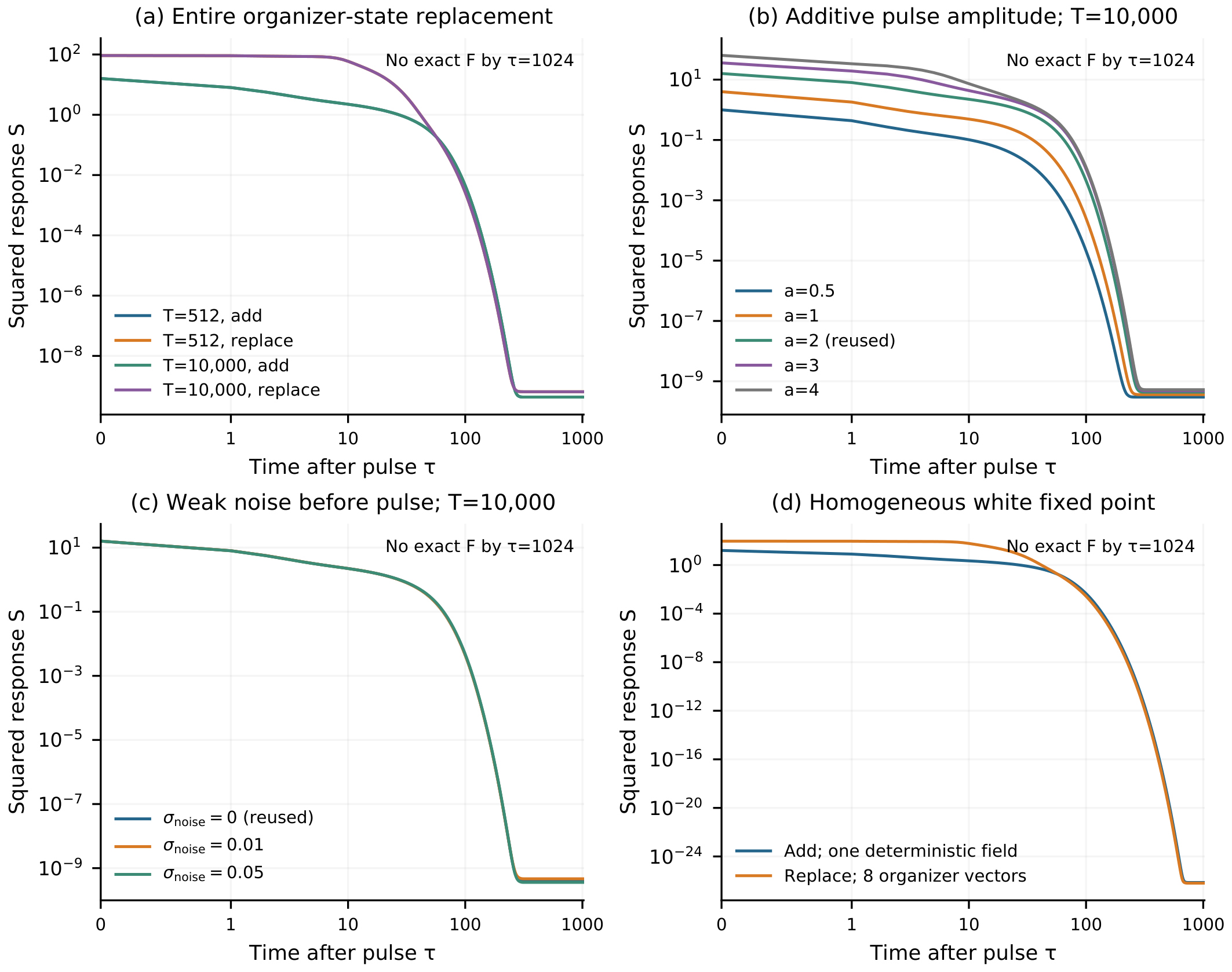}
\caption{\textbf{Tested late interventions do not restore F-forming competence.}
$S$ is the squared state difference from the paired, time-matched unpulsed
control, as defined in main Figure~\ref{Fig_4}(d). Curves and bands are median and
10--90\% organism quantiles; they show an internal response despite failure
to produce an exact F by $\tau=1024$.
\textbf{(a)} Additive standard pulse versus replacement of the entire
organizer's 16D state by its own original seeded initial vector, at $T=512$
and 10,000; $n=64$ backgrounds per condition, all float32.
\textbf{(b)} Pulse amplitude $a=0.5,1,2,3,4$ in each of the first four
components, at $T=10{,}000$; $n=8$ (original IDs 0--7) per condition.
\textbf{(c)} Independent Gaussian noise with component SD 0.01 or 0.05,
added to the mature field before the standard pulse; the same noise array is
used in the paired control, $n=8$ per condition. Standard-dose and zero-noise
curves reuse the existing $a=2$ cohort, not additional replicates.
\textbf{(d)} The refined homogeneous white fixed point, float64: one
deterministic additive-pulse case and eight original organizer vectors for
replacement. These eight vectors are not eight independent tissues, and no
binomial interval is assigned. No tested case forms an exact F. These finite,
restricted interventions do not prove restoration fundamentally impossible.}
\label{Fig_S9}
\end{figure}

\begin{figure}[p]
\pdfbookmark[2]{Figure S10. Precision and long-observation controls for developmental competence}{figS10}
\centering
\includegraphics[width=\linewidth,height=.66\textheight,keepaspectratio]{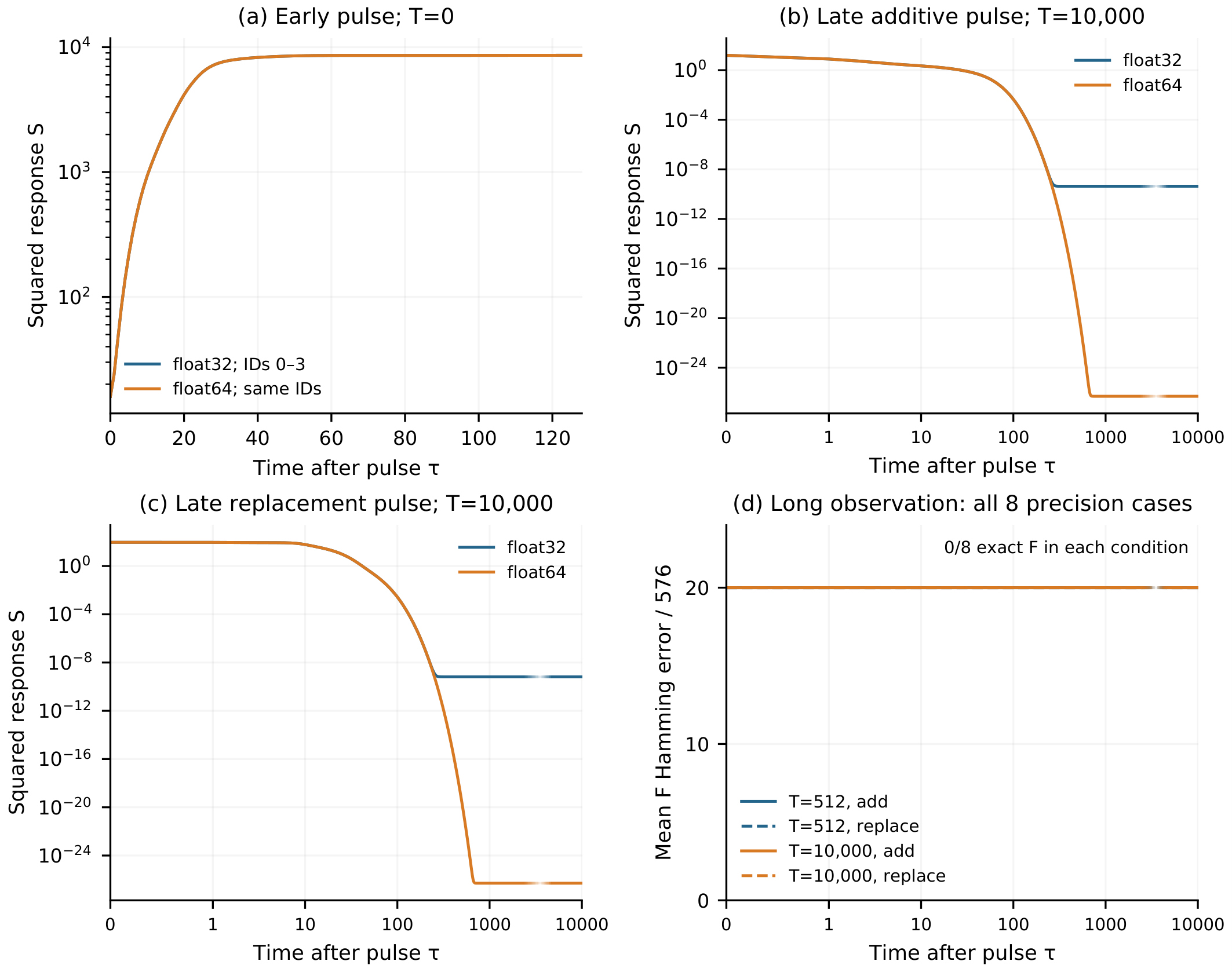}
\caption{\textbf{Precision and long-observation controls for developmental competence.}
Energy curves and bands are median and 10--90\% organism quantiles of the
paired squared response $S$; all stored updates are plotted.
\textbf{(a)} Standard pulse at $T=0$: float32 and float64 histories of the
same four initial fields (IDs 0--3), through $\tau=128$.
\textbf{(b,c)} Additive and whole-organizer replacement pulses at
$T=10{,}000$: float32 and float64 histories for the same eight original IDs,
through $\tau=10{,}000$. The float64 fields were reconstructed from the original
promoted initial values, rather than promoted only at the late endpoint.
The precision-dependent residual plateaus do not establish exact extinction
or asymptotic behavior. \textbf{(d)} Mean whole-grid Hamming error for the
four float64 late-intervention conditions ($T=512$ or 10,000, additive or
replacement); each retains all eight cases through $\tau=10{,}000$ and none
forms an exact F. All displayed curves overlap at error 20. The first eight
float32 cases in (b,c) were also observed to this horizon; other float32
cases ended at 1024 and are excluded from long-tail summaries. Padding beyond
an individual horizon is never interpreted as an observed white field.
Precision reconstructions are controls of the same backgrounds, not new
independent biological replicates.}
\label{Fig_S10}
\end{figure}

Figures~\ref{Fig_S1}--\ref{Fig_S3} use separate $0^\circ$ and $10^\circ$ angular-disorder
cohorts, each split into 24 training, eight validation, and 16 test
organisms with balanced reference orientations. Every cell and time of an
organism stays in its assigned split. The target is its geometric
organizer-relative $(u,v)$ position in the $13\times13$ window
$[-6,6]^2$. Inputs contain only the 16 internal components of one cell;
neighboring states, orientation, time, and coordinates are not supplied.
Input means and population SDs are estimated from training data only,
with SD bounded below by $10^{-6}$. Coordinate targets remain in lattice
units. These analysis models do not update the NCA.

Ridge regression has an unpenalized intercept and minimizes
$\mathrm{SSE}+\alpha\|w\|_2^2$, with
$\alpha\in\{0.01,1,100\}$ chosen by validation MSE.
The nonlinear decoder is an MLP with widths $16\to32\to32\to2$ and
ReLU hidden units, trained using Adam with learning rate $10^{-3}$,
batch size 512, and mean squared coordinate error. Training is limited
to 100 epochs, with patience 10 and minimum validation-MSE improvement
$10^{-6}$; the best validation checkpoint is restored. There is no
test-based model selection or refit on validation data.

Pooled-time probes use $t=32,48,128$ jointly; evaluation at $t=16$ is
temporal generalization outside their training times. Controls are a
constant $(0,0)$ prediction and Ridge probes trained after shuffling
training coordinate labels, retaining true validation and test labels.
Time-specific probes are fitted separately at $t=8,16,24,32,48,128$.
Additional background-only MLPs at $t=32,128$ use the 149 white-target
cells; comparisons evaluate competing probes on the same region.
Cross-time evaluation applies finished decoders without refitting.
The time-specific analysis reuses the original split and test organisms;
it is a follow-up, not a new external test cohort. Errors are averaged
over cells within each test organism, then summarized by mean and sample
SD across the 16 organisms. Region-specific $R^2$ uses the corresponding
target variance. Decodability is not evidence that the cellular update
causally uses the decoded coordinates.

\subsection{Fixed-point verification and spectra}

The numerical root study uses float64 for the original parameters,
intermediate updates, states, and derivatives; eigenanalysis uses double
precision, including complex eigenpairs. The homogeneous root is checked
with the uniform 16-dimensional map and a damped Newton refinement
procedure. Its supplied candidate already meets the residual stopping
criterion, so this check does not alter it. The eight F candidates are
the endpoints of independent float64 reconstructions at $t=10000$.
All already meet the acceptance bounds, RMS $\leq10^{-12}$ and maximum
component $\leq10^{-10}$; no Newton--Krylov refinement was needed.
Clustering uses these same distance bounds in fixed coordinates.
Small residuals and numerical coincidence do not establish global root
uniqueness or rigorous root enclosures.

The update Jacobian includes the identity residual term, the derivative
of the output nonlinearity, the trained MLP weights, and the actual ReLU
activation pattern. Orientations are excluded from its 9216 state
variables. Each output cell has five $16\times16$ blocks corresponding
to itself and the east, west, north, and south source cells. Sparse
matrix actions and their transposes are checked against automatic
differentiation; central differences use step sizes
$10^{-3},10^{-5},10^{-7},10^{-9}$ in random and localized directions.
ReLU preactivations are inspected to distinguish derivative tests that
cross activation boundaries from small-step rounding effects.

For the homogeneous root, a Fourier mode proportional to
$\exp[i(k_xu+k_yv)]$ gives the symbol
\begin{equation}
 J(k)=B_0+B_Ee^{ik_x}+B_We^{-ik_x}
             +B_Ne^{ik_y}+B_Se^{-ik_y},
 \qquad k_{x,y}=2\pi n_{x,y}/24.
\end{equation}
All 16 eigenvalues are computed at each of the 576 wavevectors.
Directional differences are retained. For F*, the complete dense LAPACK
calculation gives all 9216 eigenvalues. Independent Arnoldi calculations
request 32, 64, and 128 leading eigenpairs, using Krylov subspace sizes
160, 256, and 400, tolerance $10^{-10}$, and maximum 10000 iterations.
Eigenpair residuals and agreement across calculations are checked.
Eigenvalue ranks at different wavevectors do not necessarily track the
same eigenvector branch. The decay time $-1/\log\rho$ describes the
slowest linear eigenmode, not a fitted exponential for arbitrary
perturbations.

\subsection{Nonlinear return tests and long observation}

Eight Gaussian perturbation directions are normalized to unit global
component RMS and reused at amplitudes $10^{-7},10^{-5},10^{-3}$ for
each root. Additional tests use both signs of selected eigenmode
components. For complex eigenvectors the largest component fixes a real
phase, after which nonzero real and imaginary parts are separately
normalized. The W tests include uniform and slowest nonuniform Fourier
modes; the F tests include its dominant mode. There are 42 perturbed W
trials and 30 perturbed F trials, plus unperturbed controls. These counts
include mode, sign, and amplitude variants and do not denote that many
independent random backgrounds.

Each trajectory is followed for 4096 updates, with unresolved cases
eligible for observation through 10000. Microscopic return is confirmed
at the last state of the first 32-state window satisfying both RMS
distance $\leq10^{-10}$ and maximum distance $\leq10^{-8}$ to the
original root. Entry and confirmation are distinct times. The linear
prediction repeatedly applies the same root Jacobian to the actual
represented initial difference, through update 128. Figure~\ref{Fig_S13} averages
only the eight random directions at each amplitude; full-vector relative
errors are summarized only while nonlinear RMS exceeds $10^{-13}$.
Unresolvable late differences are not interpreted as physical deviations.

Figure~\ref{Fig_S14} is a separate cohort of 64 standard Gaussian starts, evolved
without interventions in float32 on CUDA through $t=100000$. Formation
is confirmed after 16 consecutive exact F masks. Every subsequent mask
is checked, while hidden-state summaries are stored at selected times.
Hidden drift is measured from each organism's own confirmation state,
not from a float64 root. Precision replays and deterministic controls
do not increase the count of independent initial fields.

\subsection{Common and residual principal component analyses}

Main Figure~\ref{Fig_5} uses eight float64 trajectories sampled at
$t=0,1,2,4,8,16,32,64,128,256,512$, and at $t=1024,9999,10000$.
A single jointly feature-centered PCA is fitted to their 112 flattened
full-state vectors, with equal sample weight and no feature scaling.
Every organism and every stored time receives equal weight, including
both late samples. The sign of each axis is fixed by its largest loading.
Explained variance refers to the corresponding fitted dataset, not to
the binary readout. Connecting sparse checkpoints does not supply
unobserved intermediate states or exact formation times.

For residual PCA, the mean across organisms is subtracted at each time,
then a common feature-centered PCA is fitted to all residual samples.
No organism-specific PCA, temporal amplitude normalization, or artificial
offset is applied. Near convergence, a common reference trajectory is
subtracted before summing offsets with compensated summation, avoiding
loss of tiny differences when forming a large absolute centroid.
The dispersion $V=\sum_k\|H_k-\overline H\|_2^2/(KND)$, $K=8$, is
independently checked using
\begin{equation}
 V(t)=\frac{1}{K^2ND}\sum_{k<l}\|H_k(t)-H_l(t)\|_2^2.
\end{equation}
The squared one-unit-in-the-last-place reference is a representation
scale of late stored fields, not a certified noise floor. Maxima reported
for dispersion refer to the stored times, rather than a continuously
resolved peak.

\subsection{Interpolation experiments and organizer-free screening}

Main Figure~\ref{Fig_6} uses $H(\alpha)=(1-\alpha)W+\alpha F^*$ at
$\alpha=0,0.01,\ldots,1$. There is no extra organizer pulse and no
clamping of any state component. All 101 starts are evolved for 4096
updates unless microscopic return to W or F* is confirmed earlier by
the 32-state criterion. Cases not returned are followed through 10000.
Other stationary candidates require outgoing-step RMS $\leq10^{-10}$
and maximum component $\leq10^{-8}$ at every final-window state.
The two sampled transitions adjoining the alternative-state region are
refined by midpoint subdivision until bracket width is below $10^{-4}$,
adding seven starts per bracket. All 115 endpoints are retained in
Figure~\ref{Fig_S15}. Discrete sampled alpha sets are not inferred continuous basin
intervals. Figure~\ref{Fig_S16} includes an independent original-Torch versus
NumPy replay of the selected W/F-returning pair from identical saved
starts; this does not verify local stability of the additional candidates.

For main Figure~\ref{Fig_7}, the primary organizer-free family is
$H(0)=\sigma Z$, with independent standard Gaussian components and
$\sigma=0.05,0.1,0.2,0.5,1,2,3,4$, using 64 replicate fields at
each amplitude. Within this family the standardized field is paired
across amplitudes. Additional families use 32 replicates per amplitude
$\sigma=0.5,1,2$: variance-one uniform and Laplace noise, spatially
correlated Gaussian fields of widths one or two lattice cells,
Gaussian fields with first-four-channel pairwise correlation 0.5,
and Gaussian fluctuations added around W rather than zero. Spatial
correlation is generated by circular convolution with a normalized
separable Gaussian kernel, using minimum periodic coordinate distances;
division by the kernel's Euclidean norm preserves unit pointwise
variance before scaling. Channel correlation uses a common per-cell
Gaussian component added to each of the first four independent channels,
with division by $\sqrt{2}$. The uniform interval is
$[-\sqrt{3},\sqrt{3}]$ and the Laplace scale is $1/\sqrt{2}$.
Clipped controls at $\sigma=2,4$ reuse the first 16 primary Gaussian
fields per amplitude, clipped to $[-4,4]$. In total there are 28
conditions and 1120 runs. No organizer, spatial marker, rejection of
unfavorable starts, or temporal noise is introduced.

Initial fields are generated in float64 and rounded once to float32.
Screening uses these stored float32 values on GPU. At 1024 updates,
provisional stationarity requires outgoing-step RMS $\leq10^{-6}$
and maximum component $\leq10^{-4}$ for the final 32 states;
provisional W return uses distances $\leq10^{-5}$ and $\leq10^{-3}$.
Unresolved runs continue to 4096 updates. The screen's 48 selected CPU
replays promote the exact same initial values to float64 and evolve to
10000 updates. Selection reserves eight baseline runs and the first four
unresolved runs, then prioritizes representatives of nonwhite mask
classes by decreasing frequency and first run ID, within the fixed cap.
Strict stationarity and known-root return use RMS $10^{-10}$ and maximum
$10^{-8}$ over the final 32 states. Screening frequencies retain their
original per-condition denominators; selected replays are not pooled
into frequency estimates. Same-time precision comparisons are kept
separate from comparisons at different observation horizons.

The binary catalog assigns each mask the lexicographically smallest
packed representation among all 576 toroidal translations. Rotations
and reflections are not identified. Microscopic comparisons minimize
component RMS over translations using Fourier cross-correlation followed
by direct differences, with grouping thresholds $10^{-4}$ for screening
and $10^{-8}$ for confirmations. Exact F matching requires complete-mask
equality with a translated target, not merely overlap with an F-like
fragment. Catalog membership, stationarity, and local stability remain
distinct classifications. Neither persistent activity nor an unchanged
binary pattern establishes a limit cycle or chaos.

\subsection{Repeated stochastic perturbations, episodes, and uncertainty}

Main Figure~\ref{Fig_8} and Figures~\ref{Fig_S20}--\ref{Fig_S22} begin from the same verified F* and
use float64 CPU updates. The parameter grid is
$P\in\{0.001,0.003,0.01,0.03,0.1,0.3,1\}$ and
$\sigma\in\{0.1,0.3,0.6,1,2,4\}$, with 16 independent schedule
replicates per condition, or 672 primary runs. At each driven time
$t=0,\ldots,4095$, a uniform variate decides whether $U_t<P$.
If so, one uniformly chosen cell receives $\sigma\xi_t$, with
$\xi_t\sim\mathcal{N}(0,I_{16})$, before applying the original map.
The realized pulse norm is random; $\sigma$ is its component SD.
The same uniform, cell-location, and standardized Gaussian schedules
are reused across conditions for a given replicate index. Eight
deterministic technical controls do not contribute additional
independent replicates to the primary maps.

Pulses cease at global state $H(4096)$, followed by 4096 autonomous
updates to $H(8192)$. The primary endpoint is this same recovery duration
for every run. Only the five cases unresolved at that endpoint receive
conditional extensions to at most 10000 recovery updates; their later
classification is reported separately. Return confirmation requires
32 consecutive ordinary states within both microscopic distance bounds
of the original F*. Other stationary endpoints satisfy the outgoing-step
bounds; translated known roots and the homogeneous W reference are
checked separately. Exact final F masks are not automatically F* returns.

Driven summaries use $H(1),\ldots,H(4096)$, excluding instantaneous
post-pulse states $H^+(t)$. A damage episode is a maximal consecutive
sequence of ordinary states with nonzero Hamming error. An episode is
completed when an ordinary exact F mask reappears within the same phase;
episodes extending through the phase boundary are right-censored there.
Immediate post-pulse errors are tabulated separately, including events
that the next update repairs. Recovery entry, its confirmation 31 updates
later, and persistence through the observed endpoint are recorded
separately. Main-example time axes share the primary horizon, even if a
selected run was observed longer. Example choices follow archived rules
for intact, repaired, and finite-nonreturn behavior; they do not supply
additional independent statistical evidence.

For Figure~\ref{Fig_S20}, uncertainty in medians of run-mean RMS and means of
exact-mask time fractions uses 10000 bootstrap resamples of the 16
complete schedule replicates, with replacement. A single resampling
index matrix is used across conditions (seed 3999), preserving pairing.
Intervals are the 2.5th and 97.5th percentiles. The organizer-free
paired-amplitude analysis likewise uses 10000 replicate resamples
(seed 3888); spatial-profile uncertainty uses 2000 whole-organism
resamples (seed 340100). Pointwise Wilson 95\% intervals are used for
binomial proportions, without a claim of simultaneous coverage over
the parameter grid. SD and empirical-quantile bands describe variation
among organisms; within-shell cell ranges have a different meaning and
are labeled separately. Cells, repeated times, technical controls, and
precision replays are never counted as additional independent organisms.
All classifications use actual stored values and individual observation
horizons, irrespective of display floors or missing-data padding.

\subsection{Dynamics of untrained cellular media}
\label{sec:untrained_media_methods}

To distinguish properties of the original architecture from those of the
selected trained model, we initialized 16 independent untrained models
using the unchanged original constructor and weight seeds 410100--410115.
This retains the original initialization of every linear layer, including
biases and readout: the final update weights are Gaussian with SD 0.02,
their biases are zero, and the readout bias is $-1$. Initialization is
performed in the original float32 precision before parameters are
promoted to float64. No optimization is performed. The trained reference
is the same F-R1 checkpoint at step 2500 used throughout the paper.
The separately archived initial R1 weights, exactly reproduced using
their original seed 205700, provide an additional single-model reference;
they do not replace any of the 16 independent models.

Four independent standardized Gaussian fields (seeds 410200--410203)
are reused identically across all models. Conditions A and B have
component SD 0.05, with B alone receiving the original organizer at
$(\mathrm{row},\mathrm{column})=(0,0)$; C and D scale the same fields
to SD 0.5 and 2, respectively, without an organizer. The organizer adds
2 to the first four state components once, with no later forcing.
There is no selection by initial phenotype. All 256 primary untrained
trajectories, 16 trained trajectories, and 16 historical-initialization
trajectories evolve for 4096 synchronous updates at fixed zero polarity
in float64. Batched evaluation wraps the original update directly;
pre-run comparisons with separate direct calls are bitwise identical
for all 18 models. A prospective plan fixes seeds, metrics, thresholds,
and selection before starting the cohort.

At every update we measure outgoing activity
$A(t)=\|\mathcal{G}(H(t))-H(t)\|_2/96$, its maximum absolute
component, and spatial heterogeneity
\begin{equation}
 V_{\mathrm{space}}(t)=\frac{1}{ND}\sum_i
       \|h_i(t)-\overline h_{\mathrm{space}}(t)\|_2^2.
\end{equation}
This spatial variance is distinct from the between-organism dispersion
in main Figure~\ref{Fig_5}. Horizontal and vertical neighbor correlations pool
the per-channel spatially centered covariances and divide by
$V_{\mathrm{space}}$; they are undefined when this variance is at most
$10^{-24}$. Mean squared neighbor differences remain defined and are
also archived. The paired A/B response uses both global RMS and
cellwise Euclidean distances. Reproducibility uses all six pairwise
RMS distances among the four endpoint fields per model and condition,
in absolute coordinates without translation optimization. The complete
per-model values, including neighbor diagnostics, are retained with the
data. Own original readouts are displayed only as additional projections;
their meanings are not assumed equivalent across untrained and trained
models. Exact F counts require the complete fixed-coordinate target
mask, using the same positive-logit rule in every model.

Full fields are stored at $t=0,4,16,64,256,1024,4096$ and at every
time from 4065 through 4096. An additional single outgoing update at
4096 supplies the endpoint residual. Numerical stationarity requires
RMS $\leq10^{-10}$ and maximum component $\leq10^{-8}$ for all
32 final-window steps. Four field replicates are averaged within each
untrained model before computing the median and 10--90\% quantiles
across the 16 weight initializations. The trained reference's four
fields are shown separately; dotted curves summarize the four fields
of the historical R1 initialization. Neither reference provides an
ensemble of independently trained models.

The representative untrained model in Figure~\ref{Fig_S23} is chosen by joint
median proximity of its field-mean final activity and variance in
condition B: squared rank distances from the two median ranks are
summed, with model ID breaking ties. The representative field is
closest to its model's mean endpoint activity and variance in squared
log-distance, using floors $10^{-16}$ and $10^{-24}$ only for this
selection. A different stationarity-class example would be added if
present; none occurs among the untrained models. Maps retain the same
coordinates and common scales. Exact zeros are white in logarithmic
maps; positive values below the stated scale are saturated at its lower
color. In activity and variance traces, filled downward endpoint markers
denote zero and open markers positive values below the display floor.

None of the 256 untrained trajectories, or the 16 historical R1-initial
trajectories, meets the stationarity criterion by 4096 updates. All four
trained standard-organizer fields form an exact F; no untrained
trajectory attains that complete fixed-coordinate mask in the recorded
window. The trained reference has 15 stationary endpoints out of its
16 trajectories; one moderate-noise case remains active. Thus spatial
heterogeneity and a spreading organizer response can occur without
training, while the tested untrained initializations do not reproduce
the trained standard F-forming behavior. These are finite observations
of one architecture and one trained reference, not a general causal
estimate of training effects. Stationarity is not a local-stability
proof, and continued activity does not identify chaos or a limit cycle.
No additional spectra, PCA, or basin analyses are performed.
\subsection{Reduced cellular state dimensionality}
\label{sec:low_dimensional_media}

To assess whether the target morphology requires a high-dimensional
cellular state, we trained two independently initialized networks at
each of three reduced state dimensions ($D=4,2,1$), retaining the
original local interaction scheme and training objective. The lattice
remained $24\times24$ with periodic boundaries and synchronous updates.
The perception and output dimensions were adjusted to $4D$ and $D+1$,
respectively, while the hidden layer retained 64 ReLU neurons. The extra
output is the disabled angle update. Including the linear phenotypic
readout, parameter counts are 5282, 1418, 774, and 452 for $D=16,4,2,1$.
All cells share these parameters. The organizer adds 2 to the first
$\min(D,4)$ state components, giving impulse norm
$2\sqrt{\min(D,4)}$. Both impulse norm and parameter count therefore
change with state dimension; these experiments do not isolate dimension
as the only changed quantity. Prescribed orientations remain additional
local parameters: a scalar-state model has one dynamic state component,
not an orientation-free cell.

Each reduced network was trained from random initial weights for 10000
optimization steps. Initial state components have Gaussian SD 0.05.
Adam used learning rate 0.001, batch size eight, gradient clipping at
norm one, and full 128-step backpropagation through time. The original
early/late morphology loss, equally weighted four reference
orientations, and static angular SD mixture $0^\circ/5^\circ/10^\circ$
with probabilities $0.25/0.5/0.25$ were retained. Validation occurred
every 250 steps on 32 fixed fields. Selected checkpoints were evaluated
on 64 previously unseen initial fields per angular-disorder condition,
including 16 in each reference orientation. Fields were paired across
angular conditions and models within each dimensionality experiment;
models are reported separately rather than pooled into $n=128$.
Success required exact formation of the full 576-pixel target mask by
update 48 and uninterrupted retention through update 256. Formation
alone and endpoint correctness were measured separately.

One scalar-state network, R1, was subsequently trained for another
10000 steps, starting at its complete step-10000 checkpoint with restored
Adam and random-generator states and reduced learning rate 0.0003.
Its best validation checkpoint was step 17750, and it was evaluated on
fresh test fields. This is a continuation of R1, not a third independent
scalar-state model. The selected initial-run checkpoints were 9000/10000
for 4D R1/R2, 9000/9750 for 2D R1/R2, and 9250/500 for 1D R1/R2.
The longer training budget of the continuation is distinct from the
original 10000-step comparisons.

Both two- and four-dimensional networks achieved 64/64 strict successes
at $0^\circ$ and $5^\circ$ angular disorder; at $10^\circ$, success
counts ranged from 56/64 to 63/64 (Figure~\ref{Fig_S24}).
Neither scalar-state network succeeded in the initial tests. After
extended training, the selected scalar-state network achieved 16/64
strict successes at $5^\circ$ and 3/64 at $10^\circ$, but none at
$0^\circ$. Formation counts alone were 0/64, 26/64, and 11/64;
mean endpoint Hamming errors were 1.00, 1.02, and 4.08 cells,
respectively. Thus, two dynamic state components per cell suffice for
reliable morphogenesis under the tested conditions, and even a scalar
state can support the target morphology in some realizations with
static orientational disorder. The mechanism behind the apparent
beneficial effect of moderate disorder remains unresolved. These
finite tests do not establish a minimum necessary dimension or a
universal success rate, nor comparable microscopic stability or dynamical
diversity in the reduced models. Their fixed points, spectra, long-term
stability, alternative attractors, and homeostasis were not examined.
\clearpage
\section{Supplementary Figures}

\clearpage

\clearpage

\clearpage

\clearpage

\clearpage

\clearpage

\clearpage

\clearpage

\clearpage

\clearpage

\begin{figure}[p]
\pdfbookmark[2]{Figure S11. Complete Fourier-mode analysis of the homogeneous white fixed point}{figS11}
\centering
\includegraphics[width=\linewidth,height=.66\textheight,keepaspectratio]{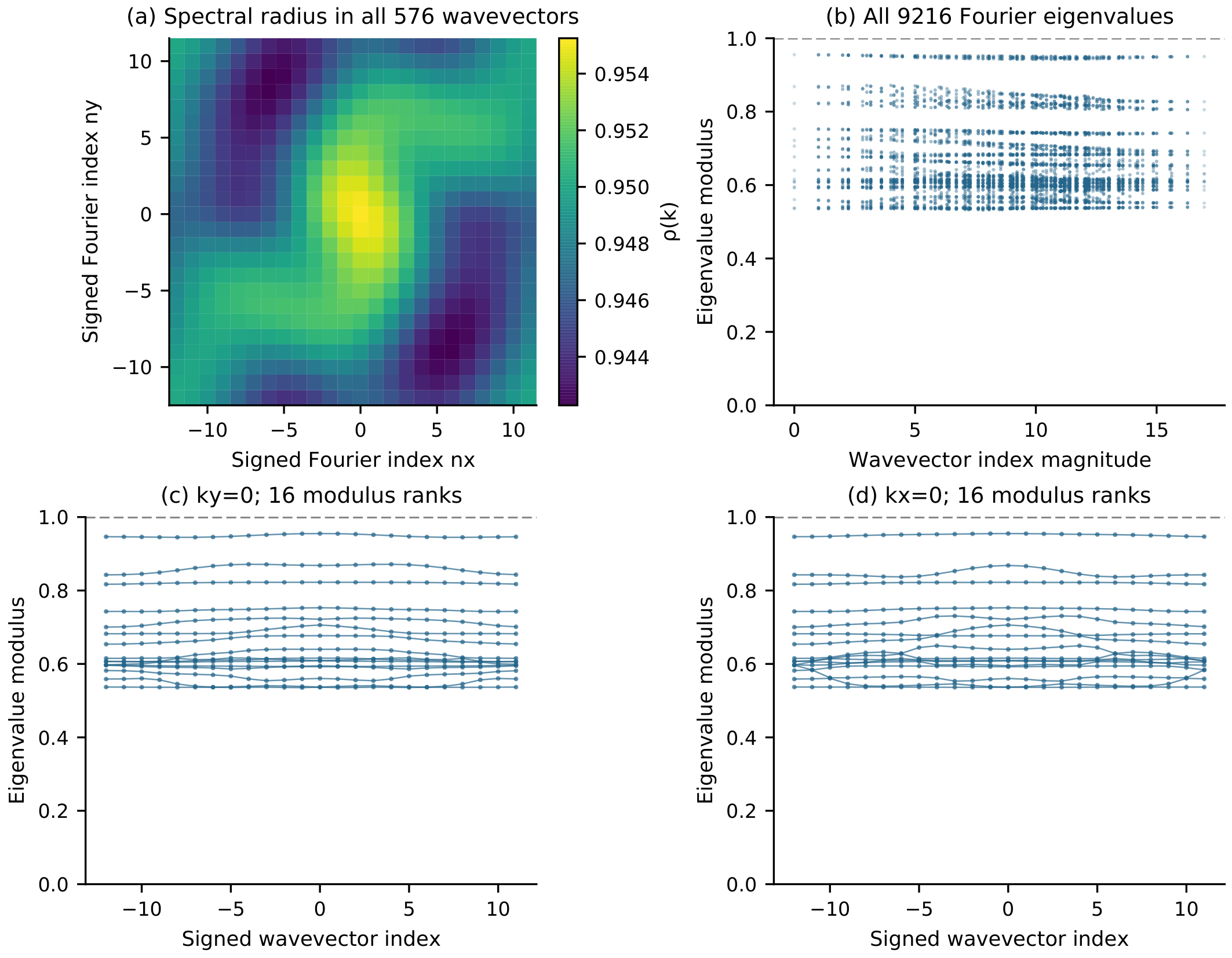}
\caption{\textbf{Complete Fourier-mode analysis of the homogeneous white fixed point.}
The original $24\times24$ periodic lattice has 576 wavevectors and a
$16\times16$ update symbol at each wavevector, accounting for all 9216
linearized degrees of freedom at fixed orientation. \textbf{(a)} Spectral
radius at each signed discrete wavevector index. Physical wavevectors are
$2\pi(n_x,n_y)/24$. \textbf{(b)} All 9216 eigenvalue moduli versus index
magnitude; points with equal magnitude are retained rather than averaged,
and radial plotting does not imply isotropy. \textbf{(c,d)} All 16 moduli
along the coordinate axes, ordered by modulus independently at each wavevector;
lines join ranks and do not track a unique eigenvector branch through crossings.
Dashed lines mark modulus one. The maximum is $0.9552511607$ at zero wavevector.
The Fourier calculation retains directional differences and is a complete
numerical spectrum on this finite lattice, not a continuum stability theorem.
The accompanying source table records every mode and complex eigenvalue.}
\label{Fig_S11}
\end{figure}
\clearpage

\begin{figure}[p]
\pdfbookmark[2]{Figure S12. Fixed-point verification, microscopic agreement, and ReLU margins}{figS12}
\centering
\includegraphics[width=\linewidth,height=.66\textheight,keepaspectratio]{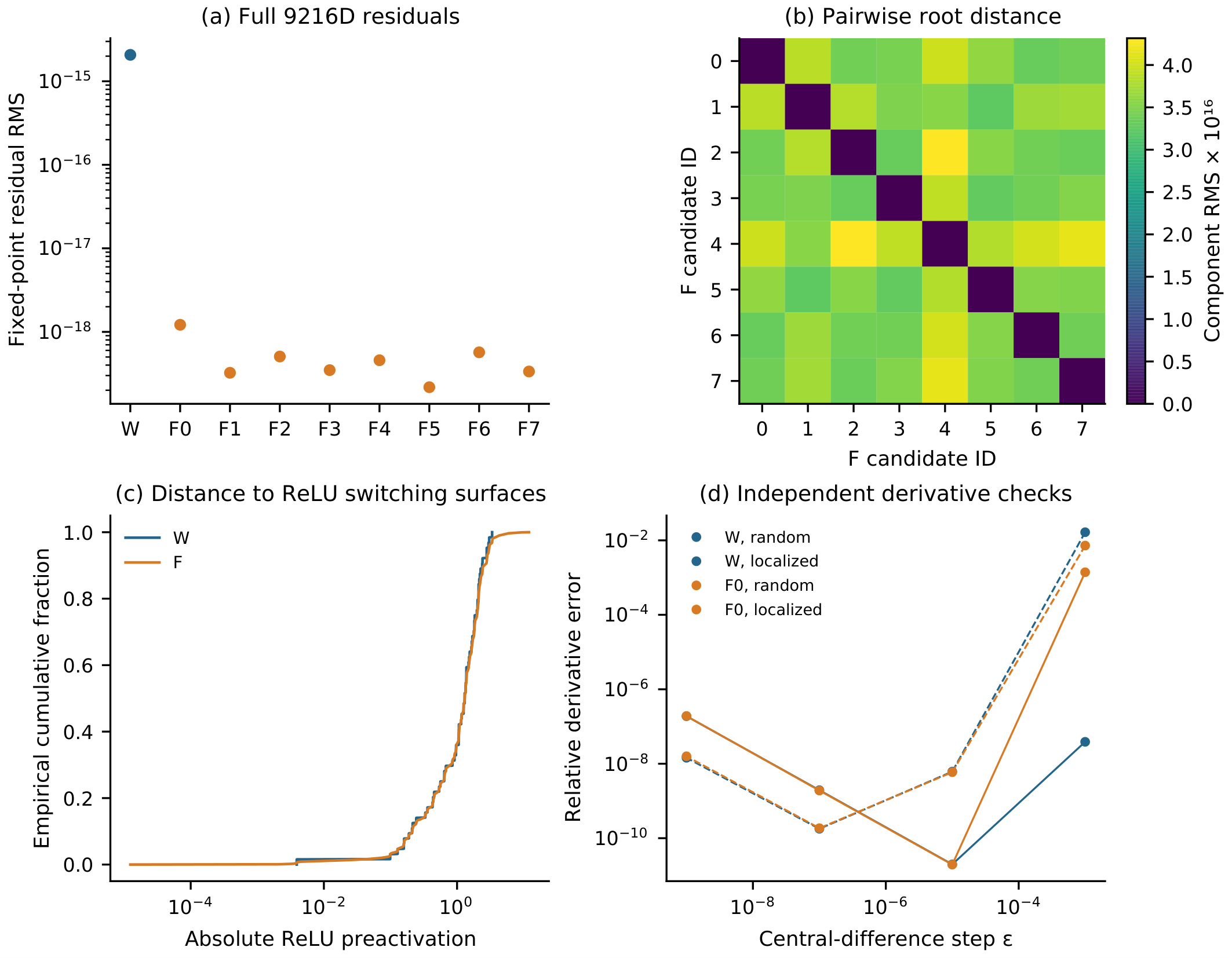}
\caption{\textbf{Fixed-point verification, microscopic agreement, and ReLU margins.}
\textbf{(a)} Component RMS residual $\|G(H^*)-H^*\|_2/96$ of the homogeneous
root and all eight F candidates from the float64 reconstructions.
\textbf{(b)} Pairwise component RMS distances between F candidates, without
translation optimization; the maximum is $4.32\times10^{-16}$ and all eight
are assigned to the same numerical root cluster. These comparisons do not
prove global uniqueness. \textbf{(c)} Empirical distributions of the absolute
values of all 36,864 ReLU preactivations at each root. The smallest distances
from zero are $3.91\times10^{-3}$ for $W$ and $1.24\times10^{-5}$ for $F^*$;
none is exactly zero. These preactivation distances are not state-space basin
radii. \textbf{(d)} Archived central finite-difference checks against the full
update Jacobian, in random and localized directions. Large-step deviations
include actual ReLU switches; small-step deviations can be dominated by rounding.
All calculations refer to the full 9216D map with the original weights and
fixed orientation, in float64. Small residuals and successful derivative
checks are numerical evidence, not formally certified root enclosures.}
\label{Fig_S12}
\end{figure}
\clearpage

\begin{figure}[p]
\pdfbookmark[2]{Figure S13. Linear predictions versus nonlinear relaxation near each fixed point}{figS13}
\centering
\includegraphics[width=\linewidth,height=.66\textheight,keepaspectratio]{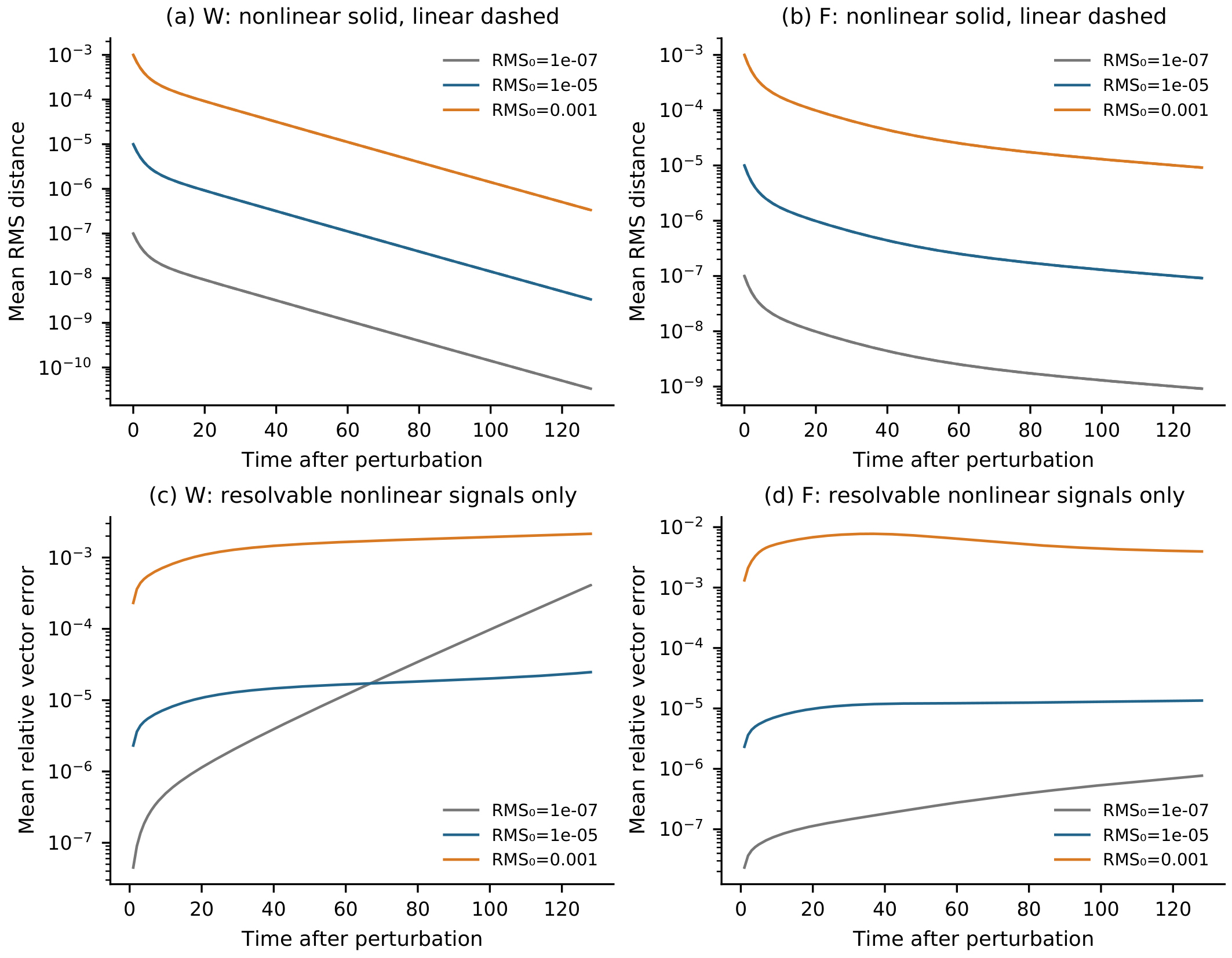}
\caption{\textbf{Linear predictions versus nonlinear relaxation near each fixed point.}
Eight archived Gaussian directions, each normalized to unit component RMS,
are tested at initial RMS $10^{-7},10^{-5},10^{-3}$. These are the same
24 random-direction tests per root as in main Figure~\ref{Fig_5}(g); eigenmode tests
are excluded from these averages. \textbf{(a,b)} Mean nonlinear RMS distance
to the original root (solid) and the archived prediction obtained by applying
the same fixed Jacobian repeatedly to the actual represented initial difference
(dashed), through 128 updates. \textbf{(c,d)} Mean full-vector relative error
$\|\delta H_{\rm nonlinear}-J^t\delta H(0)\|_2/\|\delta H_{\rm nonlinear}\|_2$.
A test/time contributes only while its nonlinear component RMS exceeds
$10^{-13}$; the conditional mean is omitted when no test remains resolvable.
The late numerical floor is not interpreted as physical disagreement.
Repeated amplitudes share directions and are not additional independent
background realizations. No exponential fit is imposed on random-direction
decay, and matching projected norms alone is not used as proof of vector agreement.}
\label{Fig_S13}
\end{figure}
\clearpage

\begin{figure}[p]
\pdfbookmark[2]{Figure S14. Independent long observation of 64 F-forming initial fields}{figS14}
\centering
\includegraphics[width=\linewidth,height=.66\textheight,keepaspectratio]{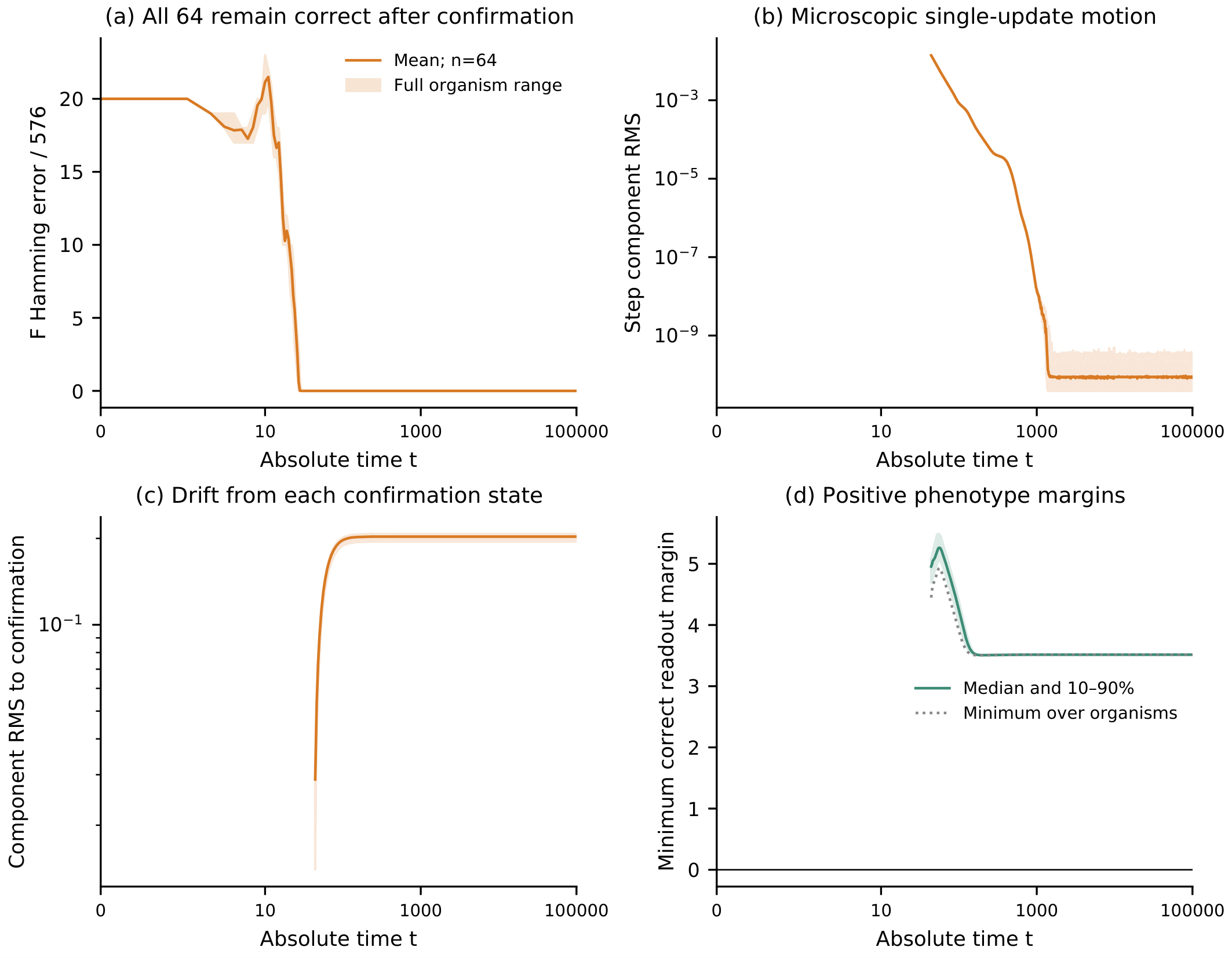}
\caption{\textbf{Independent long observation of 64 F-forming initial fields.}
This separate cohort uses the original model in float32 on CUDA, fixed zero
orientation, and no interventions; it is not the eight float64 root-verification
runs. \textbf{(a)} Whole-grid Hamming error, mean and full organism range.
All 64 form the F, with confirmation after 16 consecutive correct masks at
$t=42$--44, and none fails thereafter through $t=100{,}000$. Every archived
update was checked for errors; the plot uses all times through 128 plus the
stored summary times. \textbf{(b,c)} Single-update component RMS motion and
RMS drift from each organism's own confirmation state: median and 10--90\%
organism quantiles, at all stored summary times from 44 onward. Step RMS
measures adjacent updates, not differences between summary samples. Drift
from confirmation is not distance to the verified float64 root.
\textbf{(d)} Minimum correctly signed readout logit within each organism:
median, 10--90\% range, and cohort minimum. Axes are linear near zero time and
logarithmic thereafter; positive margins indicate correct binary classification.
Numerical residual activity depends on precision. Zero observed failures over
a finite horizon establishes neither an infinite lifetime nor a hidden-aging mechanism.}
\label{Fig_S14}
\end{figure}
\clearpage
\begin{figure}[p]
\pdfbookmark[2]{Figure S15. Microscopic characterization of the interpolated-state scan}{figS15}
\centering
\includegraphics[width=\linewidth,height=.77\textheight,keepaspectratio]{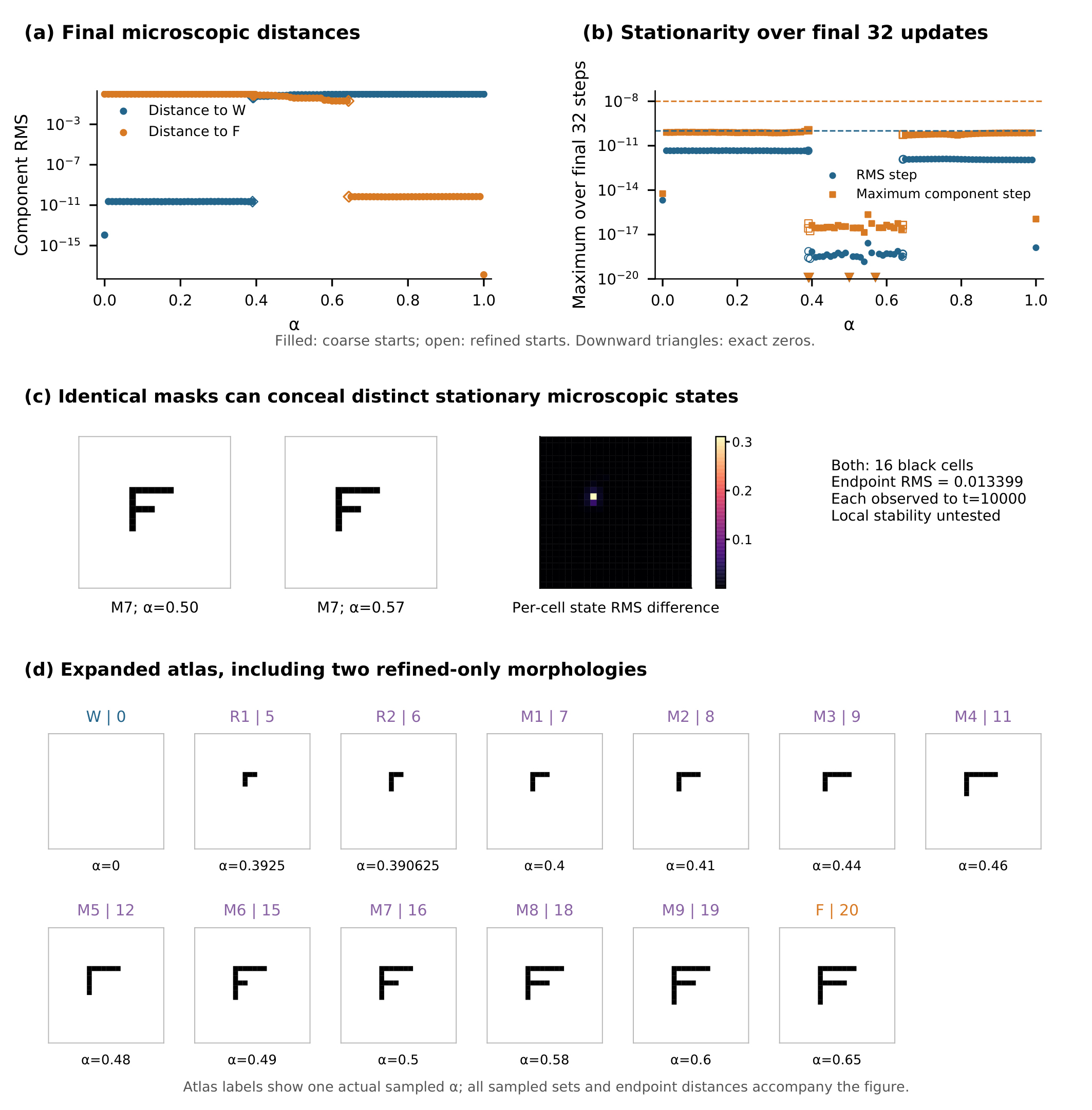}
\caption{\textbf{Microscopic characterization of the interpolated-state scan.}
\textbf{(a)} Final component RMS distances to $W$ and $F$ for all 101 coarse
(filled) and 14 refined (open) starts. \textbf{(b)} Maximum outgoing step RMS
and maximum component step over the final 32 updates; dashed lines mark
$10^{-10}$ and $10^{-8}$. Exact zeros are downward triangles.
Root-returning runs stop after 32 consecutive updates with RMS distance
$\leq10^{-10}$ and maximum component distance $\leq10^{-8}$; other
candidates run to 10000 updates. \textbf{(c)} Starts at $\alpha=0.50$ and
0.57 share the 16-cell M7 mask but have stationary endpoint RMS separation
0.013399. The heatmap gives their per-cell component RMS difference.
\textbf{(d)} Full-field atlas including the five- and six-cell refined-only
masks R1/R2. Each alpha label identifies one actual representative; full
sampled sets and endpoint tables accompany the plotting source. Binary
identity is distinct from microscopic identity. Numerical stationarity
does not establish local stability of the additional candidates.}
\label{Fig_S15}
\end{figure}

\clearpage
\begin{figure}[p]
\pdfbookmark[2]{Figure S16. Sampled transitions, mask histories and independent replay}{figS16}
\centering
\includegraphics[width=\linewidth,height=.77\textheight,keepaspectratio]{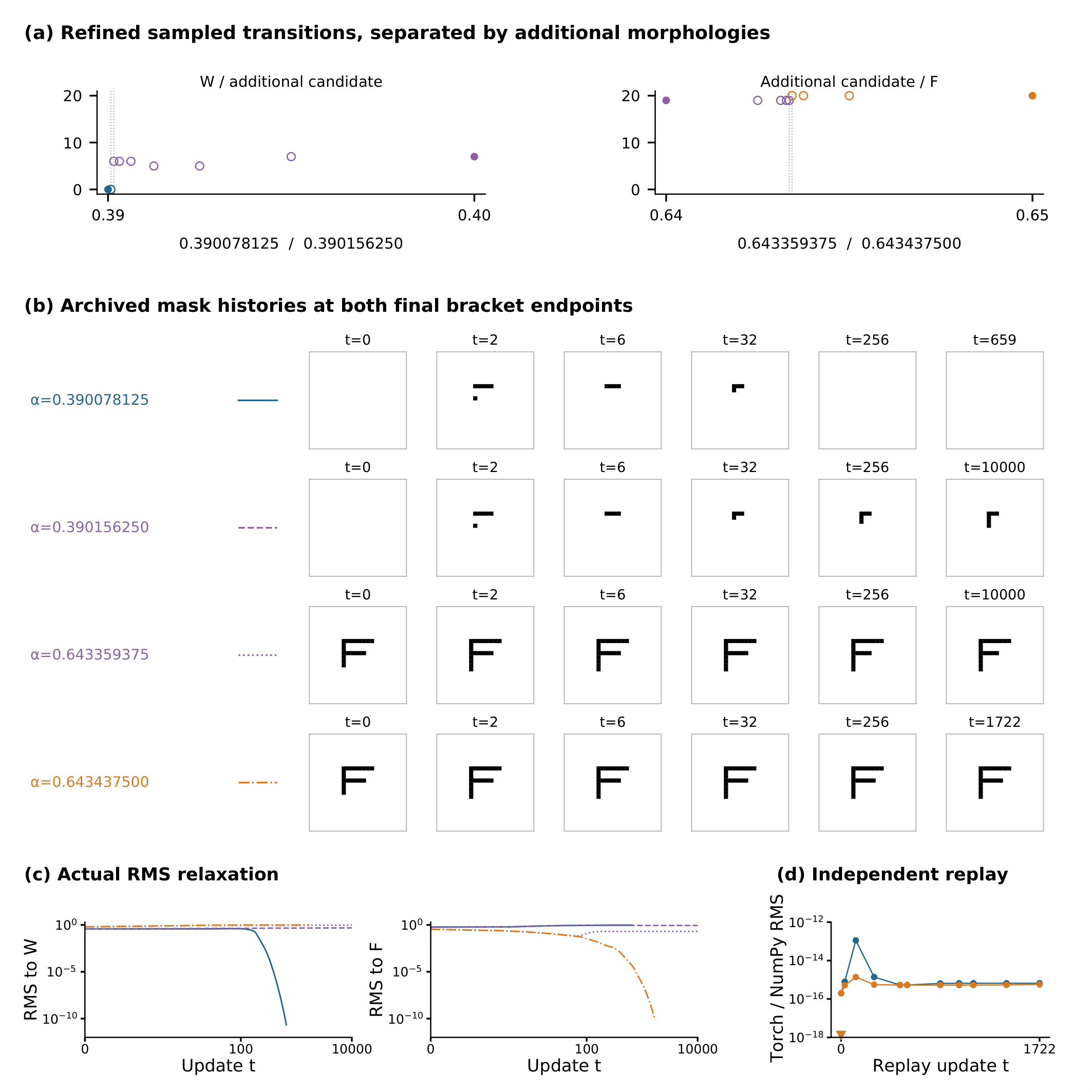}
\caption{\textbf{Sampled transitions, mask histories and independent replay.}
\textbf{(a)} Coarse (filled) and refined (open) observations near the W/other
and other/F transitions. Dotted lines and printed values identify the final
sampled brackets; neither is a direct W/F boundary.
\textbf{(b)} Actual archived masks at both bracket endpoints. All fields are
$24\times24$ with identical centering; the final-column times differ and are
explicitly labeled. \textbf{(c)} Corresponding full RMS histories to $W$ and
$F$; colors and line styles match the row labels in (b).
Curves stop at their recorded horizons and are not extended artificially.
\textbf{(d)} Archived independent Torch/NumPy replay of the W- and F-returning
starts ($\alpha=0.390078125,0.6434375$), through 1722 updates. Maximum
checkpoint RMS disagreement is $1.13\times10^{-13}$; all replayed binary
masks agree exactly. Exact-zero differences are triangles. This replay
does not test local stability of the additional stationary candidates or
imply a tiny W/F initial-state difference.}
\label{Fig_S16}
\end{figure}

\clearpage
\begin{figure}[p]
\pdfbookmark[2]{Figure S17. Complete repertoire of screening endpoint masks}{figS17}
\centering
\includegraphics[width=\linewidth,height=.77\textheight,keepaspectratio]{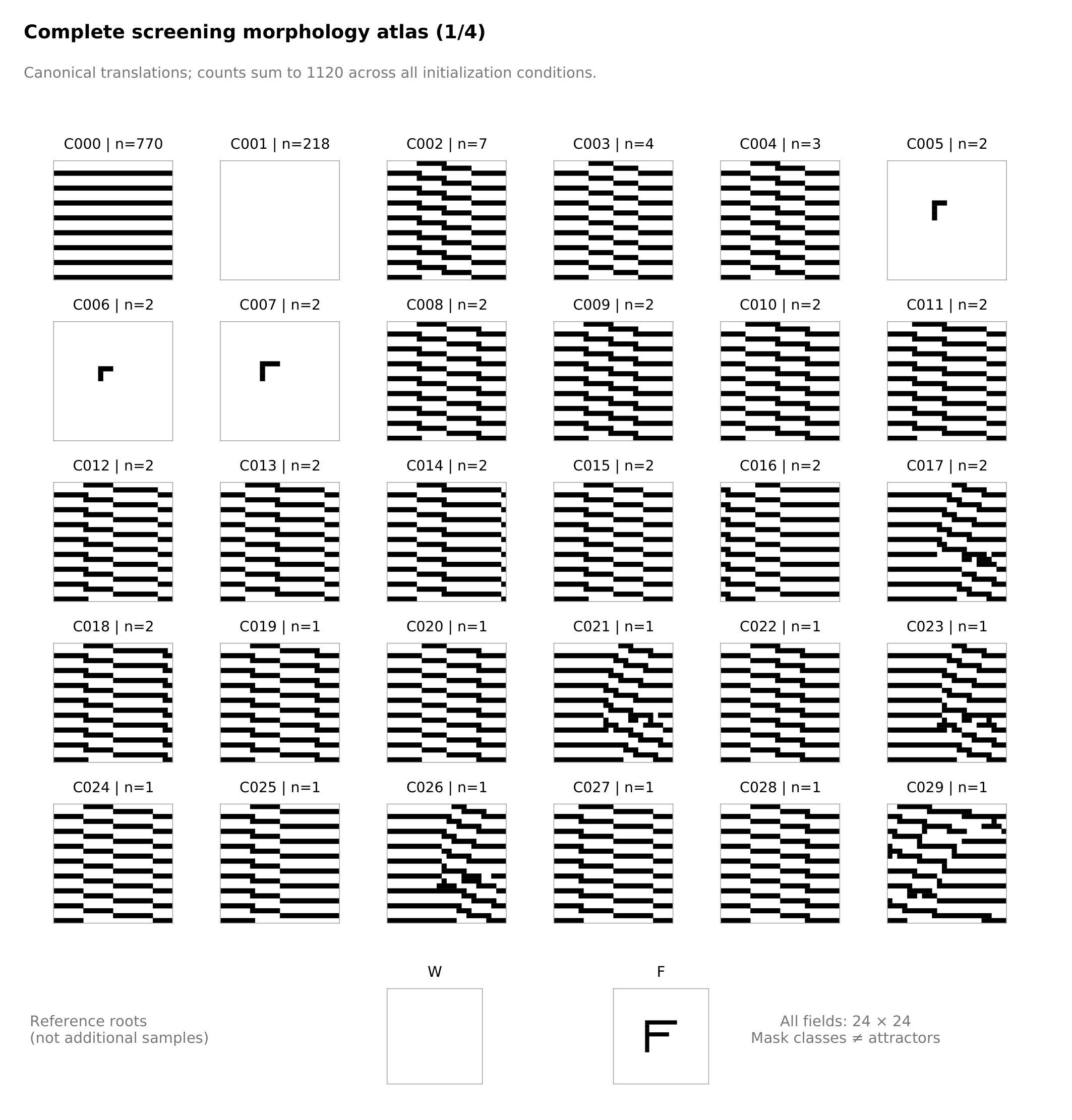}
\caption{\textbf{Complete repertoire of screening endpoint masks.}
All 109 classes modulo periodic translations are shown across four pages,
in catalog order with class IDs and frequencies among 1120 endpoints.
Each image is the archived canonical mask, displayed with the same fixed
translation and full $24\times24$ geometry. Rotations and reflections are
not identified. Separate $W$ and $F$ root references are not additional
samples. Screening uses float32 on GPU and ends after 1024 or 4096 updates;
classes include provisional stationary and unresolved endpoints. These
are binary mask classes, not demonstrated stable attractors, and their
pooled frequencies are not basin-volume estimates.}
\label{Fig_S17}
\end{figure}

\clearpage
\begin{figure}[p]
\centering
\includegraphics[width=\linewidth,height=.77\textheight,keepaspectratio]{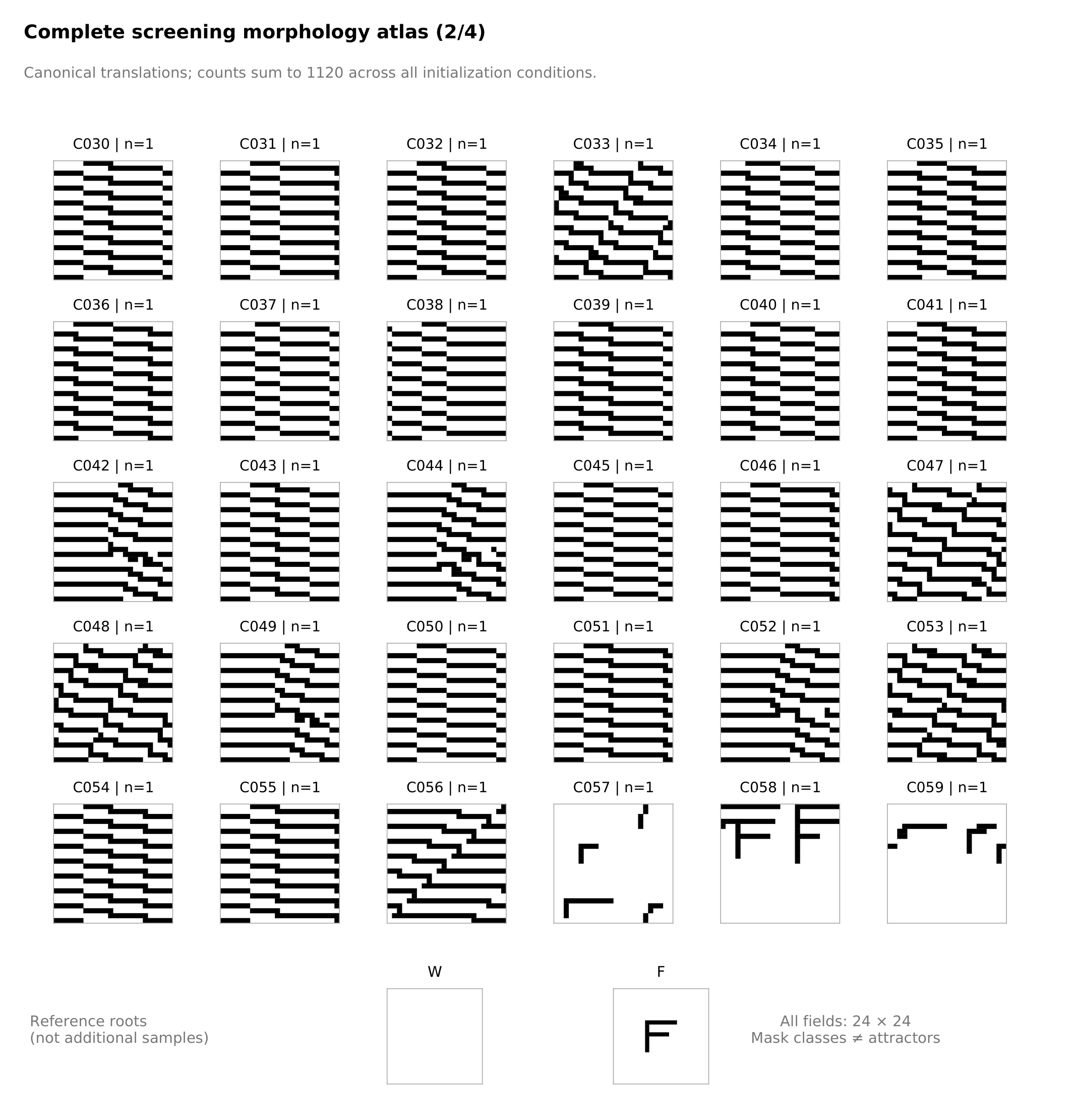}
\par\vspace{10pt}\raggedright\small\textbf{Figure~\ref{Fig_S17} (continued).} Complete screening morphology atlas, page 2/4. Class IDs and frequencies retain the original catalog order; the reference roots are not additional samples. Binary classes are not demonstrated attractors.
\end{figure}

\clearpage
\begin{figure}[p]
\centering
\includegraphics[width=\linewidth,height=.77\textheight,keepaspectratio]{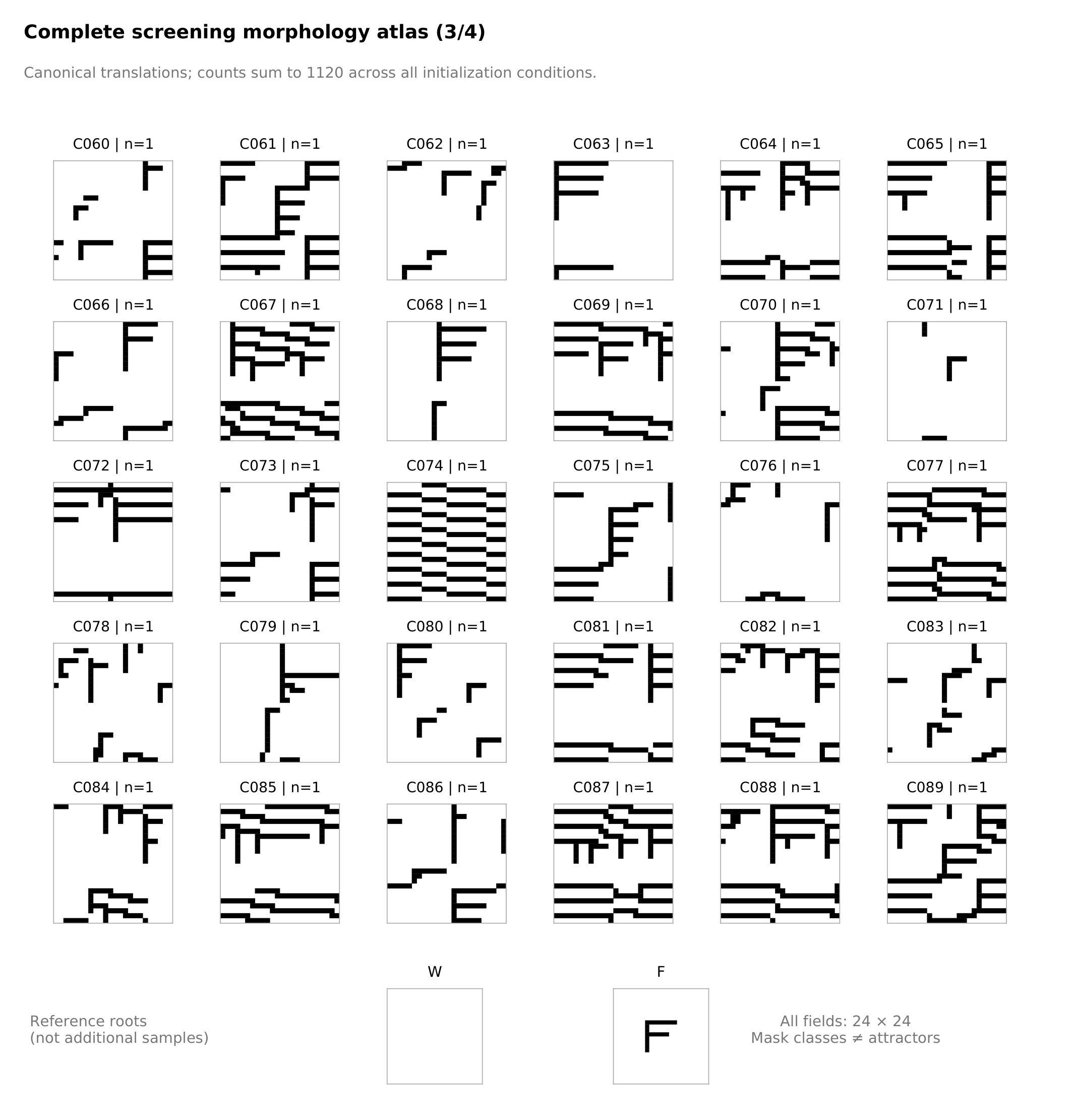}
\par\vspace{10pt}\raggedright\small\textbf{Figure~\ref{Fig_S17} (continued).} Complete screening morphology atlas, page 3/4. Class IDs and frequencies retain the original catalog order; the reference roots are not additional samples. Binary classes are not demonstrated attractors.
\end{figure}

\clearpage
\begin{figure}[p]
\centering
\includegraphics[width=\linewidth,height=.77\textheight,keepaspectratio]{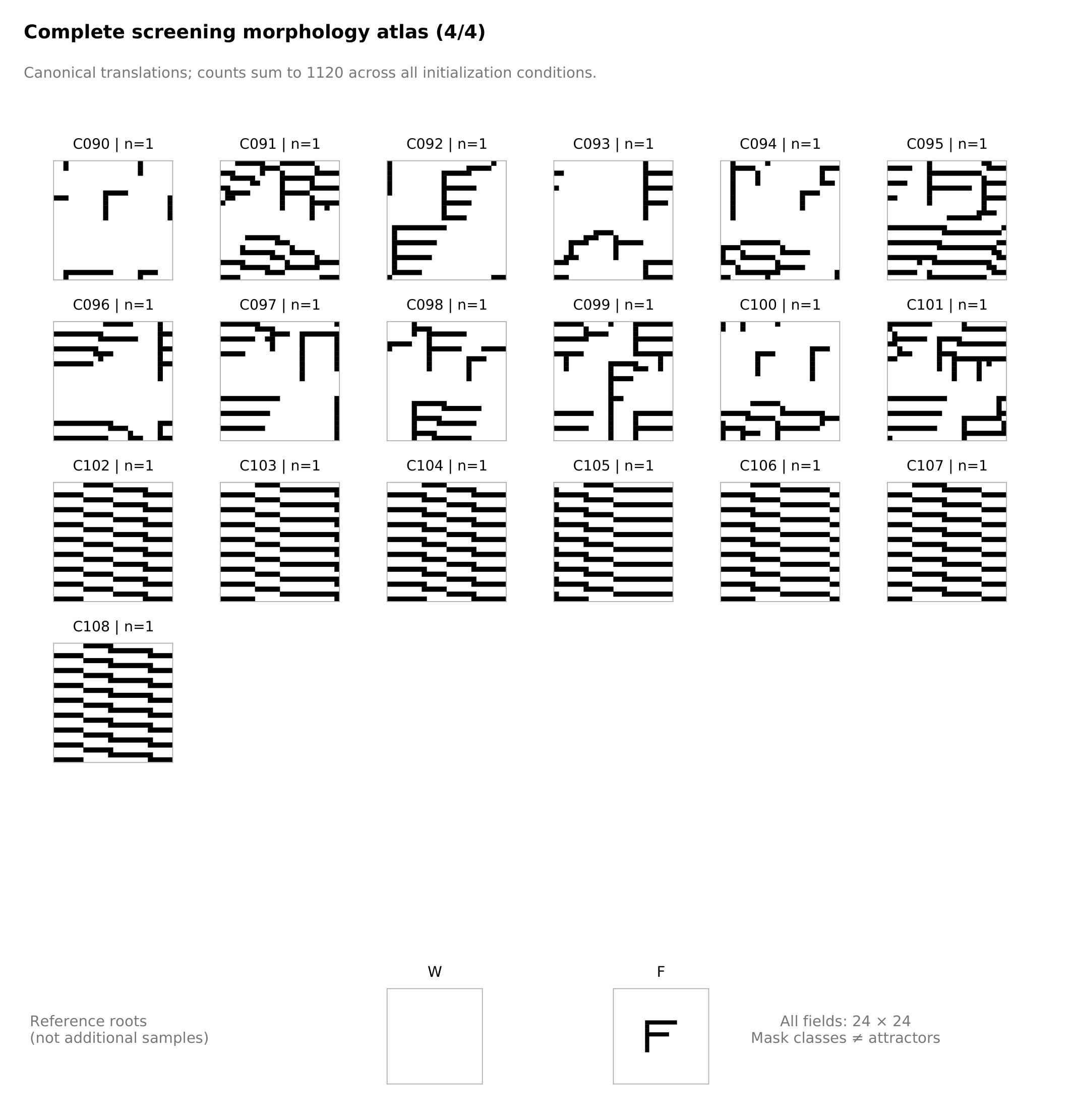}
\par\vspace{10pt}\raggedright\small\textbf{Figure~\ref{Fig_S17} (continued).} Complete screening morphology atlas, page 4/4. Class IDs and frequencies retain the original catalog order; the reference roots are not additional samples. Binary classes are not demonstrated attractors.
\end{figure}

\clearpage
\begin{figure}[p]
\pdfbookmark[2]{Figure S18. Dependence on the statistics of the initial field}{figS18}
\centering
\includegraphics[width=\linewidth,height=.77\textheight,keepaspectratio]{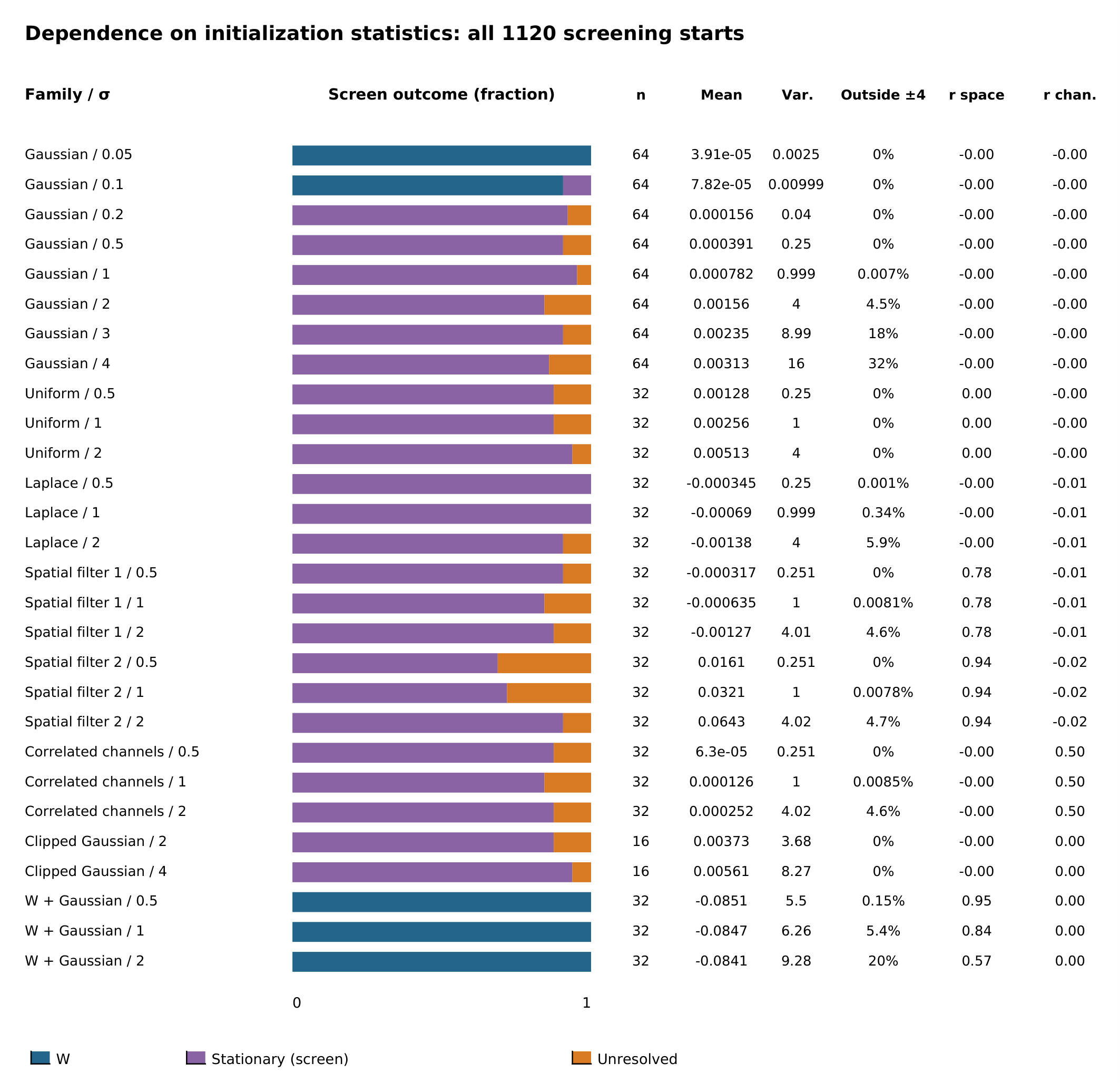}
\caption{\textbf{Dependence on the statistics of the initial field.}
All 1120 starts are retained, with condition-specific sample sizes and
float32 screening frequencies. Initial-field mean, variance, fraction
outside $[-4,4]$, spatial-neighbor correlation and mean first-four-channel
correlation are averaged over the actual stored fields. For W-centered
controls these statistics include the W channel offsets. Spatial filters
have widths 1/2; channel-correlated fields use correlation 0.5 in the first
four channels. Only explicitly clipped controls truncate values at
$\pm4$. Standardized fields are paired across noise levels within each
family; clipping controls are paired with their Gaussian originals.
Per-start statistics and pair IDs accompany the source data. Different
initialization distributions must not be pooled into one basin-volume
estimate. Screening stationarity is provisional: final-32-update step
RMS $\leq10^{-6}$ and maximum component step $\leq10^{-4}$.}
\label{Fig_S18}
\end{figure}

\clearpage
\begin{figure}[p]
\pdfbookmark[2]{Figure S19. Long-term activity and numerical comparisons for all selected replays}{figS19}
\centering
\includegraphics[width=\linewidth,height=.77\textheight,keepaspectratio]{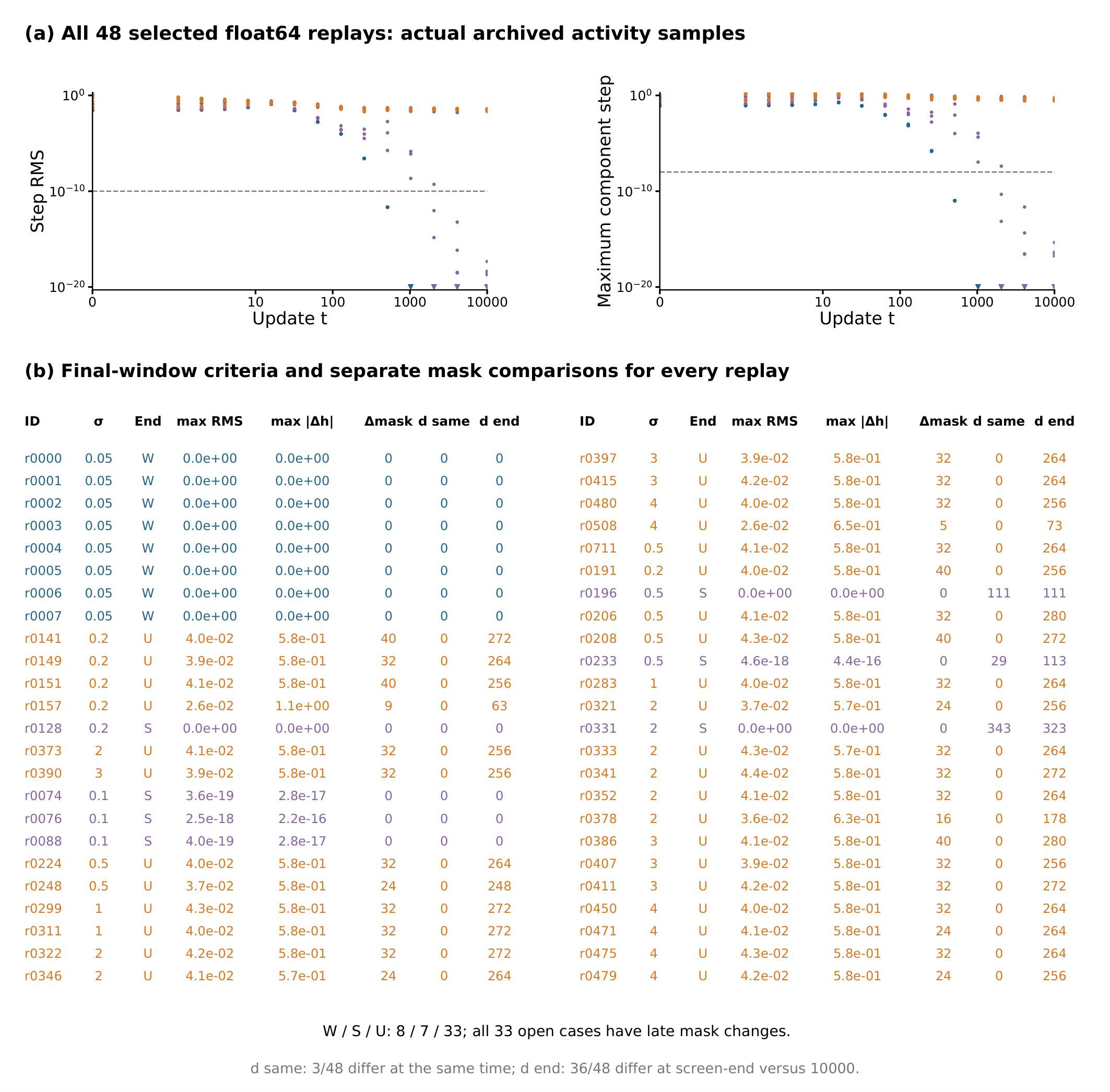}
\caption{\textbf{Long-term activity and numerical comparisons for all selected replays.}
\textbf{(a)} Actual archived activity samples for all 48 purposively selected
float64 CPU replays; blue/purple/orange denote W/stationary/open outcomes.
Filled/open triangles mark zero/positive values below $10^{-20}$.
\textbf{(b)} Every ID, noise level, final category and final-window metric.
W/S/U denote 8 white, 7 stationary nonwhite and 33 unresolved cases.
Maxima and accumulated mask changes refer to the final 32 outgoing
updates. Strict stationarity requires both RMS $\leq10^{-10}$ and maximum
component step $\leq10^{-8}$ throughout that window; all 33 open cases
have late mask changes. ``d same'' compares binary masks at the same
1024/4096-update horizon (3/48 differ); ``d end'' compares screening-end
masks with the 10000-update endpoints (36/48 differ). GPU/CPU hardware
and precision differ, and the latter comparison also changes duration;
neither isolates precision causality. Selection is not representative
sampling, and open dynamics does not establish cycles or chaos.}
\label{Fig_S19}
\end{figure}

\clearpage
\begin{figure}[p]
\pdfbookmark[2]{Figure S20. Quantitative retention and microscopic return across all conditions}{figS20}
\centering
\includegraphics[width=\linewidth,height=.77\textheight,keepaspectratio]{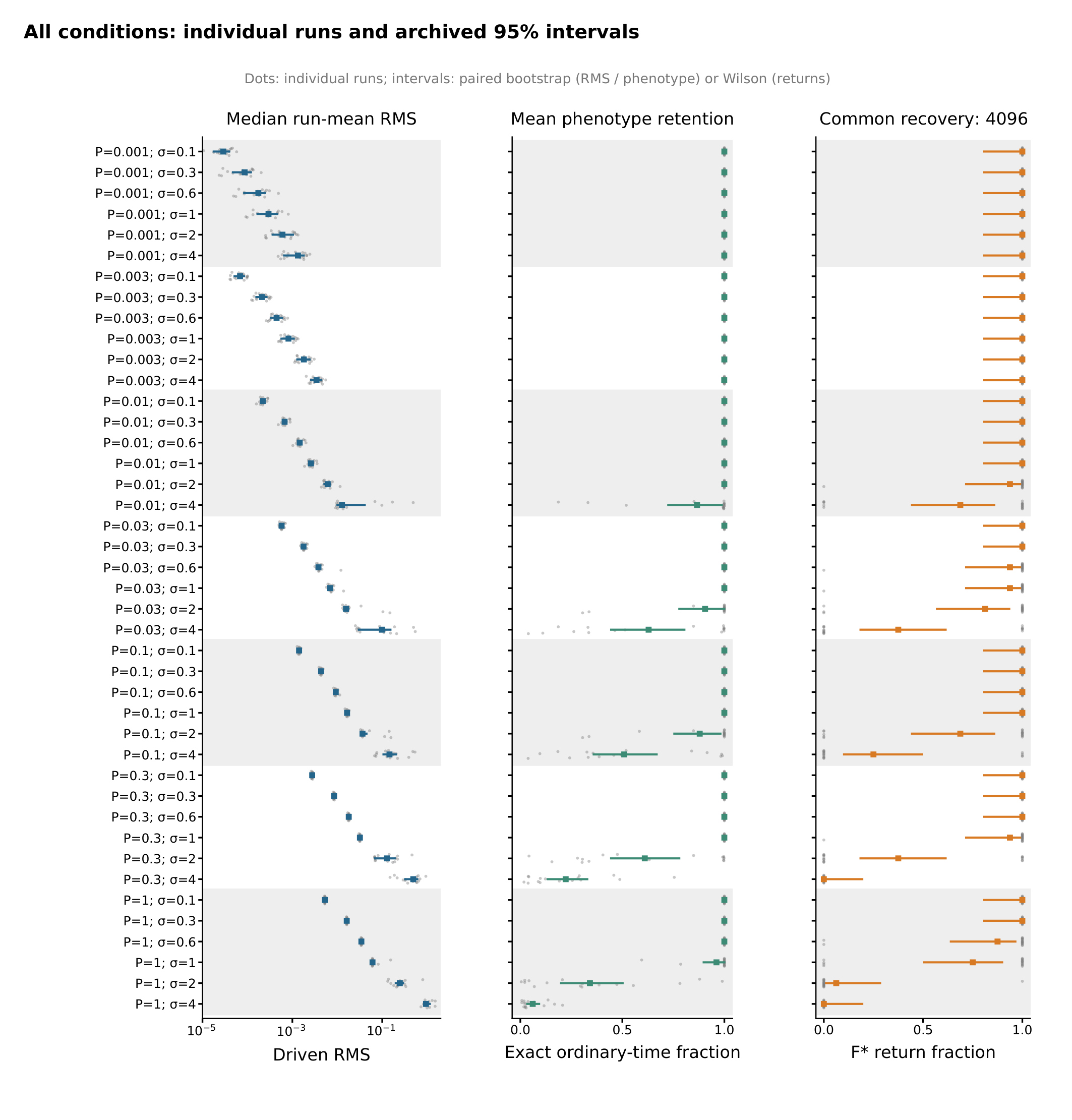}
\caption{\textbf{Quantitative retention and microscopic return across all conditions.}
Each row contains 16 paired replicate seeds. Gray points show individual
run summaries; small vertical offsets separate replicates for display
only. Colored squares and intervals show the median per-run mean driven
RMS with its archived paired-replicate bootstrap interval (left), mean
exact-phenotype time fraction with its archived bootstrap interval
(middle), and confirmed F* return fraction with pointwise Wilson 95\%
intervals (right). Ordinary driven states are $H_1,\ldots,H_{4096}$;
instantaneous post-pulse states are excluded from these time fractions.
All return comparisons use the same 4096 unforced updates. Seeds are
paired across parameter conditions, and time points are not independent
replicates. Complete individual summaries and all archived intervals
accompany the plotting source. These finite-exposure statistics do not
estimate infinite-time robustness.}
\label{Fig_S20}
\end{figure}

\clearpage
\begin{figure}[p]
\pdfbookmark[2]{Figure S21. Visible damage, repair episodes and measurement timing}{figS21}
\centering
\includegraphics[width=\linewidth,height=.77\textheight,keepaspectratio]{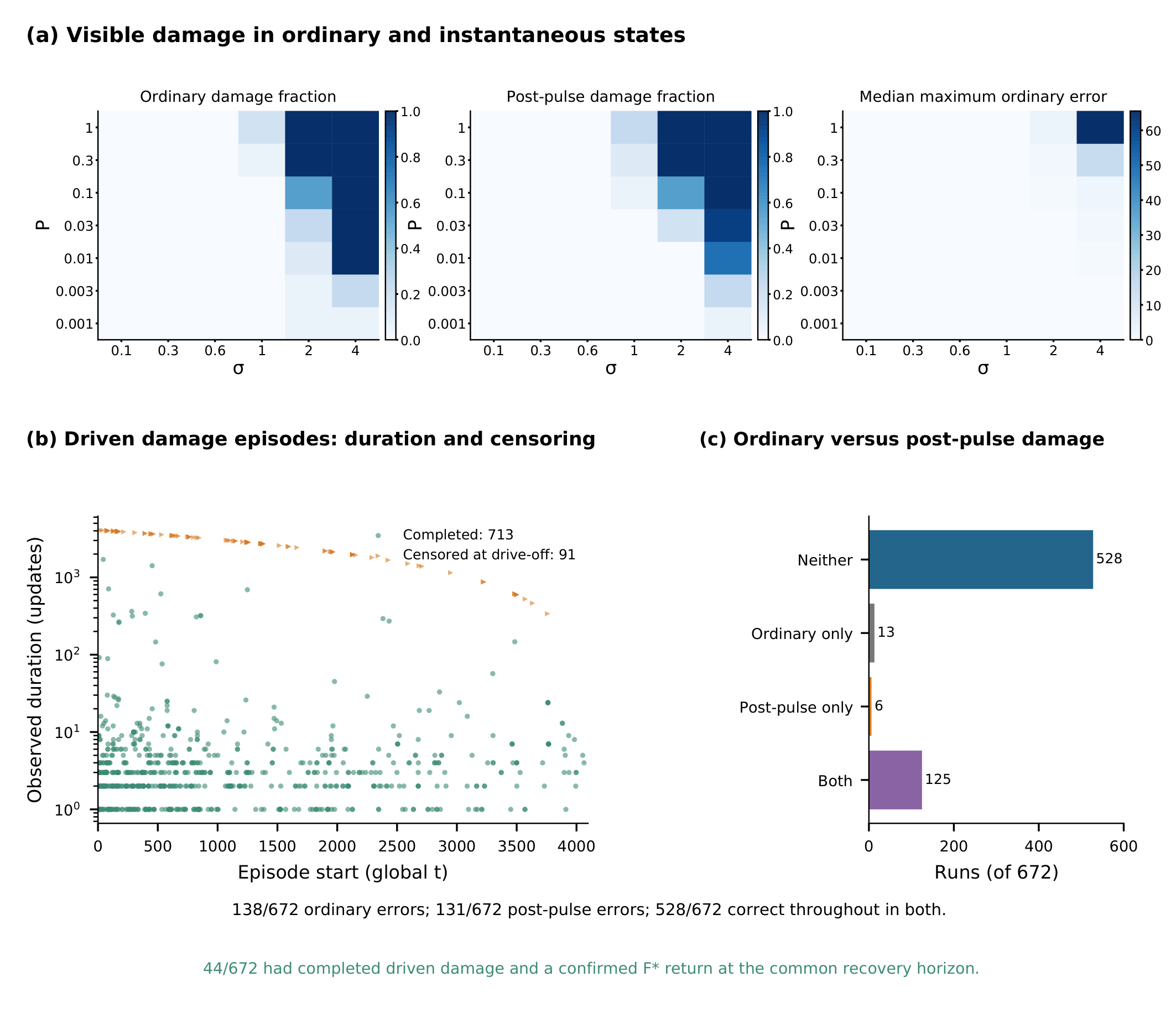}
\caption{\textbf{Visible damage, repair episodes and measurement timing.}
\textbf{(a)} Fractions of runs with ordinary-state damage and instantaneous
post-pulse damage, and median maximum ordinary Hamming error, across all
42 conditions. \textbf{(b)} All 804 ordinary-state damage episodes during
driving: 713 end before drive-off, while 91 are right-censored there.
An episode is a consecutive sequence of incorrect ordinary masks;
completion means return to an exact F mask, not microscopic F* return.
Censored durations are observed lower bounds.
\textbf{(c)} Mutually exclusive run groups: no damage in either measurement,
ordinary-only, post-pulse-only, or both. Overall 138/672 have ordinary
errors, 131/672 post-pulse errors, and 528/672 remain correct in both.
Forty-four runs have completed driven damage and confirmed F* return at
the common recovery horizon. Episodes within a run are not independent
organisms; instantaneous pulse errors are not ordinary-state durations.}
\label{Fig_S21}
\end{figure}

\clearpage
\begin{figure}[p]
\pdfbookmark[2]{Figure S22. Microscopic recovery and alternative finite-time outcomes}{figS22}
\centering
\includegraphics[width=\linewidth,height=.77\textheight,keepaspectratio]{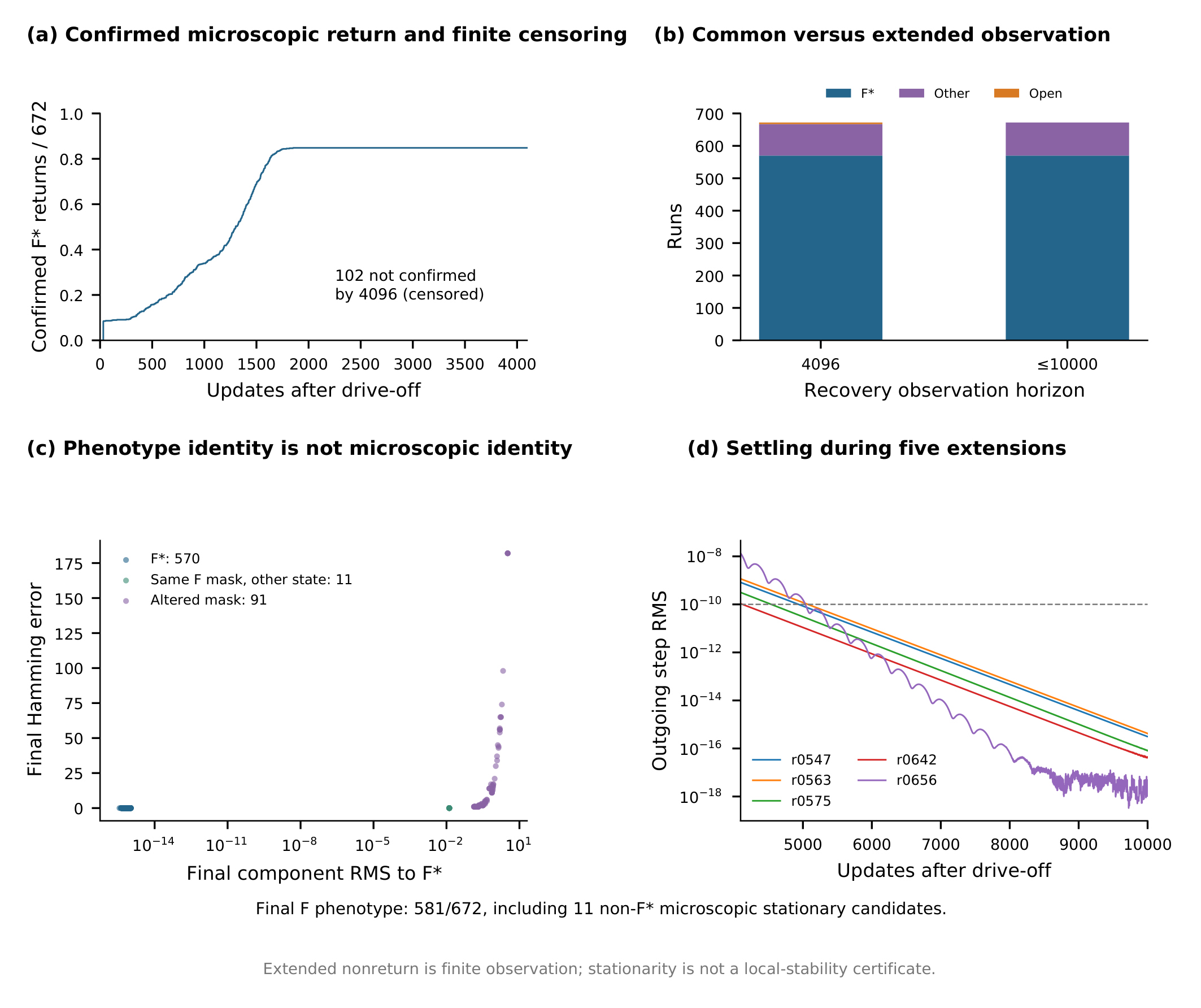}
\caption{\textbf{Microscopic recovery and alternative finite-time outcomes.}
\textbf{(a)} Cumulative confirmed F* returns divided by all 672 runs,
using the common recovery horizon. Confirmation requires 32 consecutive
states with component RMS $\leq10^{-10}$ and maximum component error
$\leq10^{-8}$ relative to F*. Nonreturns remain censored.
\textbf{(b)} At 4096 recovery updates: 570 F*, 97 other stationary
candidates and five unresolved cases. Only the five unresolved cases are
extended, yielding 570 F* and 102 other stationary candidates by at most
10000 recovery updates. \textbf{(c)} Endpoint RMS versus Hamming error at
individual final horizons. Exact F masks occur in 581 runs, including
11 with a different microscopic stationary candidate; these are not
additional confirmed F* returns. \textbf{(d)} Actual outgoing-step RMS
during the five conditional extensions; the dashed line is the RMS
stationarity threshold. Full classification also checks maximum component
steps over 32 updates. Finite nonreturn does not prove basin escape, and
numerical stationarity does not prove local stability.}
\label{Fig_S22}
\end{figure}

\clearpage
\begin{figure}[p]
\pdfbookmark[2]{Figure S23. Dynamics of untrained cellular media}{figS23}
\centering
\includegraphics[width=\linewidth,height=.81\textheight,keepaspectratio]{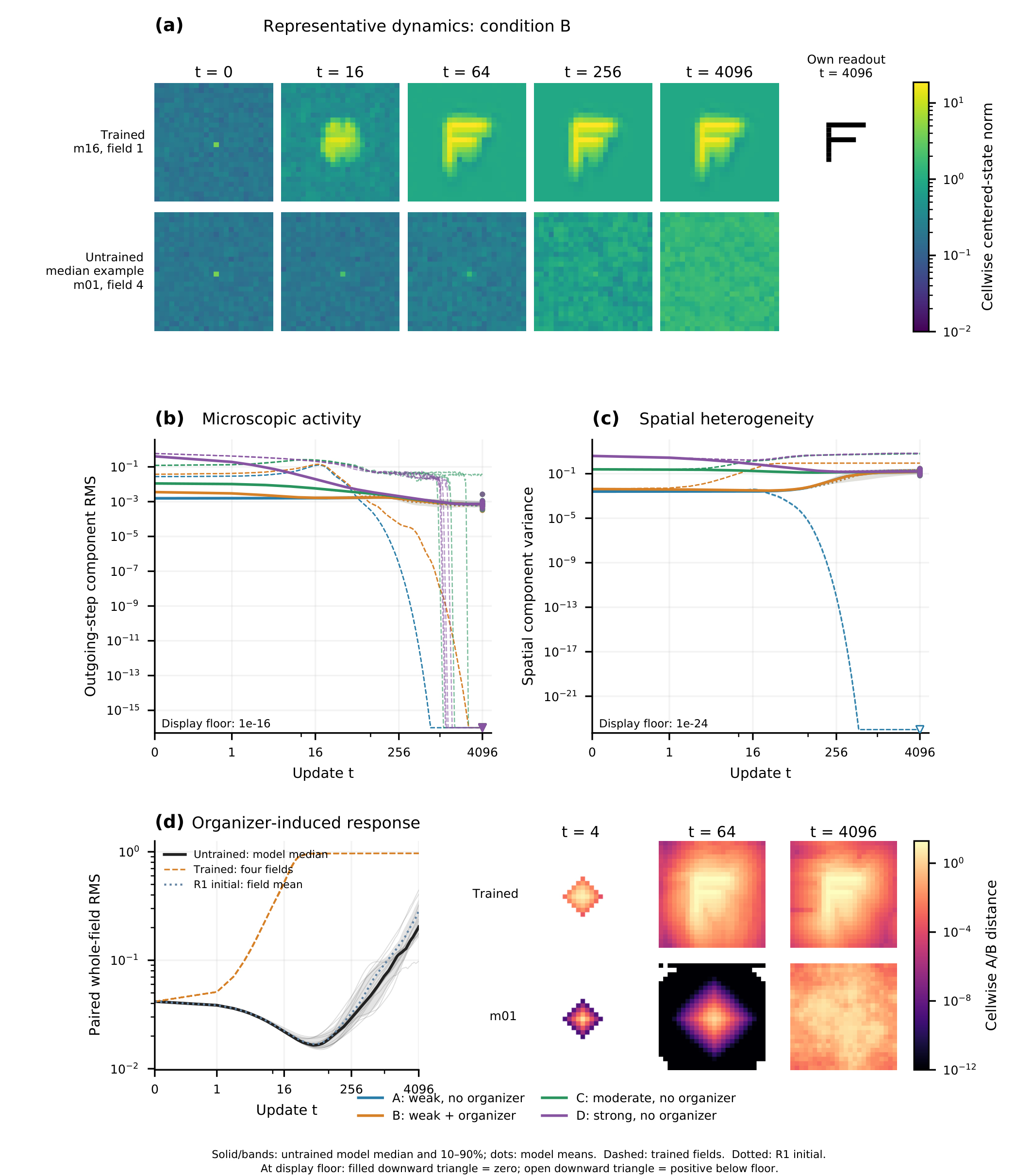}
\caption{\textbf{Dynamics of untrained cellular media.}
Randomly initialized media develop spatial heterogeneity and respond to
an organizer without having learned the F morphology.
\textbf{(a)} Actual state maps for the trained reference and a
rule-selected untrained example, with their own endpoint readouts.
\textbf{(b,c)} Microscopic activity and spatial variance under four
initialization conditions. Solid curves and bands show model medians
and 10--90\% ranges after averaging four fields within each of 16
untrained models; dots show individual model means.
Dashed curves retain the trained model's four fields per condition;
dotted curves show means for the archived R1 initialization.
\textbf{(d)} Paired organizer responses and actual local difference maps.
An extended response alone does not establish organized morphogenesis.
Protocols, finite-window classifications, and numerical display
conventions are given in Supplementary Methods~\ref{sec:untrained_media_methods}.}
\label{Fig_S23}
\end{figure}

\clearpage
\begin{figure}[p]
\pdfbookmark[2]{Figure S24. Morphogenesis with reduced cellular state dimensionality}{figS24}
\centering
\includegraphics[width=\linewidth]{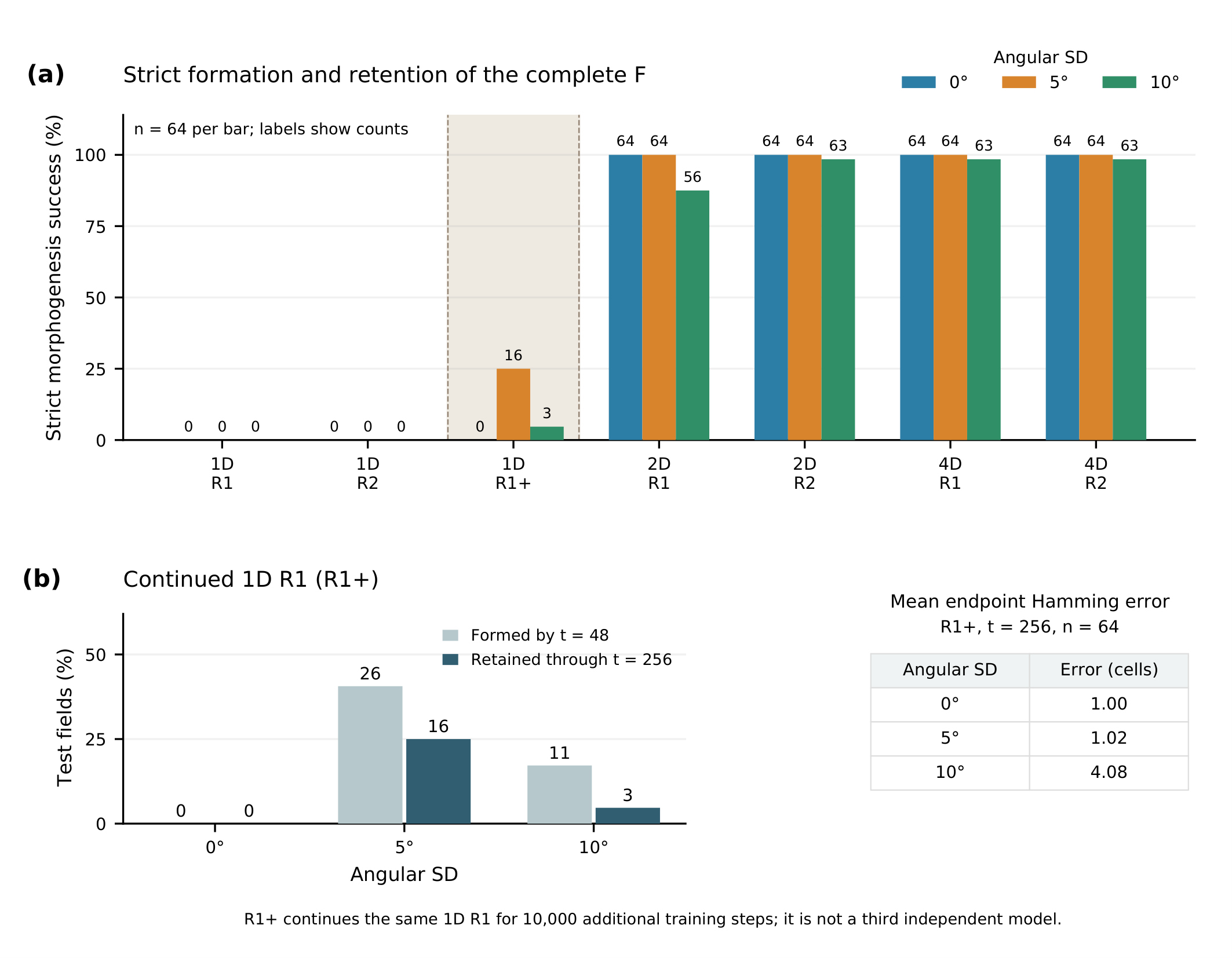}
\caption{\textbf{Morphogenesis with reduced cellular state dimensionality.}
\textbf{(a)} Two and four dynamic state components support reliable
formation and maintenance of the F. Each bar reports one selected
model on 64 test fields; colors indicate static angular disorder.
Strict success requires an exact complete target mask by $t=48$ and
uninterrupted retention through $t=256$. Labels give successful-field
counts. The shaded R1+ group is the same scalar-state R1 after longer
training at reduced learning rate and a new test, not an additional
independent model. \textbf{(b)} In that continued scalar model, formation
alone is more common than continuous retention. The table gives mean
endpoint errors. Moderate disorder permits some exact, maintained F
morphologies, whereas uniform polarity leaves a small residual error.
The comparison does not establish a minimum necessary dimension;
network size, organizer impulse norm, and, for R1+, training budget
also differ. Protocols and interpretive limits are given in
Supplementary Methods~\ref{sec:low_dimensional_media}.}
\label{Fig_S24}
\end{figure}

\clearpage
\section{Supplementary Video}

\refstepcounter{suppvideo}\label{Video_1}
\noindent\textbf{Supplementary Video~\thesuppvideo. Induced morphogenesis in a learned cellular medium.}
Two initially identical tissues follow different developmental paths depending on whether an organizer is introduced. Without an organizer, the tissue remains phenotypically white; with the one-time local perturbation, it forms the F and maintains it for the rest of the observation. The video follows the same paired realizations as Fig.~\ref{Fig_1}(d,e), showing every state from $t=0$ to $t=256$. Black and white indicate the binary cellular phenotype; the red outline marks the initial organizer location and does not indicate continued stimulation.

Both $24\times24$ tissues start from the same Gaussian field with $\sigma_h=0.05$. In panel (b), 2 is added to the first four state components of the central cell at $t=0$ only. The original 16-component model and checkpoint are unchanged, cellular orientations remain uniformly fixed at $\theta_i=0$, and the deterministic synchronous dynamics is evaluated in float64. The displayed phenotypes agree exactly with the corresponding archived Figure~1 snapshots. The F is exact from $t=30$ through $t=256$; an unchanged phenotype does not imply microscopic stationarity. Playback is slowed to four updates per second through $t=64$ and then runs at twelve updates per second, with no interpolation. The initial and final states are held briefly for viewing.

\noindent\textbf{File:} \texttt{Supplementary\_Video\_1.mp4} (H.264, $1200\times840$ pixels, 24 frames per second, 35.25 seconds; video file not included in this preprint).

\end{document}